\documentclass[aps,pra,twocolumn,superscriptaddress,amsmath,amssymb,floatfix,nofootinbib]{revtex4-2}
\usepackage[T1]{fontenc}
\usepackage{lmodern}
\usepackage{graphicx}
\usepackage{amsthm}
\usepackage{mathtools}
\usepackage{dsfont}
\usepackage{booktabs}
\usepackage{tikz}
\usepackage{quantikz}
\usepackage[colorlinks=true,citecolor=blue,linkcolor=blue,urlcolor=blue]{hyperref}
 
\newtheorem{theorem}{Theorem}
\newtheorem{proposition}[theorem]{Proposition}
\newtheorem{lemma}[theorem]{Lemma}
\newtheorem{corollary}[theorem]{Corollary}

\theoremstyle{definition}
\newtheorem{model}[theorem]{Model}
\theoremstyle{remark}
\newtheorem{remark}[theorem]{Remark}
 
\newcommand{\ID}{\mathds{1}}
\newcommand{\CC}{\Lambda(C)}
\newcommand{\CCZ}{\mathrm{CCZ}}

\newcommand{\CS}{\mathrm{CS}}
\newcommand{\Cl}{\mathcal{C}}
\newcommand{\F}{\mathbb{F}}
\newcommand{\Z}{\mathbb{Z}}
\newcommand{\Q}{\mathbb{Q}}
\newcommand{\C}{\mathbb{C}}
\newcommand{\G}{\mathcal{G}}
\newcommand{\Lat}{\mathcal{M}}
\providecommand{\ket}[1]{|#1\rangle}
\providecommand{\bra}[1]{\langle #1|}
\renewcommand{\proj}[1]{|#1\rangle\!\langle #1|}
\newcommand{\Tr}{\operatorname{Tr}}

\definecolor{ndInk}{rgb}{0.13,0.13,0.18}
\definecolor{ndSky}{rgb}{0.84,0.91,0.98}
\definecolor{ndRose}{rgb}{0.98,0.86,0.84}
\definecolor{ndBlue}{rgb}{0.13,0.36,0.66}
\definecolor{ndRed}{rgb}{0.78,0.20,0.16}
\definecolor{ndGold}{rgb}{0.88,0.62,0.10}
\definecolor{ndGreen}{rgb}{0.18,0.52,0.30}
 
\makeatletter\def\produce@RRAP#1{}\makeatother 
 
\begin{document}
 
\title{Exact non-Clifford gates from non-Abelian topological order}
 
\author{Jakub Mare\v{c}ek}
\author{Rufus Lawrence}
\affiliation{Department of Computer Science, Czech Technical University in Prague, Czech Republic}
 
\date{}
 
\begin{abstract}
Non-Abelian topological phases give non-Clifford logical gates between stabiliser codes. We study which of them are exact. For the $D(S_3)$ gate set, a Galois symmetry forbids an exact $T$ gate, even with postselection, and a congruence modulo~3 forbids an exact CCZ from uncoupled qutrits with clean ancillas. The same congruence singles out the strange state $\ket S$. With two coupled qutrits, nine gates give an exact CCZ and return $\ket S$, and two measurements prepare $\ket S$ with certainty. Run without measurement, the preparation leaves junk beside $\ket S$. No unitary circuit with clean ancillas prepares $\ket S$, but uncomputing the junk after the catalytic circuit makes CCZ exact with clean ancillas. We decide which of these gates and states are exact under each class of resources, from unitary circuits to postselection, except for CCZ from uncoupled qutrits with postselection or qutrit measurements. For RSA-2048, at suppression factors 20--30, the related $D_4$ and CCZ gates save up to 11\% of qubits against Cain et al.'s factory.
\end{abstract}
 
\maketitle
 
\section{Introduction}\label{sec:intro}
 
Fault-tolerant quantum computation rests on quantum error correction. In two-dimensional topological Pauli stabiliser codes, even constant-depth circuits of local gates implement only Clifford gates~\cite{BravyiKoenig2013,PastawskiYoshida2015,WebsterBartlett2018}, which map Pauli operators to Pauli operators and do not form a universal set. A non-Clifford gate, such as $T=\mathrm{diag}(1,e^{i\pi/4})$ or CCZ, which flips the sign of $\ket{111}$, is therefore usually implemented by gate teleportation. Each such gate consumes a resource state of high fidelity, a \emph{magic state} such as $\ket T=T\ket+$ or $\ket\CCZ=\CCZ\ket{{+}{+}{+}}$, prepared by distillation~\cite{BravyiKitaev2005,Litinski2019} or by cultivation~\cite{GidneyShuttyJones2024,Vaknin2025,ChenRP2025,science_cultivation,gaggioli2026limitsmagicstatecultivation}. In a recent design for factoring a 2048-bit RSA modulus with $11{,}033$ neutral atoms~\cite{Cain2026}, the factory that supplies $\ket\CCZ$ states occupies $2{,}565$ atoms, nearly a quarter of the machine. We ask whether non-Abelian topological order can reduce this overhead.
 
Our starting point is to regard quantum error correction (QEC) as topological order. In this language, locality-preserving Clifford gates correspond to symmetries of Abelian anyon theories, and a non-Clifford gate is obtained by distillation or cultivation, or else by leaving the Abelian world. Recent protocols take the second course. They \emph{gauge} a symmetry of stacked Abelian codes, so that the system passes through a non-Abelian phase for $O(d)$ rounds, where $d$ is the code distance, and they implement a non-Clifford logical gate between stabiliser codes~\cite{Sajith2026,HuangChen2025,Davydova2025,WarmanSchaferNameki2025,HuangWarman2025,FU_Manjunath2026,CliffordHierarchyCodes2025}.
 
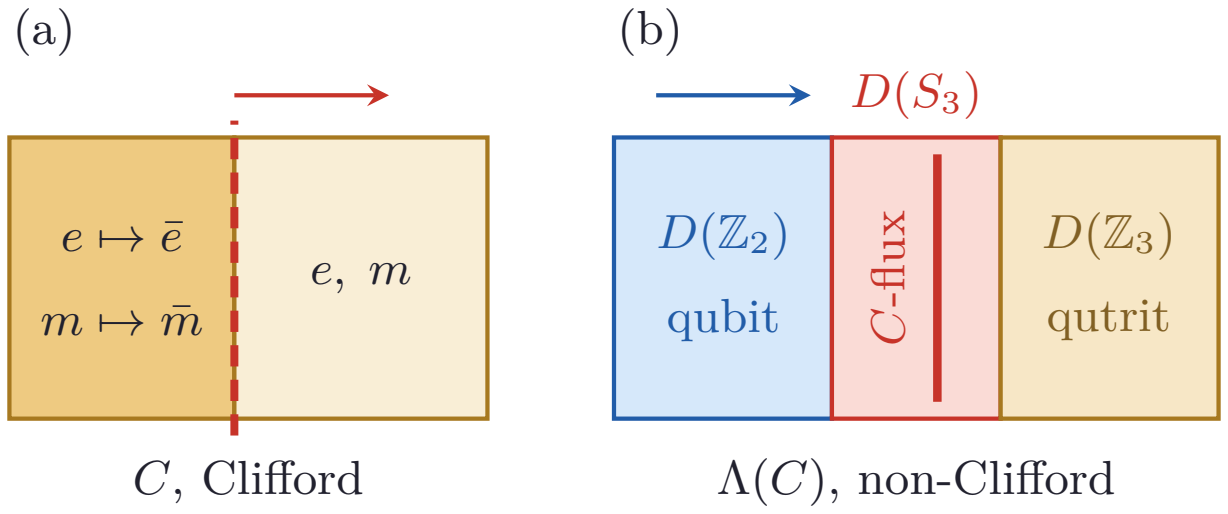
\begin{figure}[t]
\centering
\begin{tikzpicture}[scale=0.93,every node/.style={text=ndInk,font=\small},>=stealth]
\begin{scope}
\node[anchor=west] at (-0.1,3.35) {(a)};
\filldraw[fill=ndGold!55,draw=ndGold!70!ndInk,line width=0.8pt] (0.0,0.6) rectangle (1.6,2.6);
\filldraw[fill=ndGold!18,draw=ndGold!70!ndInk,line width=0.8pt] (1.6,0.6) rectangle (3.4,2.6);
\draw[ndRed,line width=1.5pt,dash pattern=on 4pt off 2.5pt] (1.6,0.48) -- (1.6,2.72);
\node at (0.8,1.9) {$e\mapsto\bar e$};
\node at (0.8,1.3) {$m\mapsto\bar m$};
\node at (2.5,1.6) {$e,\;m$};
\draw[->,line width=0.8pt,ndRed] (1.6,2.9) -- (2.7,2.9);
\node at (1.7,0.15) {$C$, Clifford};
\end{scope}
\begin{scope}[xshift=4.3cm]
\node[anchor=west] at (-0.1,3.35) {(b)};
\filldraw[fill=ndSky,draw=ndBlue,line width=0.8pt] (0.0,0.6) rectangle (1.55,2.6);
\filldraw[fill=ndRose,draw=ndRed,line width=0.8pt] (1.55,0.6) rectangle (2.75,2.6);
\filldraw[fill=ndGold!25,draw=ndGold!70!ndInk,line width=0.8pt] (2.75,0.6) rectangle (4.3,2.6);
\node[text=ndBlue] at (0.78,1.9) {$D(\Z_2)$};
\node[text=ndBlue] at (0.78,1.3) {qubit};
\node[text=ndGold!50!ndInk] at (3.52,1.9) {$D(\Z_3)$};
\node[text=ndGold!50!ndInk] at (3.52,1.3) {qutrit};
\node[text=ndRed] at (2.15,2.9) {$D(S_3)$};
\draw[ndRed,line width=1.6pt] (2.3,0.72) -- (2.3,2.48);
\node[text=ndRed,rotate=90] at (1.95,1.6) {$C$-flux};
\draw[->,line width=0.8pt,ndBlue] (0.3,2.9) -- (1.4,2.9);
\node at (2.15,0.15) {$\CC$, non-Clifford};
\end{scope}
\end{tikzpicture}
\caption{Non-Clifford gates from gauging. (a)~Sweeping a line across which charge is conjugated applies the Clifford gate $C$ to a qutrit code. The same gate is applied by a circuit of depth one~\cite{Sajith2026,FU_LiSong2026}. (b)~When a qubit code is swept across the qutrit code~\cite{Sajith2026}, the overlap is in the phase $D(S_3)$. The $m$ line of the qubit code becomes a line of $C$-flux, and $C$ is applied if and only if the qubit is in $\ket1$.}
\label{fig:idea}
\end{figure}

Sajith \emph{et al.}~\cite{Sajith2026} showed that sliding a qubit surface code across a qutrit surface code, through the phase $D(S_3)$, the quantum double of the symmetric group $S_3$ [see \emph{Origin of the gate} and Fig.~\ref{fig:idea}], implements the logical \emph{controlled charge conjugation}
\begin{equation}
\begin{aligned}
\CC&=\proj0\otimes\ID+\proj1\otimes C\\
&=\ID-2\,\proj1\otimes\proj S,
\end{aligned}\label{eq:cc}
\end{equation}
where $C\ket j=\ket{-j}$, with $j$ taken mod~$3$, and $\ket S=(\ket1-\ket2)/\sqrt2$ is the ``strange'' state~\cite{Veitch2014}, the only state, up to phase, that $C$ maps to its negative. Together with the Clifford gates of the qubit and the qutrit, $\CC$ forms the $D(S_3)$ gate set. In this paper we ask which gates and states this set can produce \emph{exactly}, that is, by a circuit of finite length with no synthesis error, and what such gates would save in the design of Ref.~\cite{Cain2026}.
 
Our results are as follows. The gate set is approximately universal, a point that Sajith \emph{et al.}\ left open. Together with the Clifford gates, $\CC$ generates a dense subset of $U(6)$, so that any single-qubit gate can be approximated with a borrowed qutrit, one that is returned in its initial state, and no magic state. Some non-Clifford gates are exact. Two $\CC$ gates give $T_3=\mathrm{diag}(1,e^{2\pi i/3})$, and with it every single-qubit unitary with entries in $\Z[\tfrac12,e^{i\pi/6}]$. Others are not, and the reason is arithmetic. The matrix elements of the gates lie in a number field, and any symmetry or congruence of that field which every gate respects is inherited by every circuit. A Galois symmetry, which sends $\sqrt2$ to $-\sqrt2$, excludes $T$ and $\ket T$, even with Pauli measurements and postselection. A congruence modulo~$3$ excludes CCZ for unitary circuits with clean ancillas, initialised and returned in $\ket0$, in which no gate couples two qutrits, and it excludes a unitary preparation of $\ket S$ as well. Applied to qubit circuits, the same congruence shows that Clifford circuits with the gate $\mathrm{diag}(1,e^{2\pi i/n})$, for $n=4p^a$ with $p$ an odd prime, cannot implement CCZ with clean ancillas. This settles infinitely many cases of an open question in exact synthesis~\cite{Amy2024cyclo,DinhRoss2025}. Table~\ref{tab:exact} summarises these results.
 
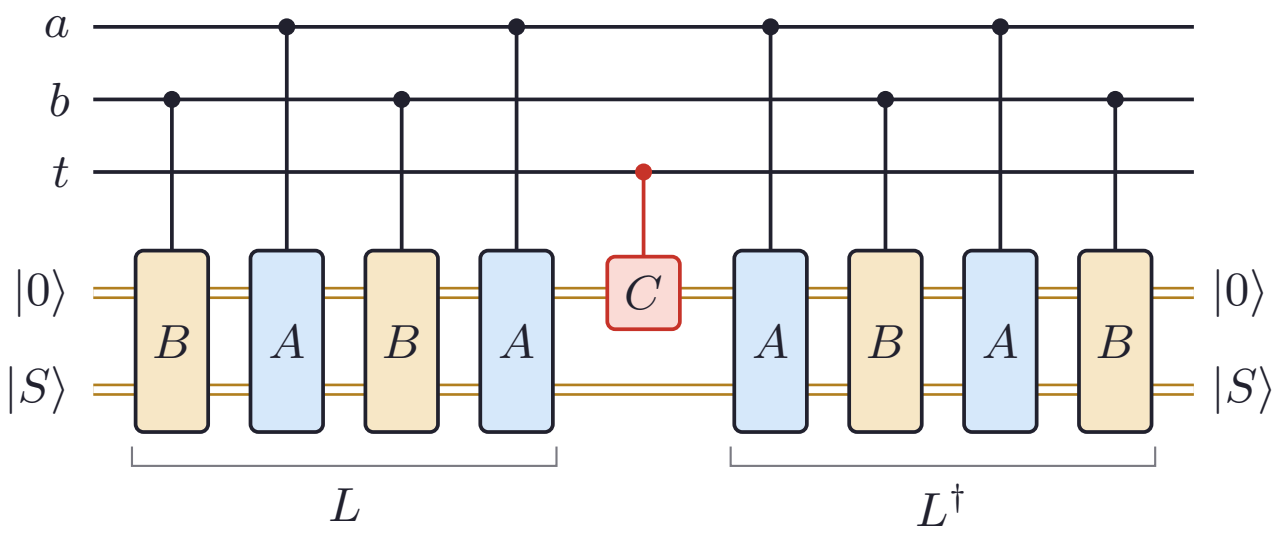
\begin{figure}[t]
\centering
\begin{tikzpicture}[x=0.80cm,y=0.80cm,every node/.style={text=ndInk,font=\small}]
\foreach \y in {3.75,3.15,2.55} \draw[line width=0.7pt,ndInk] (0.1,\y)--(9.2,\y);
\foreach \y in {1.55,0.75} \draw[line width=0.5pt,ndGold!75!ndInk,double=white,double distance=1.3pt] (0.1,\y)--(9.2,\y);
\node[anchor=east] at (0.05,3.75) {$a$};
\node[anchor=east] at (0.05,3.15) {$b$};
\node[anchor=east] at (0.05,2.55) {$t$};
\node[anchor=east] at (0.05,1.55) {$\ket0$};
\node[anchor=east] at (0.05,0.75) {$\ket S$};
\node[anchor=west] at (9.2,1.55) {$\ket0$};
\node[anchor=west] at (9.2,0.75) {$\ket S$};
\foreach \x/\l/\y/\f in {0.75/B/3.15/ndGold!25,1.7/A/3.75/ndSky,2.65/B/3.15/ndGold!25,3.6/A/3.75/ndSky,5.7/A/3.75/ndSky,6.65/B/3.15/ndGold!25,7.6/A/3.75/ndSky,8.55/B/3.15/ndGold!25}{
  \draw[line width=0.7pt,ndInk] (\x,\y)--(\x,1.9);
  \fill[ndInk] (\x,\y) circle (1.6pt);
  \draw[line width=0.7pt,ndInk,rounded corners=1.5pt,fill=\f] (\x-0.3,0.4) rectangle (\x+0.3,1.9);
  \node at (\x,1.15) {$\l$};}
\draw[line width=0.7pt,ndRed] (4.65,2.55)--(4.65,1.85);
\fill[ndRed] (4.65,2.55) circle (1.6pt);
\draw[line width=0.7pt,ndRed,rounded corners=1.5pt,fill=ndRose] (4.35,1.25) rectangle (4.95,1.85);
\node at (4.65,1.55) {$C$};
\draw[ndInk!60] (0.42,0.28)--(0.42,0.12)--(3.93,0.12)--(3.93,0.28);
\node at (2.18,-0.2) {$L$};
\draw[ndInk!60] (5.37,0.28)--(5.37,0.12)--(8.88,0.12)--(8.88,0.28);
\node at (7.12,-0.2) {$L^\dagger$};
\end{tikzpicture}
\caption{Exact catalytic CCZ. Time runs from left to right, and double lines denote qutrits. Each box is one $\CC$ gate between two Clifford gates. If $a=b=1$, the block $L$ moves the catalyst $\ket S$ to the upper qutrit, where $\CC$ turns it into the sign $(-1)^t$; otherwise $L$ acts trivially. Then $L^\dagger$ returns the catalyst to the lower qutrit.}
\label{fig:cat}
\end{figure}

The modulo-$3$ obstruction is also constructive. It singles out the state $\ket S$, and it disappears once two qutrits are coupled. We construct an exact CCZ from nine $\CC$ gates and a qutrit in $\ket S$ (Fig.~\ref{fig:cat}). The main step is a group commutator of controlled Clifford gates which \emph{moves} $\ket S$ from one qutrit to the other if and only if both control qubits are in $\ket1$. The state $\ket S$ thus acts as a catalyst. It is itself a magic state, but every gate returns it, and it may be used again. It is prepared exactly by one $\CC$ and one measurement, with probability one half. With two coupled qutrits it is prepared with certainty, by two measurements that use one $\CC$ each. Run unitarily, the same circuit leaves a junk state beside $\ket S$, and running it in reverse after the catalytic circuit gives CCZ exactly with clean ancillas. The junk cannot be avoided, since no unitary circuit with clean ancillas prepares $\ket S$, whether or not the qutrits are coupled. Table~\ref{tab:classes} records, for each class of resources, which targets are exact. Exactness matters even though every gadget has a finite logical error. There is no synthesis error to budget for, so the number of gates is fixed and the error is reduced by the code distance alone, while an approximating circuit must grow longer as the required accuracy increases. Finally, we estimate the cost in the design of Ref.~\cite{Cain2026}. Let $\kappa$ be the factor by which the logical error rate falls when the code distance grows by two, usually written $\Lambda$, a letter we reserve for controlled gates. At $\kappa\approx20$--$30$, a related gate that is already known, and also exact, the native CCZ of the quantum double of the dihedral group $D_4$~\cite{Davydova2025}, which can also be made transversal~\cite{WarmanSchaferNameki2026}, would reduce the number of qubits by $8$--$11\%$ against the factory of Ref.~\cite{Cain2026}, and by $2$--$5\%$ against a factory matched to the rate of consumption. The catalytic CCZ costs more, and improves on the matched factory only for $\kappa\gtrsim50$.
 
\begin{table}[t]
\caption{What the $D(S_3)$ gate set can make exactly. ``Uncoupled'' means that no gate acts on two qutrits at once, ``heralded'' that the result is obtained with probability $\frac12$ and signalled by a measurement, ``junk'' that ancillas may be left in any state, ``measured'' that Pauli measurements and Clifford feedforward give the result with probability one, and ``clean'' that every ancilla is returned in $\ket0$. The last four rows allow qutrits coupled by CSUM. The last column refers to results in Sec.~\ref{sec:results}. Table~\ref{tab:classes} gives a finer account.}
\label{tab:exact}
\begin{ruledtabular}
\begin{tabular}{llll}
Target & Exact? & Resources & Result\\
\colrule
Any gate in $U(6)$ & approx. & 1 qutrit & \ref{thm:dense}\\
$T_3$, $T_{12}$ & yes & 2 $\CC$ & \ref{prop:t3}\\
$U_2(\Z[\frac12,e^{i\pi/6}])$ & yes & 2 $\CC$ per $T_{12}$ & \ref{cor:g12}\\
$T$, $\ket T$ & no & even postselected & \ref{thm:galois}\\
CCZ, CS & no & uncoupled, junk & \ref{cor:nogo}, \ref{thm:uncoupled}\\
$\ket S$ & no & unitary, uncoupled & \ref{cor:nogo}\\
$\ket S$ & yes & 1 $\CC$, heralded & \ref{thm:cat}\\
CCZ & yes & 9 $\CC$, catalyst $\ket S$ & \ref{thm:cat}\\
$\ket S$ & yes & 2 $\CC$, measured & \ref{thm:det}\\
$\ket S$ & no & unitary, clean & \ref{thm:noclean}\\
CCZ & yes & 21 $\CC$, clean & \ref{cor:cleanccz}\\
CS & yes & 30 $\CC$, clean & \ref{cor:cleanccz}\\
\end{tabular}
\end{ruledtabular}
\end{table}
 
\subsection{Origin of the gate}\label{sec:origin}
 
The logical Pauli operators of a topological code are strings that transport anyons, and its locality-preserving logical gates are symmetries of the anyons~\cite{Dennis2002,Kitaev2003}. In a Pauli stabiliser code the anyons are Abelian, and a symmetry maps strings to strings, and hence Paulis to Paulis, so that the gate is Clifford. \emph{Gauging} the symmetry evades this restriction. The qutrit toric code $D(\Z_3)$, with Paulis $X_3\ket j=\ket{j+1}$ and $Z_3\ket j=\omega^j\ket j$, $\omega=e^{2\pi i/3}$, has two nontrivial electric charges, which $C$ exchanges [Fig.~\ref{fig:idea}(a)]. When $C$ is gauged, the end of a line across which charge is conjugated becomes a dynamical excitation, the $C$-flux. A charge carried around it returns as its conjugate, so the two charges combine into a single anyon with a two-dimensional internal space, and the phase becomes the non-Abelian quantum double $D(S_3)$, $S_3=\Z_3\rtimes\Z_2$, which has eight anyons, of dimensions $1,1,2,2,2,2,3,3$. A qubit surface code is itself a $\Z_2$ gauge theory, so it can supply the gauge field [Fig.~\ref{fig:idea}(b)], and this gives Eq.~(\ref{eq:cc}). In general, gauging turns a Clifford symmetry into a controlled symmetry, and a controlled Clifford gate is not Clifford unless it controls a Pauli, up to a phase. Applied to the CZ symmetry of two qubit codes, with a third as the control, the same principle gives CCZ through a phase equivalent to $D(D_4)$~\cite{Davydova2025}. Related protocols are described in Refs.~\cite{HuangChen2025,WarmanSchaferNameki2025,HuangWarman2025,FU_Manjunath2026}.
 
The no-go theorems of Refs.~\cite{BravyiKoenig2013,PastawskiYoshida2015,WebsterBartlett2018} do not apply, because the protocol leaves the Pauli stabiliser code for $O(d)$ rounds and uses measurement and feedforward. Extended in time, the $D_4$ protocol is equivalent to earlier proposals that reproduce a transversal gate of a three-dimensional code~\cite{Davydova2025,Bombin2018,Brown2020}. Neither gate is a braid, since braiding the anyons of $D(G)$, for a finite group $G$, generates only a finite group~\cite{EtingofRowellWitherspoon2008}.
 
\subsection{Exact gates}
 
We combine $\CC$ with the Clifford gates of the qubit and of the qutrit. Together they generate a dense subset of $U(6)$, up to phase (Theorem~\ref{thm:dense} in Sec.~\ref{sec:results}). The proof rests on two facts. Conjugation by these gates acts irreducibly on $\mathfrak{su}(6)$, and the product $\CC(H\otimes P)$, with $H$ the Hadamard gate and $P=\mathrm{diag}(1,1,\omega)$, has infinite order. Indeed, it has the eigenvalue $1$ and an eigenvalue whose square is a root of the irreducible polynomial $4z^4-6z^3+5z^2-6z+4$; as this polynomial is not monic, that square is not an algebraic integer, and so not a root of unity. Any single-qubit gate can therefore be approximated to arbitrary accuracy with a borrowed qutrit and no magic state.
 
Some non-Clifford gates are exact. Prepare the qutrit in $\ket1$. A first $\CC$ takes it to $\ket2$ if the qubit is in $\ket1$. The Clifford phase gate $P$ applies the phase $\omega$ to that branch, and a second $\CC$ restores the qutrit. The net effect on the qubit is
\begin{equation}
T_3=\mathrm{diag}(1,\omega),
\end{equation}
and the qutrit is returned unchanged (Proposition~\ref{prop:t3}). No shorter circuit exists over the alphabet of $\CC$, the identity and the gates $H$, $S$, $S^\dagger$, $F_3$, $P$, $P^\dagger$, $X_3$ and $X_3^\dagger$. We show this by extending the formulation used for compiling braids~\cite{Burke2024,Rytir2026} to a mixed-integer quadratic program, whose convex and phase-invariant objective vanishes exactly when a circuit implements the target without leakage. For $T_3$ the solver certifies that every circuit of depth at most four has objective at least $0.268$, and it finds the circuit above at depth five in under $4$\,s. For the gate $T$, which Theorem~\ref{thm:galois} rules out, the best circuit of depth six has infidelity $8.6\times10^{-3}$ (Sec.~\ref{app:miqp}). Since $S^\dagger T_3=\mathrm{diag}(1,e^{i\pi/6})\equiv T_{12}$, with $S$ here the qubit phase gate, a theorem of exact synthesis~\cite{Forest2015} extends the result to \emph{every} single-qubit unitary with entries in $\Z[\tfrac12,e^{i\pi/6}]$, at a cost of two $\CC$ per $T_{12}$ (Corollary~\ref{cor:g12}). In the irrep surface code for $S_3$ of Ref.~\cite{FU_Li2026irrep}, a code for the same phase whose logical qubit carries the two-dimensional irreducible representation of $S_3$, the gate $T_3$ is transversal.
 
\subsection{Arithmetic obstructions}
 
Apart from the factor $1/\sqrt2$ of the Hadamard gate, every matrix element in our gate set is built from rational numbers, $i$ and $\sqrt3$. Consider the substitution $\sqrt2\to-\sqrt2$, which preserves every algebraic relation among these numbers; formally, it is an element of a Galois group. It changes the sign of each Hadamard gate, leaves every other gate and every Pauli projector unchanged, and preserves every stabiliser input up to sign. Every circuit of these gates on stabiliser inputs, with Pauli measurements and whatever their outcomes, is therefore preserved up to an overall sign. The gate $T$, whose entry $e^{i\pi/4}$ equals $(1+i)/\sqrt2$, is mapped to $\mathrm{diag}(1,-e^{i\pi/4})$. Hence no such circuit gives the gate $T$ or the state $\ket T$ exactly, even with Pauli measurements and postselection (Theorem~\ref{thm:galois}). In short, the gate set cannot tell $\sqrt2$ from $-\sqrt2$. The obstruction is a property of this gate set. In a Clifford stabiliser code for the twisted $\Z_2^3$ gauge theory, a phase equivalent to $D(D_4)$, the gate $T$ is transversal~\cite{CliffordHierarchyCodes2025}, as it is in an irrep surface code for $D_4$~\cite{FU_Li2026irrep}. The state $(3\ket0+\ket1)/\sqrt{10}$, which Sajith \emph{et al.}\ prepare with $\CC$ when a measurement outcome signals success~\cite{Sajith2026}, is consistent with this theorem, since it equals $R_y(\pi/2)V\ket0$ with $V=(2\ID+iY)/\sqrt5$ (Proposition~\ref{prop:vstate}), and its projector has rational entries.
 
The entries of CCZ are integers, so this symmetry says nothing about CCZ. Arithmetic modulo~$3$ does. Just as an integer sum may be checked by casting out nines, a quantum circuit may be checked by reducing its entries modulo the prime $\mathfrak p$ above $3$ in the ring $\Z[e^{i\pi/6}]$. Modulo $\mathfrak p$ we have $\omega\equiv1$, so the non-Clifford gate $T_{12}=S^\dagger T_3$ is congruent to the Clifford gate $S^\dagger$. If no gate couples two qutrits, $\CC$ becomes trivial as well, and the reason is the strange state itself. On the lattice generated by the qutrit stabiliser states, reduced modulo $\mathfrak p$, the line spanned by $\sqrt2\,\ket S=\ket1-\ket2$ is invariant under every Clifford gate, and $C$ changes each vector only by an element of this line. On the quotient by the line, $\CC$ is therefore the identity. It follows that any qubit gate implemented exactly by a unitary circuit, with the qutrits returned in $\ket0$, is proportional to a Clifford gate modulo $\mathfrak p$ (Theorem~\ref{thm:mod3}). CCZ is not. Under these conditions an exact CCZ or controlled-$S$ gate is impossible with any number of clean ancillas (initialised and returned in $\ket0$), and so is a unitary preparation of $\ket S$ (Corollary~\ref{cor:nogo}). This obstruction, too, is a property of the gate set. In codes built from copies of $D(D_4)$ and $D(\Z_2)$, CCZ and every multi-controlled $Z$ gate are transversal~\cite{WarmanSchaferNameki2026}, and so is CCZ in an irrep surface code~\cite{FU_Li2026irrep}.
 
For qubit circuits the argument holds more generally. Let $p$ be an odd prime, $n=4p^a$ with $a\ge1$, and $T_n=\mathrm{diag}(1,e^{2\pi i/n})$. Modulo a prime above $p$, $T_n$ is congruent to $S$ or $S^\dagger$, and so circuits of Clifford gates and $T_n$ with clean ancillas cannot implement CCZ (Corollary~\ref{cor:nogo}). Amy \emph{et al.}~\cite{Amy2024cyclo} showed, for $n$ a power of two, that such circuits realise every unitary with entries in $\Z[\frac12,e^{2\pi i/n}]$, and asked whether their result ``can \ldots\ be generalized to Clifford-cyclotomic gate sets of degree $n\neq2^k$'', or whether ``such an extension [can] be shown to be impossible''~\cite[Sec.~5]{Amy2024cyclo}. Dinh and Ross extended it to $n=3\cdot2^k$ with $k\ge3$~\cite{DinhRoss2025}. The entries of CCZ are integers, so our result shows that the extension is impossible for every $n=4p^a$, that is, for $n=12,20,28,36,\dots$ In particular, it fails at $n=12=3\cdot2^2$, the case $k=2$ just below the range of Ref.~\cite{DinhRoss2025}.
 
\subsection{Catalytic CCZ}
 
The modulo-$3$ obstruction disappears when two qutrits are coupled by the gate $\mathrm{CSUM}\ket j\ket k=\ket j\ket{j+k}$. No quotient on which $\CC$ is trivial survives, and, up to phases, every two-qutrit Clifford gate can be controlled by a qubit using $\CC$ gates (Sec.~\ref{app:padic}). To make use of this, suppose that a qutrit could be brought to $\ket S$ when $a=b=1$ and left in $\ket0$ otherwise. Since $C$ fixes $\ket0$ and reverses the sign of $\ket S$, a single $\CC$ controlled by a third qubit $t$ would then multiply the state by $(-1)^{abt}$, which is the action of CCZ. With uncoupled qutrits, no unitary circuit can prepare $\ket S$ from clean ancillas. It is enough, however, to \emph{move} a copy of $\ket S$ that is already present.
 
Let a second qutrit hold one copy of $\ket S$, the catalyst. We need an operation that transfers it to the first qutrit if and only if $a=b=1$, and a group commutator does this. Let $A$ and $B$ be two-qutrit Clifford gates that square to the identity, and write $\Lambda_a(A)$ for $A$ controlled by qubit $a$. The sequence
\begin{equation}
L=\Lambda_a(A)\,\Lambda_b(B)\,\Lambda_a(A)\,\Lambda_b(B)\label{eq:L}
\end{equation}
acts trivially unless both controls are set, since $A^2=B^2=\ID$. If both are set, it performs the commutator $ABAB=[A,B]$. Choose $A\ket j\ket k=\ket{-j}\ket{j+k}$, and let $B$ swap the two qutrits. The controlled version of each is one $\CC$ conjugated by a Clifford gate. Applying $B$, $A$, $B$, $A$ in turn, we find
\begin{equation}
\begin{aligned}
\ket0\ket S&\mapsto\ket S\ket0\mapsto-\ket{S'}\\
&\mapsto\ket{S'}\mapsto-\ket S\ket0 ,
\end{aligned}
\end{equation}
with $\ket{S'}=(\ket1\ket2-\ket2\ket1)/\sqrt2$. Hence $[A,B]\,\ket0\ket S=-\ket S\ket0$, and the catalyst has been transferred. One further $\CC$ applies the sign, and $L^\dagger$ reverses the transfer. The circuit $U=L^\dagger\,\Lambda_t(C)\,L$ satisfies
\begin{equation}
U\ket{abt}\ket0\ket S=(-1)^{abt}\ket{abt}\ket0\ket S .\label{eq:cat}
\end{equation}
This is an exact CCZ that uses $4+1+4=9$ gates $\CC$ and returns the catalyst (Fig.~\ref{fig:cat}, Theorem~\ref{thm:cat}). The catalyst is prepared exactly by one $\CC$ and one measurement. In $(H\otimes\ID)\,\CC\,(H\otimes\ID)\ket0\ket1$, finding the qubit in $\ket1$, which happens with probability one half, signals that the qutrit is in $\ket S$. The measurement evades Theorem~\ref{thm:mod3} because the projection associated with it is not invertible. Once prepared, the catalyst serves for any number of CCZ gates. With two coupled qutrits the catalyst can also be prepared with certainty, and CCZ made exact with clean ancillas (Sec.~\ref{sec:classes}). The least number of $\CC$ gates needed for an exact CCZ is unknown.
 
\subsection{Exactness under different resources}\label{sec:classes}
 
What can be made exactly depends on the resources allowed, and we now fix them. A circuit consists of gates from $\G$, on any number of qubits and qutrits, acting on stabiliser inputs. In class $U$ it is unitary, and every ancilla is initialised and returned in $\ket0$. Class $K$ allows in addition a catalyst, here $\ket S$, which must be returned exactly. Class $R$ allows resets to $\ket0$ with no record of the outcome. A reset amounts to discarding a system and supplying a fresh one, so class $R$ consists of unitary circuits whose ancillas may end in a junk state. Class $M$ allows Pauli measurements and Clifford feedforward, and asks for the target with probability one within a bounded number of steps, while class $P$ accepts a heralded success with smaller probability. Thus $U\subseteq R\subseteq M\subseteq P$ and $U\subseteq K$. A subscript $0$ means that no gate acts on two qutrits, and a subscript $1$ that qutrits may be coupled by CSUM. Table~\ref{tab:classes} gives the answer for every target and class. Its entries for $T$, and for uncoupled unitary circuits, come from Theorems~\ref{thm:galois} and~\ref{thm:mod3}, and the remainder of this subsection explains the others.
 
\begin{table*}[t]
\caption{Exact targets of the $D(S_3)$ gate set, by class of resources (Sec.~\ref{sec:classes}). Each entry gives the answer for uncoupled and for coupled qutrits, separated by a slash. Numbers are the $\CC$ counts of a first gate or state; in every coupled class a further CCZ costs nine. In the row for CCZ and CS the numbers are for CCZ. The known circuits for CS use two CCZ gates with one catalyst, and so cost nine more, for example $30$ in class $U_1$. In class $K$ the catalyst is $\ket S$, and for the target $\ket S$ the class asks for a second copy. The entries marked $^a$ cover qubit measurements only. The last column lists the results used.}
\label{tab:classes}
\begin{ruledtabular}
\begin{tabular}{lcccccl}
Target & $U$ & $K$ & $R$ & $M$ & $P$ & Results\\
\colrule
$T_3$, $T_{12}$, $U_2(\Z[\frac12,\zeta_{12}])$ & yes / yes & yes / yes & yes / yes & yes / yes & yes / yes & \ref{prop:t3}, \ref{cor:g12}\\
$T$, $\ket T$ & no / no & no / no & no / no & no / no & no / no & \ref{thm:galois}\\
CCZ, CS & no / yes, 21 & no / yes, 9 & no / yes, 15 & no$^a$ / yes, 11 & open / yes & \ref{cor:nogo}, \ref{thm:cat}, \ref{cor:cleanccz}, \ref{thm:uncoupled}\\
$\ket S$ & no / no & no / no & no / yes, 6 & no$^a$ / yes, 2 & yes, 1 / yes, 1 & \ref{thm:cat}, \ref{thm:det}, \ref{thm:noclean}, \ref{thm:uncoupled}\\
\end{tabular}
\end{ruledtabular}
\end{table*}
 
\paragraph*{The catalyst with certainty.} A measurement of an involution $G$ needs one controlled gate $\Lambda(G)$ and a qubit prepared in $\ket+$ and measured in the $X$ basis. If $G=hC_1h^\dagger$, with $C_1=C\otimes\ID$ and $h$ a two-qutrit Clifford gate, then $\Lambda(G)=h\,\CC\,h^\dagger$ costs one $\CC$, and $h^\dagger$ maps the $-1$ eigenspace of $G$ onto $\ket S\otimes\C^3$. Start from the stabiliser state $\ket s=\tfrac13\sum_{j,k}\omega^{jk+2j^2}\ket j\ket k$ and measure $C_1$. With probability $\tfrac13$ the outcome is $-1$, and the qutrits are left in $\ket S\ket S$. Otherwise measure SWAP, which is conjugate to $C_1$. The outcome $-1$, again with probability $\tfrac13$, leaves an antisymmetric state, and the outcome $+1$ leaves a state in the $-1$ eigenspace of a third involution conjugate to $C_1$. In each case a Clifford gate brings $\ket S$ to the first qutrit (Theorem~\ref{thm:det}). The catalyst is thus prepared with certainty by two $\CC$ gates and two measurements, and $\tfrac43$ copies are obtained on average. With uncoupled qutrits and qubit measurements this cannot be done (Theorem~\ref{thm:uncoupled}). There, repeating the heralded preparation, with a gate $Z_3$ after each failure, succeeds within $k$ attempts with probability $1-2\cdot4^{-k}$, which tends to one but never reaches it (Proposition~\ref{prop:rus}).
 
\paragraph*{CCZ with clean ancillas.} The deterministic preparation can be run without measurement. The two measured qubits are kept, and each Clifford correction is applied under the control of the qubit that would have recorded the relevant outcome. Every correction needed is a product of two involutions conjugate to $C_1$, each controlled by one $\CC$. In all, six $\CC$ gates map $\ket{00}\ket{00}$ to $\ket S\otimes\ket J$, with a junk state $\ket J$ of the second qutrit and the two qubits. The catalytic circuit, followed by the preparation in reverse, then returns the junk to $\ket0$. This gives CCZ exactly with clean ancillas, using $6+9+6=21$ gates $\CC$ (Corollary~\ref{cor:cleanccz}). In a longer circuit the preparation is done once, and each CCZ costs nine. The gate CS is obtained from two CCZ gates between one preparation and its reverse, with $6+9+9+6=30$ gates $\CC$. Hence CCZ, CS and controlled-$T_{12}$, which Corollary~\ref{cor:nogo} excludes for uncoupled qutrits, are exact with clean ancillas once two qutrits are coupled.
 
\paragraph*{The junk cannot be removed.} The state $\ket S$ itself cannot be prepared with clean ancillas, and the reason is again arithmetic. Let $\Lat$ be a lattice that every gate preserves. Then the \emph{dual valuation} $\lambda(v)=\min_{w\in\Lat}v_{\mathfrak p}(\langle v|w\rangle)$ is unchanged by every unitary circuit. Take for $\Lat$ the span of the states $\ket x\otimes\ket w$, with $\ket x$ a qubit basis state and $\ket w$ an $m$-qutrit stabiliser state, coupled or not. Then $\lambda(\ket{0^m})=-m$, attained against $\ket+^{\otimes m}$, whereas $\lambda(\ket S\ket{0^{m-1}})\ge1-m$. The reason is that $\langle S\,0\cdots0|w\rangle$ is a difference of two amplitudes of $\ket w$, and the amplitudes of a stabiliser state supported on $3^r$ points are $3^{-r/2}$ times roots of unity (Theorem~\ref{thm:noclean}). Thus no unitary circuit with clean ancillas prepares $\ket S$, and none copies it from one qutrit to another, so that the entry for $\ket S$ in class $K$ is negative as well. The strange state therefore separates $U_1$ from $R_1$. Lo \emph{et al.}\ found a separation of the same shape for fusion in quantum doubles: no unitary circuit, even one assisted by a catalytic ancilla, fuses anyons of unknown type, whereas a single reset suffices~\cite{LoSajith2026rewire}. Here, too, a reset of the junk is all that the unitary circuit lacks.
 
\paragraph*{Uncoupled qutrits.} Without coupling, every entry for CCZ and $\ket S$ is negative, apart from the heralded preparation of $\ket S$ and the open entry for CCZ in class $P_0$. The quotient used for Theorem~\ref{thm:mod3} has a finer structure. Let $N_k$ be spanned, modulo $\mathfrak p$, by the tensors with at least $k$ factors in the line $\langle u\rangle$ spanned by $\sqrt2\ket S$. Every gate preserves each $N_k$, so a unitary circuit, even one that leaves junk, cannot increase the number of copies of $\ket S$. On the quotient $N_k/N_{k+1}$ the gate $\CC$ acts as the identity or, if its target holds a copy of $\ket S$, as $Z$ on its control qubit. This excludes CCZ, CS and controlled-$T_{12}$ from unitary circuits that leave junk or consume copies of $\ket S$. The dual valuation shows that a protocol which succeeds with probability one has a branch that survives in the quotient, and so the same targets, and $\ket S$, are excluded from protocols with qubit measurements that succeed with probability one (Theorem~\ref{thm:uncoupled}). Coupling is therefore needed for the catalytic circuit and for the deterministic preparation alike.
 
\paragraph*{The gate $T$.} The Galois symmetry of Theorem~\ref{thm:galois} survives resets, whose Kraus operators $\ket0\bra j$ have rational entries, and catalysts that $\sigma$ fixes up to sign, among them $\ket S$, which $\sigma$ maps to $-\ket S$. Hence $T$ and $\ket T$ are excluded from every class.
 
\subsection{Resource estimates}
 
We take the $11{,}033$-qubit design of Cain \emph{et al.}~\cite{Cain2026} for RSA-2048 and change only the source of its $\ket\CCZ$ states. The gadget takes the place of distillation, and its output states are teleported into the computation as before. The machine consumes one Toffoli gate every $\approx573$ cycles (at processor distance $20$). A $D_4$ gadget needs only about $d_g\le21$ rounds per CCZ, and the catalytic gadget at most about $300$ in the best case, so a single gadget is enough. We choose the smallest gadget distance $d_g$ at which its error is below $10^{-10}$, and include one code block of $367$ qubits as an output buffer (Model~\ref{prop:res}). The result depends on a single parameter, the suppression factor $\kappa$. A surface code at a physical error rate of $10^{-3}$ has $\kappa\approx10$, and halving the effective error rate, which might be achieved if most errors are atom losses detected as they occur~\cite{Cain2026}, would double it to about $20$. For the non-Abelian stages $\kappa$ has not been determined. Thresholds have been proved, but the bounds are very small~\cite{Davydova2025,FU_LyonsBrown2026}.
 
\begin{table}[t]
\caption{Total qubits for RSA-2048 when the factory of the $11{,}033$-qubit design~\cite{Cain2026} is replaced by one non-Abelian gadget and a $367$-qubit buffer, if the non-Abelian stage suppresses errors by a factor $\kappa$ for each increase of two in the distance $d_g$. A conventional factory matched to the rate of consumption needs $10{,}376$. The $D(S_3)$ column is a best case.}
\label{tab:res}
\begin{ruledtabular}
\begin{tabular}{rrrrr}
 & \multicolumn{2}{c}{$D_4$, native CCZ} & \multicolumn{2}{c}{$D(S_3)$, catalytic CCZ}\\
$\kappa$ & $d_g$ & total & $d_g$ & total\\
\colrule
10 & 21 & 10{,}818 & 25 & 13{,}520\\
20 & 17 & 10{,}134 & 19 & 11{,}540\\
30 & 15 & 9{,}846 & 17 & 11{,}000\\
50 & 13 & 9{,}594 & 13 & 10{,}100\\
100 & 11 & 9{,}378 & 11 & 9{,}740\\
300 & 9 & 9{,}198 & 9 & 9{,}440\\
\end{tabular}
\end{ruledtabular}
\end{table}
 
Table~\ref{tab:res} lists the totals. For $\kappa=20$--$30$ the native CCZ of $D_4$ requires $9{,}846$--$10{,}134$ qubits, $8$--$11\%$ fewer than the $11{,}033$ of Cain \emph{et al.}, whose factory it replaces. Against a conventional factory matched to the rate of consumption, which requires $10{,}376$, the saving is $2$--$5\%$. If the processor can consume the output of the gadget directly, without the buffer, the totals fall to $9.5$--$9.8\times10^3$, and the savings rise to $11$--$14\%$ and $6$--$9\%$ respectively. To reach about $8{,}800$ qubits, against $8{,}468$ with no factory at all, one needs both direct consumption and $\kappa\approx300$.
 
In the best case the exact catalytic CCZ requires $11{,}000$--$11{,}540$ qubits at $\kappa=20$--$30$, which is no real improvement on $11{,}033$. The gadget keeps five code patches active through nine sweeps. A sweep is one passage of the qubit code across a qutrit code and lasts about $d_g$ rounds. In all, the gadget uses about eighteen times the spacetime volume of the $D_4$ gadget at equal distance, and it does better than the rate-matched factory only for $\kappa\gtrsim50$. In this estimate the catalyst is prepared afresh before each CCZ, which adds less to the error budget than storing it while the gadget is idle (Sec.~\ref{app:res}). The baseline is also likely to improve. The detection of losses that would increase $\kappa$ would help cultivation as well~\cite{Vaknin2025,ChenRP2025}, and $\ket T$ states cultivated to an error of $10^{-10}$ would reduce the factory to its cultivation patches.
 
\subsection{Outline}
 
The remainder of the paper is arranged as follows. Section~\ref{app:topology} states the earlier results on which this work rests and gives a dictionary between codes and phases, and Sec.~\ref{app:ds3} summarises the $D(S_3)$ protocol. Section~\ref{sec:results} states our results precisely, with sketches of the proofs. Sections~\ref{app:dense}, \ref{app:galois} and~\ref{app:padic} prove Theorems~\ref{thm:dense}, \ref{thm:galois}, \ref{thm:mod3} and~\ref{thm:cat}, Sec.~\ref{app:classes} proves the results of Sec.~\ref{sec:classes}, and Sec.~\ref{app:miqp} describes the mixed-integer compiler. Section~\ref{app:res} gives the resource estimate in full, and Sec.~\ref{sec:discussion} discusses open questions. Appendix~\ref{app:code} lists the code. We use $S$ for the qubit phase gate and $\ket S$ for the strange state.
 
\section{QEC as topological order: prior results and dictionary}\label{app:topology}
 
None of our theorems depends on this section, which collects background material. At the heart of the $\ket\CCZ$ factory is a protocol that converts eight noisy $\ket T$ states into one better $\ket\CCZ$. It uses the $[[8,3,2]]$ code, whose eight qubits may be placed at the corners of a cube. Applying $T$ and $T^\dagger$ to alternate corners acts on the three encoded qubits as CCZ, and any fault on a single corner is detected. The leading undetected errors are therefore faults on two corners, of which there are $28$ pairs, and the output error is $\approx28(2p_T)^2$. Cultivated states with $p_T\approx10^{-6}$ thus give $\ket\CCZ$ states with error $\approx10^{-10}$~\cite{Cain2026}.
 
The theorems of this section are known. They reduce stabiliser codes to topology and bound what locality-preserving gates and distillation can achieve.
 
\begin{theorem}[Topological normal form]\label{thm:normal}
Let $Q$ be an $[[n,k,d]]$ qubit stabiliser code.
\begin{enumerate}
\item[(i)] There is a $[[4n,2k,2d]]$ CSS code $\tilde Q$ obtained from $Q$ by a locality-preserving map~\cite{BLT2010}. (It is a different code, with twice as many logical qubits; $Q$ is not encoded in it.)
\item[(ii)] A CSS code with checks $H_X,H_Z$, $H_XH_Z^{\mathsf T}=0$, is the ground space of the $\Z_2$ gauge theory (toric code) on the complex $E_2\xrightarrow{H_Z^{\mathsf T}}E_1\xrightarrow{H_X}E_0$. Its logical operators are $H_1(E)\oplus H^1(E)$, and $d$ is the smaller of the systole and cosystole~\cite{Dennis2002,Kitaev2003}.
\item[(iii)] If $H_X,H_Z$ are sparse and the complex has a sparse integral lift, there is a closed, simply connected 11-manifold $M$ of bounded local geometry whose $5\!\to\!4\!\to\!3$-handle chain complex is that lift and whose mod-2 4- and 7-systoles are $\Theta$ of the code's systole and cosystole~\cite{FreedmanHastings2021}.
\item[(iv)] If $Q$ is a two-dimensional translation-invariant topological code on qudits of prime dimension $p$, it is equivalent, by a locality-preserving Clifford circuit for $p=2$ or a Clifford quantum cellular automaton for general $p$, together with ancillas, to finitely many copies of the $\Z_p$ toric code~\cite{BombinDuclosPoulin2012,Haah2021}.
\end{enumerate}
\end{theorem}
 
The same reduction covers dynamics. Floquet codes are sequences of anyon condensations~\cite{HastingsHaah2021,Aasen2022,Kesselring2024}, and fault-tolerant circuits are themselves chain complexes~\cite{RHG2007,Bolt2016,BombinFTComplexes,DelfossePaetznick2023}.
 
\begin{corollary}[\cite{BravyiKoenig2013,PastawskiYoshida2015,WebsterBartlett2018}]\label{cor:bk}
Every locality-preserving logical unitary of a $D$-dimensional topological Pauli stabiliser code lies in the $D$th level of the Clifford hierarchy. In particular, in two dimensions such unitaries are Clifford.
\end{corollary}
 
\noindent Here the first level of the hierarchy is the Pauli group, the second is the Clifford group, and each level maps Paulis into the level below. The hypothesis is geometric, in that the checks must be local on a $D$-dimensional lattice. High-rate qLDPC codes, such as the bb18 blocks of Ref.~\cite{Cain2026}, need not satisfy it, although Theorem~\ref{thm:normal} applies to them. Zhu, Kobayashi and Hsin obtain native non-Clifford gates on constant-rate hypergraph-product codes, the products of two classical codes, by an addressable gauging measurement, and use it to prepare many magic states in parallel~\cite{ZhuKobayashiHsin2026}.
 
\begin{theorem}[\cite{BaladaMarecek2026}]\label{thm:bm}
Suppose that no Pauli operator other than the identity fixes the target. Any stabiliser protocol that tolerates a set of input fault patterns, however adaptive, postselected or multistage, can be replaced by a projection onto one stabiliser code followed by a Clifford decoding. For rational targets such as $\CCZ$ and noisy single-qubit $\ket T$ inputs, a fault pattern is harmful exactly when its complement is. A $\CCZ$ state with suppression order two needs at least eight noisy $\ket T$ inputs, and eight suffice.
\end{theorem}
 
\noindent The lower bound of eight is computer-assisted~\cite{BaladaMarecek2026}. It assumes independent faults on the inputs and ideal Clifford operations.
 
\begin{corollary}\label{cor:factory}
Among stabiliser protocols of suppression order two that consume noisy single-qubit $\ket T$ states, the $8T\to\CCZ$ stage of Ref.~\cite{Cain2026} uses the fewest inputs. To remove it one therefore needs either better inputs, for instance $\ket T$ states cultivated to $\approx10^{-10}$ so that order one suffices, or a logical non-Clifford operation that is not a stabiliser operation.
\end{corollary}
 
\noindent It is the number of inputs that is optimal. The footprint can still be reduced by producing $\ket\CCZ$ more slowly, as in the throughput-matched factory of Sec.~\ref{app:res}. The automorphism $\sigma$ of Theorem~\ref{thm:galois} is precisely the one that pairs fault patterns with their complements in Theorem~\ref{thm:bm}~\cite{BaladaMarecek2026}, and it preserves every circuit over the $D(S_3)$ gate set up to sign.
 
\paragraph*{Proof of Theorem~\ref{thm:normal}.}
\emph{(i)} Map each single-qubit Pauli operator to four bits,
\[
\ID\mapsto0000,\quad X\mapsto1100,\quad Z\mapsto1010,\quad Y\mapsto0110 ,
\]
and an $n$-qubit Pauli operator, up to phase, to the concatenation $\phi\in\F_2^{4n}$ of its $n$ blocks. The map is linear, and two blocks have odd overlap exactly when the corresponding Paulis anticommute, so $\phi$ carries the symplectic form to the dot product. Let $W\subset\F_2^{4n}$ be spanned by the images of the stabilisers of $Q$ and by the $n$ block parities $1111$. Any two elements of $W$ have even overlap, so $W\subseteq W^\perp$, and $\dim W=(n-k)+n$. The CSS code $\tilde Q$ whose $X$ and $Z$ checks are both $W$ has $4n$ qubits and encodes $4n-2(2n-k)=2k$. A vector orthogonal to all block parities has even weight in each block and is therefore, up to block parities, the image of a Pauli operator. If it also lies in $W^\perp$, that operator commutes with the stabilisers of $Q$, and it is a stabiliser of $Q$ exactly when the vector lies in $W$. A nontrivial logical operator of $\tilde Q$ thus comes from a nontrivial logical operator of $Q$, on at least $d$ qubits, and each of these contributes a block of weight two. The bound is attained, so the distance is $2d$. Both maps act block by block and preserve locality up to a constant. This is the map of Bravyi, Terhal and Leemhuis~\cite[Sec.~5, Cor.~1]{BLT2010}, who arrive at it through Majorana codes.
\emph{(ii)} Put qubits on $E_1=\F_2^n$, $X$-checks on $E_0$ and $Z$-checks on $E_2$, with $\partial_1=H_X$ and $\partial_2=H_Z^{\mathsf T}$. Then $\partial_1\partial_2=H_XH_Z^{\mathsf T}=0$. A $Z$-type Pauli $Z^v$ commutes with all $X$-checks if and only if $v\in\ker\partial_1$, and it is a stabiliser if and only if $v\in\operatorname{im}\partial_2$. The logical $Z$ operators are therefore $H_1(E)=\ker\partial_1/\operatorname{im}\partial_2$, and dually the logical $X$ operators are $H^1(E)=\ker\partial_2^{\mathsf T}/\operatorname{im}\partial_1^{\mathsf T}$, the cohomology of the dual cochain complex. The Hamiltonian $-\sum_{c}X^{\partial_1^{\mathsf T} c}-\sum_{f}Z^{\partial_2 f}$, with $c$ and $f$ running over the standard basis vectors of $E_0$ and $E_2$ (the rows of $H_X$ and $H_Z$), is the $\Z_2$ gauge theory on $E$, which for a surface cellulation is Kitaev's toric code~\cite{Kitaev2003,Dennis2002}.
\emph{(iii)} This is Theorem~1.2.1 of Ref.~\cite{FreedmanHastings2021}, which needs a sparse lift $\tilde E$ over $\Z$ with $\tilde\partial^2=0$. Such a lift exists for many codes, among them the lifted-product codes used there, but its existence is not automatic. Statements below about manifolds carry this hypothesis.
\emph{(iv)} Bomb\'in, Duclos-Cianci and Poulin proved this for qubits by a local Clifford circuit~\cite{BombinDuclosPoulin2012}, and Haah for qudits of prime dimension, up to Clifford quantum cellular automata and ancillas~\cite{Haah2021}.\hfill$\square$
 
\paragraph*{Dictionary.} Table~\ref{tab:dict} summarises the correspondence used in this paper.
 
\begin{table*}[t]
\caption{QEC notions and their topological counterparts.}
\label{tab:dict}
\begin{ruledtabular}
\begin{tabular}{lp{0.42\textwidth}l}
QEC & Topology / TQFT & References\\
\colrule
CSS code, $[[n,k,d]]$ & $\Z_2$ gauge theory on a 3-term complex, with $k=\dim H_1$ and $d=\min(\mathrm{sys},\mathrm{cosys})$ & \cite{Dennis2002,FreedmanHastings2021}\\
qLDPC code with a sparse $\Z$-lift & complex realised by an 11-manifold of bounded geometry & \cite{FreedmanHastings2021}\\
2D translation-invariant code, prime $p$ & copies of $D(\Z_p)$, up to Clifford QCA and ancillas & \cite{BombinDuclosPoulin2012,Haah2021}\\
Pauli stabiliser model & Abelian TQFT with a gapped boundary, incl.\ twisted doubles & \cite{Ellison2022}\\
Clifford-hierarchy stabiliser code & Dijkgraaf--Witten gauge theory, possibly twisted or non-Abelian & \cite{CliffordHierarchyCodes2025,WarmanSchaferNameki2026}\\
irrep surface code & $D(G)$ with boundaries fixed by a projective irreducible representation of $G$ & \cite{FU_Li2026irrep}\\
logical Pauli & anyon string, i.e., a (co)homology class & \cite{Kitaev2003}\\
logical Clifford (locality-preserving) & anyon automorphism, twist defect, fold, Dehn twist & \cite{Bombin2010twist,Yoshida2015,WebsterBartlett2018,FU_LiSong2026}\\
Floquet code & periodic sequence of condensations / automorphisms & \cite{HastingsHaah2021,Aasen2022,Kesselring2024,DavydovaDynAut2024}\\
fault-tolerant circuit & spacetime complex, foliation, ZX diagram & \cite{RHG2007,Bolt2016,BombinFTComplexes,BombinZX2024,DelfossePaetznick2023}\\
transversal non-Clifford (qLDPC) & cup products / cohomology operations & \cite{Zhu2023hs,CupsGates2024,HsinKobayashiZhu2024,Lin2024sheaves}\\
non-Abelian qLDPC code & non-Abelian TQFT on a chain complex, reached by gauging measurement & \cite{FU_Christos2026,ZhuKobayashiHsin2026}\\
non-Clifford by code switching & gauging into a non-Abelian $D(G)$, then ungauging & \cite{Sajith2026,HuangChen2025,Davydova2025,WarmanSchaferNameki2025,HuangWarman2025,FU_Manjunath2026,CliffordHierarchyCodes2025}\\
\end{tabular}
\end{ruledtabular}
\end{table*}
 
\begin{remark}
Corollary~\ref{cor:bk} concerns locality-preserving unitaries of a fixed stabiliser code. The protocols in the last row of Table~\ref{tab:dict} evade it by changing the code. For $O(d)$ rounds the state lies in a non-Abelian phase that no Pauli stabiliser code realises. The phase has a Clifford stabiliser code space~\cite{Davydova2025} or a commuting-projector Hamiltonian~\cite{Sajith2026}. A Clifford stabiliser code can escape Corollary~\ref{cor:bk} without any change of code. Kobayashi, Zhu and Hsin construct such codes for the twisted $\Z_2^3$ gauge theory, with transversal logical $T$ and CS gates in two dimensions, one level higher than the corollary allows for Pauli stabiliser codes, and they prepare $\ket T$ in $O(d)$ rounds by switching into such a code from a folded surface code~\cite{CliffordHierarchyCodes2025}. Warman and Sch\"afer-Nameki remove the limit on the level altogether. In codes built from copies of $D(D_4)$ and $D(\Z_2)$, with Clifford stabilisers, the logical gate $C^{k-1}Z$, which lies at level $k$ of the hierarchy, is implemented exactly by a depth-one circuit of physical $Z$ or CZ gates for every $k\ge3$, the case $k=3$ being CCZ~\cite{WarmanSchaferNameki2026}. Li \emph{et al.}\ go further. For any finite group of gates whose only commuting operators are scalars, they construct an irrep surface code, a quantum double $D(G)$ with boundaries fixed by a projective irreducible representation of $G$, in which every gate of the group is transversal~\cite{FU_Li2026irrep}. For $G=S_3$ the transversal gates include $X$, $Z$ and $T_3$. With the Clifford gates of a surface code, reached by lattice surgery, they give every single-qubit unitary over $\Z[\tfrac12,\zeta_{12}]$~\cite{Forest2015}. Since $T_3=ST_{12}$, the argument of Theorem~\ref{thm:galois} and Corollary~\ref{cor:nogo}, setting (i) with $n=12$, apply to these circuits as well, so that neither $T$ nor, in a unitary circuit with clean ancillas, CCZ is exact. The same holds for the dihedral group $D_q$, with $q=p^a$ an odd prime power, whose code has the transversal gate $\mathrm{diag}(1,e^{2\pi i/q})=T_{4q}^4$, with $n=4q$. The irrep surface code for $D_4$, on the other hand, has a transversal $T$, and another, encoding three qubits, a transversal CCZ~\cite{FU_Li2026irrep}, so that both obstructions are once more properties of the gate set. In three dimensions the analogous gates are transversal, namely $T$ on the tetrahedral colour codes used in Ref.~\cite{Bombin2018}, and $\CCZ$ on three copies of the surface code in Ref.~\cite{Brown2020}. Reference~\cite{Davydova2025} shows its approach to be equivalent to earlier proposals in which a two-dimensional array reproduces, over time, the action of a transversal gate of a three-dimensional stabiliser code.
\end{remark}
 
\section{The $D(S_3)$ protocol and its magic state}\label{app:ds3}
 
\begin{figure*}[t]
\centering
\definecolor{qocA}{rgb}{0.00,0.45,0.70}
\definecolor{qocB}{rgb}{0.90,0.60,0.00}
\definecolor{qocC}{rgb}{0.00,0.62,0.45}
\definecolor{qocD}{rgb}{0.80,0.40,0.00}
\definecolor{qocE}{rgb}{0.80,0.60,0.70}
\definecolor{qocF}{rgb}{0.35,0.70,0.90}
\begin{tikzpicture}[ink/.style={line width=0.9pt, ndInk}, faint/.style={line width=0.4pt, ndInk!35}, dashedink/.style={line width=0.5pt, ndInk!55, dash pattern=on 2.5pt off 2pt}, vec/.style={->, >=stealth, line width=1.2pt}, note/.style={font=\footnotesize\itshape, text=ndInk!85, align=center}, pointer/.style={->, >=stealth, line width=0.4pt, ndInk!60, shorten >=2pt, shorten <=1pt}, dot/.style={circle, fill=ndInk, inner sep=0pt, minimum size=3.4pt}, wash/.style={fill=ndSky, fill opacity=0.55}, every node/.style={text=ndInk}]
\definecolor{ndInk}{rgb}{0.13,0.13,0.18}
\definecolor{ndPaper}{rgb}{0.99,0.96,0.88}
\definecolor{ndSky}{rgb}{0.84,0.91,0.98}
\definecolor{ndRose}{rgb}{0.98,0.86,0.84}
\definecolor{ndBlue}{rgb}{0.13,0.36,0.66}
\definecolor{ndRed}{rgb}{0.78,0.20,0.16}
\definecolor{ndGold}{rgb}{0.88,0.62,0.10}
\definecolor{ndGreen}{rgb}{0.18,0.52,0.30}
\node[anchor=east, font=\small\itshape] at (-0.25,6.05) {before};
\node[anchor=east, font=\small\itshape] at (-0.25,3.30) {during};
\node[anchor=east, font=\small\itshape] at (-0.25,0.75) {after};
\filldraw[fill=ndSky, draw=ndBlue, line width=0.8pt] (0.00,5.30) rectangle (1.50,6.80);
\filldraw[fill=ndGold!30, draw=ndGold!70!ndInk, line width=0.8pt] (2.00,5.30) rectangle (3.50,6.80);
\node[font=\scriptsize, text=ndBlue] at (0.75,6.98) {$D(\Z_2)$, qubit};
\node[font=\scriptsize, text=ndGold!60!ndInk] at (2.75,6.98) {$D(\Z_3)$, qutrit};
\draw[ndBlue, line width=1.4pt] (0.75,5.38) -- (0.75,6.72);
\node[font=\scriptsize, text=ndBlue] at (0.98,5.55) {$\bar X$};
\filldraw[fill=ndSky, draw=ndBlue, line width=0.8pt] (1.25,2.55) rectangle (2.00,4.05);
\filldraw[fill=ndRose, draw=ndRed, line width=0.8pt] (2.00,2.55) rectangle (2.75,4.05);
\filldraw[fill=ndGold!30, draw=ndGold!70!ndInk, line width=0.8pt] (2.75,2.55) rectangle (3.50,4.05);
\draw[ndInk, line width=1.6pt] (2.00,2.50) -- (2.00,4.10);
\draw[ndInk, line width=1.6pt] (2.75,2.50) -- (2.75,4.10);
\node[font=\scriptsize, text=ndRed] at (2.38,4.23) {$D(S_3)$};
\draw[ndRed, line width=1.6pt] (2.38,2.63) -- (2.38,3.97);
\node[font=\scriptsize, text=ndRed] at (2.38,2.37) {$C$-flux};
\draw[vec, ndInk!70, line width=0.8pt] (1.25,4.50) -- (3.40,4.50);
\node[font=\scriptsize\itshape, anchor=south] at (2.35,4.53) {sweep, column by column: $\approx d$ rounds};
\filldraw[fill=ndGold!30, draw=ndGold!70!ndInk, line width=0.8pt] (2.00,0.00) rectangle (3.50,1.50);
\filldraw[fill=ndSky, draw=ndBlue, line width=0.8pt] (4.00,0.00) rectangle (5.50,1.50);
\node[font=\scriptsize, text=ndGold!50!ndInk] at (2.75,0.75) {$C^{\,z}$};
\draw[ndBlue, line width=1.4pt] (4.75,0.08) -- (4.75,1.42);
\node[font=\scriptsize, text=ndBlue] at (4.98,0.25) {$\bar X$};
\node[note, anchor=west] (n0) at (6.30,6.05) {a qubit and a qutrit surface code,\\ side by side};
\draw[pointer] (n0.west) to[bend right=10] (3.55,6.05);
\node[note, anchor=west, text=ndRed] (n1) at (6.30,3.30) {gauging $C$ in the overlap gives\\ $D(S_3)$, $S_3=\Z_3\rtimes\Z_2$; the qubit's\\ $m$-line becomes a $C$-flux};
\draw[pointer] (n1.west) to[bend right=12] (2.45,3.50);
\node[note, anchor=west] (n3) at (6.30,2.20) {gapped domain walls:\\ $D(\Z_2)|D(S_3)$ and $D(S_3)|D(\Z_3)$};
\draw[pointer] (n3.west) to[bend left=12] (2.78,2.70);
\node[note, anchor=west, text=ndGold!55!ndInk] (n2) at (6.30,0.60) {qutrit code charge-conjugated, $C^{z}$,\\ iff the qubit is in $\ket1$:\\ $\CC=\ket0\bra0\otimes 1+\ket1\bra1\otimes C$\\ $\phantom{\CC}=1-2\,\ket1\bra1\otimes\ket S\bra S$};
\draw[pointer] (n2.west) to[bend left=10] (5.55,0.75);
\node[note, anchor=north west, font=\scriptsize\itshape] at (-1.2,-0.25) {$D(S_3)$: 8 anyons of dimensions 1, 1, 2, 2, 2, 2, 3, 3, total dimension 6 (checked)};
\end{tikzpicture}
\caption{The $\CC$ gate of Ref.~\cite{Sajith2026}, seen from above at three moments. The qubit code slides across the qutrit code. Gauging $C$ in the overlap gives $D(S_3)$, and the $m$-line of the qubit code becomes a $C$-flux. Generated by \texttt{code/fig\_ds3\_sweep.py}, which also checks the reflection form of $\CC$ and the anyon content of $D(S_3)$.}
\label{fig:ds3}
\end{figure*}
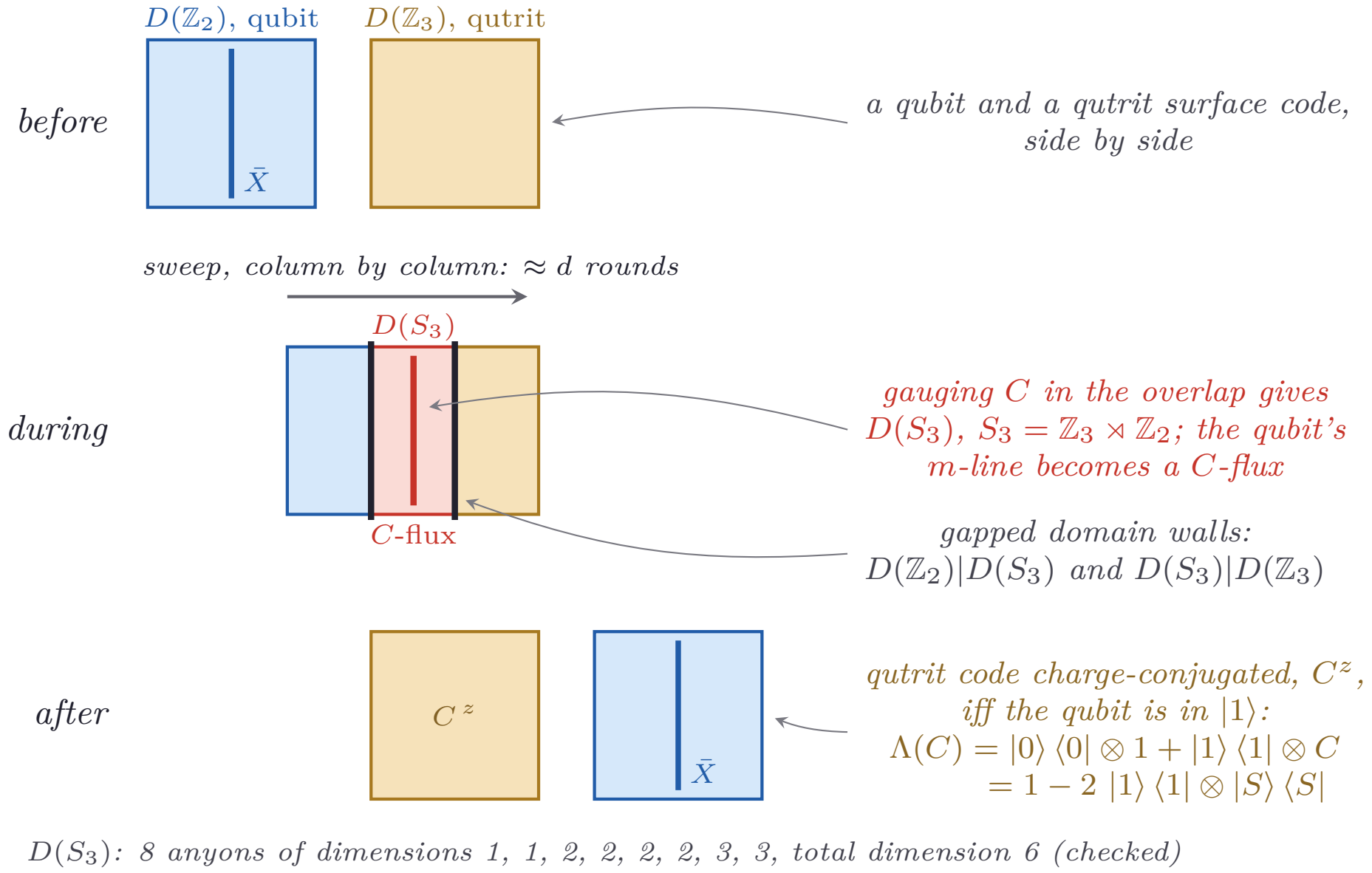

We summarise Ref.~\cite{Sajith2026}. The $\Z_3$ code has the symmetry $U_C=\prod_e C_e$, which implements logical $C$. It is the on-site circuit of the outer automorphism $x\mapsto-x$ of $\Z_3$, which exchanges each anyon with its conjugate. Li and Song give constant-depth circuits for every anyon permutation of a quantum double $D(G)$, and those that come from outer automorphisms of $G$ are on-site~\cite{FU_LiSong2026}. On the overlap with the qubit code, the protocol applies controlled-$C$ entanglers and the $\Z_2$ gauging map, a circuit of finite depth followed by $X$ measurements and feedforward. This prepares $D(S_3)$, separated from $D(\Z_2)$ and $D(\Z_3)$ by gapped domain walls. The logical $\bar X$ of the qubit code, an $m$-line, becomes a $C$-flux, so dragging the qubit code across applies $C$ to the qutrit code exactly when $\bar Z=-1$, which is Eq.~\eqref{eq:cc} (Fig.~\ref{fig:ds3}). Ejection measures $Z$ and applies $C$ by feedforward. Sajith \emph{et al.}\ argue fault tolerance against local stochastic Pauli noise and sketch a heralded decoder, and they leave circuit-level noise open. Later work develops decoders and heralding for non-Abelian doubles~\cite{FU_Sajith2026decoding,FU_Jing2026,FU_Sala2026,FU_Warman2026recovery}. A circuit-level threshold, with a very small provable bound, is known for $D(S_3)$ anyon computation~\cite{FU_LyonsBrown2026}, and $S_3$ order has been realised in hardware~\cite{FU_Lo2026}.
 
\begin{lemma}[$\CC$ is a controlled reflection]
We have $\CC=\ID-2\proj1\otimes\proj S$ with $\ket S=(\ket1-\ket2)/\sqrt2$, the unique $-1$ eigenvector of $C$. Since $\ket S$ is not a stabiliser state, $\CC$ is not Clifford.
\end{lemma}
\begin{proof}
On $\C^3$ we have $C=\ID-2\proj S$, and $\CC=\proj0\otimes\ID+\proj1\otimes C$. If $\CC$ were Clifford, it would map $X\otimes\ID$ to a Pauli operator. But $\CC(X\otimes\ID)\CC=X\otimes C$, which is not a Pauli operator.
\end{proof}
 
\begin{proposition}[Their magic state is a $V$ state]\label{prop:vstate}
Let $V=(2\ID+iY)/\sqrt5$, a $V$-basis gate~\cite{BGS2013}. Then $(3\ket0+\ket1)/\sqrt{10}=R_y(\pi/2)\,V\ket0$, and $R_y(\pi/2)$ is a Clifford gate. Injecting this state therefore gives $V^{\pm1}$ up to Clifford gates, with success probability $5/9$ per attempt in Ref.~\cite{Sajith2026}. Clifford+$V$ is universal and has an optimal number-theoretic synthesis~\cite{BGS2013}.
\end{proposition}
\begin{proof}
Write $SU(2)\ni a\ID+b(-iX)+c(-iY)+e(-iZ)$ as the quaternion $a+bi+cj+ek$. Then $(3+j)/\sqrt{10}=\frac{1+j}{\sqrt2}\cdot\frac{2-j}{\sqrt5}$, and $(1+j)/\sqrt2=R_y(\pi/2)$ maps $Z\mapsto X$ and $X\mapsto -Z$. The identity is verified symbolically in \texttt{code/v\_gate\_identity.py}.
\end{proof}
 
\section{Main results}\label{sec:results}
 
\paragraph*{Conventions.} Qutrit indices are taken mod~$3$, and $F_3\ket j=\sum_k\omega^{jk}\ket k/\sqrt3$ is the Fourier gate, so that $C=F_3^2$. We write $\mathrm{CSUM}\ket j\ket k=\ket j\ket{j+k}$. The gate $\CC_{t,q}$ has control qubit $t$ and target qutrit $q$, and is written $\Lambda_t(C)$ when the target is clear. We denote by $\Cl_2$ and $\Cl_3$ the single-qubit and single-qutrit Clifford groups, and put $\G=\langle\Cl_2\otimes\Cl_3,\CC\rangle$. We write $\zeta_n=e^{2\pi i/n}$, $T_n=\mathrm{diag}(1,\zeta_n)$, and $U_2(R)$ for the group of $2\times2$ unitaries with entries in the ring $R$. The ring $\Z[\zeta_{12}]$ has a unique prime above $3$; its square is $(3)$, and its residue field is $\F_9$. With $H'=\zeta_8H$, every gate of the $D(S_3)$ set has entries in $\Q(\zeta_{12})$. Complete proofs are given in Secs.~\ref{app:dense}, \ref{app:galois} and~\ref{app:padic}.
 
\begin{theorem}[Density]\label{thm:dense}
The closure of $\G$ contains $SU(6)$.
\end{theorem}
\begin{proof}[Sketch of proof]
Under $\Cl_2\otimes\Cl_3$, the Lie algebra $\mathfrak{sl}(6)$ splits into three irreducible summands, of dimensions $3$, $8$ and $24$, and $\CC$ mixes them all. Hence $\G$ acts irreducibly, and its closure is either finite, modulo phases, or contains $SU(6)$. It is not finite. The gate $W=\CC(H\otimes P)$ has the eigenvalue $1$ and an eigenvalue $\lambda$ such that $\lambda^2$ is a root of the irreducible polynomial $4z^4-6z^3+5z^2-6z+4$. This polynomial is not monic over $\Z$, so $\lambda$ is not a root of unity~\cite{GrossAudenaertEisert2007,SawickiKarnas2017}.
\end{proof}
 
\begin{proposition}[Exact $T_3$]\label{prop:t3}
For every qubit state $\ket\psi$, $(\ID\otimes X_3^\dagger)\,\CC\,(\ID\otimes P)\,\CC\,(\ID\otimes X_3)\,\ket\psi\ket0=(T_3\ket\psi)\ket0$, where $T_3=\mathrm{diag}(1,\omega)$. Hence $T_{12}=\mathrm{diag}(1,e^{i\pi/6})=S^\dagger T_3$ costs two $\CC$ gates.
\end{proposition}
\begin{proof}
The gate $X_3$ maps $\ket b\ket0$ to $\ket b\ket1$. The first $\CC$ gives $\ket b\ket{1+b}$, since $C\ket1=\ket2$. Then $P$ contributes $\omega^b$, because $\ket{1+b}=\ket2$ exactly when $b=1$, and the second $\CC$ restores $\ket b\ket1$.
\end{proof}
 
\begin{corollary}\label{cor:g12}
Every $U\in U_2(\Z[\tfrac12,\zeta_{12}])$ is implemented exactly, global phase included, by qubit Clifford gates and $\CC$ with one clean qutrit, initialised and returned in $\ket0$, using $2t$ gates $\CC$, where $t$ is the $T_{12}$-count of $U$~\cite{Forest2015}.
\end{corollary}
The phase is exact because $(HS)^3=\zeta_8\ID$, so that $\zeta_8$ and $H'$ lie in $\Cl_2$. The qutrit must start in $\ket0$. Started in $\ket1$ or $\ket2$, the circuit of Proposition~\ref{prop:t3} applies $\omega T_3^\dagger$ or the identity. It is returned in $\ket0$ and may be reused, but it is not borrowed, unlike the qutrit of the approximations of Theorem~\ref{thm:dense}.
 
\begin{theorem}[Galois obstruction]\label{thm:galois}
Let $\sigma$ be the automorphism of $\Q(\zeta_{24})$ that fixes $\Q(\zeta_{12})$ and sends $\zeta_8\mapsto-\zeta_8$, so that $\sqrt2\mapsto-\sqrt2$. Consider any circuit of qubit and qutrit Clifford gates, CSUM included, and $\CC$ gates, acting on stabiliser inputs and on further inputs that $\sigma$ fixes up to sign, such as the catalyst $\ket S$, with qubit or qutrit Pauli measurements, Clifford feedforward, resets, postselection and discarding. Every Kraus operator $K$ of every branch satisfies $\sigma(K)=\pm K$, with $\sigma$ applied entrywise. Consequently no branch of nonzero probability outputs $\ket T=(\ket0+\zeta_8\ket1)/\sqrt2$ or implements $T$ exactly. The gate $\CCZ$ and the state $\ket\CCZ$ are fixed by $\sigma$, which therefore does not obstruct them.
\end{theorem}
\begin{proof}[Sketch of proof]
The automorphism $\sigma$ sends $H$ to $-H$, fixes $S$, $F_3$, $P$, $X_3$, CNOT, CSUM, $\CC$, every Pauli projector and the reset operators $\ket0\bra j$, and commutes with complex conjugation. It maps $\ket S$ to $-\ket S$. Hence $\sigma(K)=\pm K$. If $K=\lambda T$ on the relevant block, comparing the diagonal entries gives both $\sigma(\lambda)=\pm\lambda$ and $\sigma(\lambda)=\mp\lambda$, so $\lambda=0$. Likewise $\sigma(\proj T)=Z\proj TZ\neq\proj T$, whereas every output satisfies $\sigma(\rho)=\rho$.
\end{proof}
 
\begin{theorem}[Clifford modulo $\mathfrak p$]\label{thm:mod3}
(i) Let $p$ be an odd prime, $n=4p^a$ with $a\ge1$, and $\mathfrak p$ a prime of $\Z[\zeta_n]$ above $p$. Every circuit over $\{H',S,\mathrm{CNOT},T_n\}$ is congruent modulo $\mathfrak p$ to the Clifford circuit obtained by replacing each $T_n$ by $S$ if $p^a\equiv1\pmod4$, and by $S^\dagger$ if $p^a\equiv3\pmod4$. In particular, $T_{12}\equiv S^\dagger$ modulo the prime above $3$.
(ii) Let $\mathfrak p$ be the prime of $\Z[\zeta_{12}]$ above $3$. Let $U$ consist of qubit Clifford gates, single-qutrit Clifford gates and $\CC$ gates on any number of qubits and qutrits, with no gate coupling two qutrits. If $U\ket\psi\ket{0\cdots0}=(V\ket\psi)\ket{0\cdots0}$ for all $\ket\psi$, then $V\equiv c\,V'\pmod{\mathfrak p}$ for a qubit Clifford gate $V'$ and a scalar $c$.
\end{theorem}
\begin{proof}[Sketch of proof]
(i) We have $\zeta_n=i^{\pm1}\eta$ with $\eta$ a root of unity of order $p^a$, and $\eta\equiv1$. (ii) The $\mathfrak p$-adic span of the states $\ket x\otimes\ket s$, with $s$ a qutrit stabiliser state, is invariant under every gate. Modulo $\mathfrak p$, the strange state spans a Clifford-invariant line on which $C$ acts as $-1$, and $C$ acts trivially on the quotient by that line. On the quotient every $\CC$ is the identity, and $U$ acts as $A\otimes B$ with $A$ a qubit Clifford word.
\end{proof}
 
\begin{corollary}\label{cor:nogo}
In setting (i), for every $n=4p^a$, and in setting (ii), with $n=12$, no circuit implements $\CS$, controlled-$T_n$ or $\CCZ$ exactly, even up to a global phase, with any number of clean ancillas (initialised and returned in $\ket0$). In setting (ii) no unitary circuit prepares $\ket S$. In particular, for no $n=4p^a$ do ancilla-assisted Clifford-cyclotomic circuits of degree $n$ realise every unitary over $\Z[\tfrac12,\zeta_n]$. This answers in the negative, for these $n$, the question of Ref.~\cite[Sec.~5]{Amy2024cyclo} whether exact synthesis extends to degrees other than powers of two.
\end{corollary}
Here $\CS$ is the controlled-$S$ gate, which is interchangeable with $\CCZ$ up to Clifford gates because $i^{a(b\oplus c)}=i^{ab}i^{ac}(-1)^{abc}$. For $n=3\cdot2^k$ with $k\ge3$, ancilla-assisted exact synthesis does extend~\cite{DinhRoss2025}. It fails at $k=2$, where $n=12$ is the first member of the family $4p^a$.
 
\begin{theorem}[Catalytic $\CCZ$]\label{thm:cat}
Let $C_1=C\otimes\ID$, let $F_j$ be the Fourier gate on qutrit $q_j$, and let $g=\mathrm{CSUM}^2F_2F_1\mathrm{CSUM}$. Put $A=\mathrm{CSUM}\,C_1\,\mathrm{CSUM}^\dagger$ and $B=g\,C_1\,g^\dagger$. Then $A\ket j\ket k=\ket{-j}\ket{j+k}$, $B=\mathrm{SWAP}$, and $[A,B]=ABAB$ satisfies $[A,B]\ket0\ket S=-\ket S\ket0$. With $\Lambda_a(A)=\mathrm{CSUM}\,\CC_{a,q_1}\mathrm{CSUM}^\dagger$, $\Lambda_b(B)$ defined likewise, and $L$ the operator product~(\ref{eq:L}), the circuit $U=L^\dagger\,\CC_{t,q_1}\,L$ satisfies $U\ket{abt}\ket0\ket S=(-1)^{abt}\ket{abt}\ket0\ket S$. It uses nine $\CC$ gates and returns the catalyst $\ket S$. The catalyst is prepared exactly, with probability $\tfrac12$, by measuring the qubit of $(H\otimes\ID)\,\CC\,(H\otimes\ID)\ket0\ket1$.
\end{theorem}
\begin{proof}[Sketch of proof]
The operator $L$ acts on the qutrits as $A^aB^bA^aB^b$, which is $[A,B]$ if $a=b=1$ and $\ID$ otherwise. Applying $B$, $A$, $B$, $A$ in turn, $\ket0\ket S\mapsto\ket S\ket0\mapsto-\ket{S'}\mapsto\ket{S'}\mapsto-\ket S\ket0$, with $\ket{S'}=(\ket{12}-\ket{21})/\sqrt2$. Then $\CC_{t,q_1}$ acts trivially on $\ket0\ket S$ and as $(-1)^t$ on $\ket S\ket0$.
\end{proof}
The construction works because the normal closure of $C\otimes\ID$ in the two-qutrit Clifford group maps onto $\mathrm{Sp}(4,3)$, so that, up to phases, every two-qutrit Clifford gate can be controlled by a qubit using $\CC$ gates. Commutators then give doubly controlled gates, since $[\Lambda_a(A),\Lambda_b(B)]=\Lambda_{ab}([A,B])$, and the phases cancel.
 
The next five results are proved in Sec.~\ref{app:classes}. We write $\mathrm{CSUM}_{21}\ket j\ket k=\ket{j+k}\ket k$, $\Pi_\pm(G)=(\ID\pm G)/2$ for an involution $G$, and $X_2$, $P_2$ for gates on the second qutrit.
 
\begin{theorem}[Deterministic preparation of $\ket S$]\label{thm:det}
Let
\[
\ket s=\mathrm{CSUM}\,F_1\,\mathrm{CSUM}\,F_1\ket{00}=\tfrac13\sum_{j,k}\omega^{jk+2j^2}\ket j\ket k .
\]
Measure $C_1$ and, if the outcome is $+1$, measure SWAP, each with one $\CC$ and an $X$ measurement of a qubit prepared in $\ket+$. The outcomes $-1$, $(+1,-1)$ and $(+1,+1)$ each occur with probability $\tfrac13$. They leave the qutrits in $\ket S\ket S$, in $g(\ket S\otimes\ket{\phi_2})$ and in $h(\ket S\otimes\ket{\phi_3})$ respectively, for some states $\ket{\phi_2},\ket{\phi_3}$, where
\[
\begin{aligned}
g&=\mathrm{CSUM}_{21}\,\mathrm{CSUM},\\
h&=\mathrm{CSUM}_{21}\,X_2P_2\,\mathrm{CSUM}\,F_1\,\mathrm{CSUM}
\end{aligned}
\]
are Clifford gates. Applying $g^\dagger$ or $h^\dagger$ in the last two cases leaves the first qutrit in $\ket S$ with probability one.
\end{theorem}
\begin{proof}[Sketch of proof]
We have $gC_1g^\dagger=\mathrm{SWAP}$, so the measurement of SWAP costs one $\CC$, and the $-1$ eigenspace of SWAP, the antisymmetric subspace, is $g(\ket S\otimes\C^3)$. Since $F_3\ket S=i\ket S$, the $C_1$-odd part of $\ket s$ is $\tfrac{i\omega^2}{\sqrt3}\ket S\ket S$. The $C_1$-even part splits into antisymmetric and symmetric parts of squared norm $\tfrac13$ each, and the symmetric part is annihilated by $\Pi_+(hC_1h^\dagger)$, which is a finite computation in exact arithmetic.
\end{proof}
 
\begin{corollary}[CCZ with clean ancillas]\label{cor:cleanccz}
Let $a$ and $b$ be the two qubits of Theorem~\ref{thm:det}, kept unmeasured. There are involutions $K_1,\dots,K_4$ conjugate to $C_1$ with $K_2K_1\,\mathrm{SWAP}\,K_1K_2=hC_1h^\dagger$ and $K_4K_3\,hC_1h^\dagger\,K_3K_4=C_1$, such that
\[
\begin{aligned}
V={}&X_a\Lambda_a(K_4)\Lambda_a(K_3)X_a\,\Lambda_b(K_2)\Lambda_b(K_1)\\
&\times H_aH_b\,\Lambda_b(\mathrm{SWAP})\,\Lambda_a(C_1)\,H_aH_b\\
&\times\mathrm{CSUM}\,F_1\,\mathrm{CSUM}\,F_1
\end{aligned}
\]
uses six $\CC$ gates and maps $\ket0_a\ket0_b\ket{00}$ to $\ket S\otimes\ket J$, with $\ket J$ a state of $a$, $b$ and the second qutrit. If $U$ is the catalytic circuit of Theorem~\ref{thm:cat}, with the first qutrit of $V$ as its catalyst, then $V^\dagger UV$ implements $\CCZ$ exactly with clean ancillas, using $21$ gates $\CC$. With one further clean qubit, so do circuits for $\CS$ and for controlled-$T_{12}$, using $30$ and $32$ gates $\CC$.
\end{corollary}
\begin{proof}[Sketch of proof]
After $H_aH_b$ the qubits record the outcomes of the two measurements of Theorem~\ref{thm:det}, and the controlled involutions apply the Clifford corrections coherently. The branch with outcome $-1$ of $C_1$ is symmetric, so it is not split by the second measurement.
\end{proof}
 
\begin{theorem}[No clean preparation]\label{thm:noclean}
Let $\Lat_m$ be the $\mathcal O_{\mathfrak p}$-span of the $m$-qutrit stabiliser states, $\Lat=\mathcal O_{\mathfrak p}^{2^n}\otimes\Lat_m$, and, for $v$ in $\Q(\zeta_{12})^{2^n3^m}$, $\lambda(v)=\min_{w\in\Lat}v_{\mathfrak p}(\langle v|w\rangle)$, where $v_{\mathfrak p}(\sqrt3)=1$. Every gate of $\G$, with $H'$ in place of $H$ and CSUM included, preserves $\Lat$ and $\lambda$, and
\[
\begin{aligned}
\lambda\big(\ket{0^n}\ket{0^m}\big)&=-m,\\
\lambda\big(\ket{0^n}(\ket1-\ket2)\ket{0^{m-1}}\big)&\ge1-m .
\end{aligned}
\]
Hence no unitary circuit over $\G$, with qutrits coupled or not, maps $\ket{0^n}\ket{0^m}$ to $\ket{0^n}\ket S\ket{\phi}$ with $\ket\phi$ a stabiliser state, and none maps $\ket S\ket{0\cdots0}$ to $\ket S\ket S\ket{0\cdots0}$.
\end{theorem}
\begin{proof}[Sketch of proof]
A unitary that preserves $\Lat$ preserves $\lambda$, because $\langle Uv|w\rangle=\langle v|U^\dagger w\rangle$. The amplitudes of a stabiliser state on $3^r$ points are $3^{-r/2}$ times roots of unity, and $v_{\mathfrak p}(1-\omega)=1$. A copying circuit, conjugated by the circuit $V$ of Corollary~\ref{cor:cleanccz}, would prepare $\ket S$ with clean ancillas.
\end{proof}
 
\begin{theorem}[Uncoupled qutrits]\label{thm:uncoupled}
Suppose that no gate couples two qutrits.
\begin{enumerate}
\item[(i)] No unitary circuit maps $\ket S^{\otimes k}\ket{0\cdots0}$ to $\ket S^{\otimes(k+1)}\otimes\ket J$, for any $k\ge0$ and any state $\ket J$ of the remaining systems.
\item[(ii)] No protocol with qubit Pauli measurements and Clifford feedforward prepares $\ket S$ with probability one.
\item[(iii)] No unitary circuit implements $\CCZ$, $\CS$ or controlled-$T_{12}$ exactly, even if its ancillas may end in a junk state and it may consume or return any number of copies of $\ket S$. No protocol with qubit Pauli measurements and Clifford feedforward implements them with probability one.
\end{enumerate}
\end{theorem}
\begin{proof}[Sketch of proof]
The subspaces $N_k$ of Sec.~\ref{sec:classes} are invariant, and on each summand of $N_k/N_{k+1}$ a circuit acts as a qubit Clifford word tensored with a qutrit operator. Lemma~\ref{lem:slice}, which extends Lemma~\ref{lem:stabred} to junk and Pauli projectors, then applies as in Theorem~\ref{thm:mod3}(ii). For protocols with measurements, the dual valuation provides a branch whose output survives modulo $N_1$.
\end{proof}
 
\begin{proposition}[Repeat until success]\label{prop:rus}
Start a qutrit in $\ket1$, measure $C$ with one $\CC$ and an $X$ measurement, and after each failure apply $Z_3=\mathrm{diag}(1,\omega,\omega^2)$ and measure again. The first measurement succeeds with probability $\tfrac12$ and each later one with probability $\tfrac34$, so that $\ket S$ is obtained within $k$ measurements with probability $1-2\cdot4^{-k}$, using $\tfrac53$ gates $\CC$ on average. No qutrit stabiliser state succeeds in a single measurement with probability above $\tfrac12$.
\end{proposition}
 
\section{Density of the gate set}\label{app:dense}
 
\begin{lemma}\label{lem:irrep}
Under conjugation by $\Cl_2\otimes\Cl_3$, $\mathfrak{sl}(6)\otimes\C=A_2\oplus A_3\oplus(A_2\otimes A_3)$, where $A_2=\mathfrak{sl}(2)\otimes\ID$, $A_3=\ID\otimes\mathfrak{sl}(3)$, and the three summands are irreducible and pairwise inequivalent.
\end{lemma}
\begin{proof}
We have $\mathrm{End}(\C^2\otimes\C^3)=(\C\ID\oplus\mathfrak{sl}_2)\otimes(\C\ID\oplus\mathfrak{sl}_3)$. For prime $q$, the Clifford group $\Cl_q$ is a unitary 2-design~\cite{GrossAudenaertEisert2007}, so $\{U\otimes\bar U\}$ has a two-dimensional commutant and $\mathfrak{sl}_q$ is irreducible under $\mathrm{Ad}(\Cl_q)$. Irreducible representations of a product group are tensor products of irreducible representations of the factors, so $A_2\otimes A_3$ is irreducible. The dimensions $3,8,24$ are distinct, so the summands are inequivalent. As a numerical check, the commutant of $\{U\otimes\bar U\}$ over the local Clifford gates has dimension $4=1+3$ (\texttt{code/universality.py}).
\end{proof}
 
\begin{lemma}\label{lem:mix}
No proper nonzero sum of the summands in Lemma~\ref{lem:irrep} is invariant under $\mathrm{Ad}_{\CC}$.
\end{lemma}
\begin{proof}
Write $C=\tfrac13\ID+C_0$ with $C_0=C-\tfrac13\ID\in\mathfrak{sl}_3$, and $Z_3=\mathrm{diag}(1,\omega,\omega^2)$. Then:
\begin{widetext}
\begin{align*}
\CC(X\otimes\ID)\CC&=\tfrac13X\otimes\ID+X\otimes C_0 &&(A_2\to A_2\oplus A_2A_3),\\
\CC(\ID\otimes Z_3)\CC&=\tfrac12\ID\otimes(Z_3+Z_3^\dagger)+\tfrac12Z\otimes(Z_3-Z_3^\dagger) &&(A_3\to A_3\oplus A_2A_3),\\
\CC(X\otimes C_0)\CC&=\tfrac89X\otimes\ID-\tfrac13X\otimes C_0 &&(A_2A_3\to A_2\oplus A_2A_3),\\
\CC(Z\otimes Z_3)\CC&=\tfrac12\ID\otimes(Z_3-Z_3^\dagger)+\tfrac12Z\otimes(Z_3+Z_3^\dagger) &&(A_2A_3\to A_3\oplus A_2A_3).
\end{align*}
\end{widetext}
We have used $CZ_3C=Z_3^\dagger$, $C^2=\ID$ and $\CC(X\otimes M)\CC=\ket0\bra1\otimes MC+\ket1\bra0\otimes CM$, and the operators $Z_3\pm Z_3^\dagger$ are traceless. The images show that none of $A_2$, $A_3$, $A_2A_3$, $A_2{+}A_3$, $A_2{+}A_2A_3$, $A_3{+}A_2A_3$ is invariant. For the last three, take respectively $X\otimes\ID$, $Z\otimes Z_3$, $X\otimes C_0$.
\end{proof}
 
\begin{lemma}\label{lem:inf}
The gate $W=\CC\,(H\otimes P)$ has infinite order modulo global phase.
\end{lemma}
\begin{proof}
The matrix $M=\sqrt2W$ has entries in $\Z[\omega]$. In the qubit-block form $M=\left(\begin{smallmatrix}P&P\\CP&-CP\end{smallmatrix}\right)$ ($P$ acts before $C$), $M$ preserves $\mathrm{span}\{\ket{00},\ket{10}\}$, where it is $\left(\begin{smallmatrix}1&1\\1&-1\end{smallmatrix}\right)$, and its characteristic polynomial over $\Q(\omega)$ is $(y^2-2)(y^4+\omega^2y^3-2y-4\omega^2)$. The norm $N_{\Q(\omega)/\Q}$, obtained by multiplying by the conjugate under $\omega\mapsto\omega^2$, factors over $\Q$ as $(y^2-2)^2(y^4+2y^2+4)(y^4-y^3-y^2-2y+4)$. For an eigenvalue $\mu$ of $M$, the eigenvalue $\lambda=\mu/\sqrt2$ of $W$ satisfies $\lambda^2=\mu^2/2$. Taking a resultant, we find that two of the $\lambda^2$ are roots of the irreducible polynomial $4z^4-6z^3+5z^2-6z+4$. Its monic form has non-integral coefficients, so these $\lambda^2$ are not algebraic integers, and hence not roots of unity. Since $1$ is also an eigenvalue of $W$, no power of $W$ is scalar (\texttt{code/exact\_infinite\_order.py}).
\end{proof}
 
\begin{proof}[Proof of Theorem~\ref{thm:dense}]
Let $K=\overline{\G}\subseteq U(6)$. This is a compact Lie group with Lie algebra $\mathfrak k\subseteq\mathfrak u(6)=\mathfrak u(1)\oplus\mathfrak{su}(6)$, and $\mathfrak k$ is $\mathrm{Ad}(\G)$-invariant. Let $\pi$ be the projection onto $\mathfrak{su}(6)$. It commutes with $\mathrm{Ad}$, so $\pi(\mathfrak k)$ is $\mathrm{Ad}(\G)$-invariant. By Lemmas~\ref{lem:irrep} and~\ref{lem:mix}, $\mathfrak{sl}(6)$ is an irreducible $\G$-module, and hence so is its real form $\mathfrak{su}(6)$. If $\pi(\mathfrak k)$ were $0$, the identity component of $K$ would consist of scalars, so the image of $K$ in $PU(6)$ would be finite, contrary to Lemma~\ref{lem:inf}. Therefore $\pi(\mathfrak k)=\mathfrak{su}(6)$. Since $\mathfrak u(1)$ is central, $[\mathfrak k,\mathfrak k]=[\pi(\mathfrak k),\pi(\mathfrak k)]=\mathfrak{su}(6)$, so $\mathfrak{su}(6)\subseteq\mathfrak k$, and $SU(6)$, which is connected and generated by $\exp\mathfrak{su}(6)$, lies in $K$~\cite{SawickiKarnas2017}.
\end{proof}
 
\begin{remark}
Each ingredient is needed. The commutant has dimension $4$ for the local Clifford gates alone, $50$ for $\{H,S,\CC\}$, $26$ for $\{H,S,F_3,\CC\}$ and $8$ for $\{H,S,X_3,\CC\}$. It is the qutrit phase gate $P$ that makes the action irreducible.
\end{remark}
 
\section{Arithmetic of the $D(S_3)$ gate set}\label{app:galois}
 
\begin{lemma}[Ring]\label{lem:ring}
Every $g\in\G$ equals $\zeta_8^{\,r}M$ for some $r\in\Z$ and some $M\in U_6(\Z[\tfrac16,\zeta_{12}])$.
\end{lemma}
\begin{proof}
The gates $H=\zeta_8^{-1}\tfrac{1+i}{2}\left(\begin{smallmatrix}1&1\\1&-1\end{smallmatrix}\right)$, $S$, $X_3$, $P$, $C$ and $\CC$ have entries in $\Z[i,\omega]\subset\Z[\zeta_{12}]$ apart from the factor $\zeta_8^{-1}$ of $H$, and $F_3=\tfrac{1}{\sqrt3}(\omega^{jk})$ with $1/\sqrt3=\sqrt3/3$ and $\sqrt3=\zeta_{12}+\zeta_{12}^{-1}$.
\end{proof}
Since $(HS)^3=\zeta_8\ID$, the factor $\zeta_8^r$ can always be removed with Clifford gates. This is why Corollary~\ref{cor:g12} holds with the exact global phase.
 
\begin{proof}[Proof of Theorem~\ref{thm:galois}]
The extension $\Q(\zeta_{24})/\Q(\zeta_{12})$ has degree two. Its nontrivial automorphism is $\sigma:\zeta_{24}\mapsto\zeta_{24}^{13}$, which fixes $\Q(\zeta_{12})$ and maps $\zeta_8\mapsto\zeta_8^{13}=-\zeta_8$. Since $\mathrm{Gal}(\Q(\zeta_{24})/\Q)$ is abelian, $\sigma$ commutes with complex conjugation $\zeta_{24}\mapsto\zeta_{24}^{-1}$, so $\sigma(K^\dagger)=\sigma(K)^\dagger$ for every matrix $K$ over $\Q(\zeta_{24})$.
Applied entrywise, $\sigma(H)=-H$, and $\sigma$ fixes $S$, $\Cl_3$, $\CC$ and all Pauli projectors $(\ID\pm Q)/2$, $Q\in\{X,Y,Z\}$, and $\sum_k\omega^{-jk}Z_3^k/3$. Qubit stabiliser states are $\Cl_2\ket0$ and qutrit stabiliser states are $\Cl_3\ket0$, so $\sigma$ maps each of them to $\pm$ itself, and the same holds for stabiliser states of several qubits or qutrits, since CNOT and CSUM have integer entries. The further inputs are fixed up to sign by hypothesis; for instance $\sigma(\ket S)=-\ket S$, because $\ket S=(\ket1-\ket2)/\sqrt2$. A reset has the Kraus operators $\ket0\bra j$, with rational entries. Every branch Kraus operator $K$ is a product of such factors, so $\sigma(K)=\pm K$.
 
\emph{States.} An unnormalised branch output is $K\rho_0K^\dagger$ with $\rho_0$ a product of projectors onto the inputs, and $\sigma(K\rho_0K^\dagger)=(\pm K)\rho_0(\pm K)^\dagger=K\rho_0K^\dagger$. Discarding a subsystem is a partial trace, which we evaluate in the computational basis $\{\ket{e_j}\}$ as $\rho=\sum_j(\ID\otimes\bra{e_j})K\rho_0K^\dagger(\ID\otimes\ket{e_j})$. The vectors $\ket{e_j}$ have integer entries, so each summand, and hence $\rho$, is fixed by $\sigma$. Suppose that some branch output equals $c\proj T$ with $c\neq0$. Then $\sigma(c\proj T)=\sigma(c)\,Z\proj TZ$, which is not proportional to $\proj T$, a contradiction.
 
\emph{Gates.} Suppose that a branch implements $T$ on the logical qubit with ancillas, so that $K(\ket\psi\otimes\ket{a_{\rm in}})=(T\ket\psi)\otimes\ket{\phi_{\rm out}}$ for all $\ket\psi$, with $\ket{a_{\rm in}}$ a product of inputs as in the statement and $\ket{\phi_{\rm out}}\neq0$. Choose $j$ with $\lambda=\langle e_j|\phi_{\rm out}\rangle\neq0$. Then $K_j=(\ID_2\otimes\bra{e_j})K(\ID_2\otimes\ket{a_{\rm in}})=\lambda T$, and $K_j$ has entries in $\Q(\zeta_{24})$ by Lemma~\ref{lem:ring}, so $\lambda=(K_j)_{00}\in\Q(\zeta_{24})$ and $\sigma(K_j)=\pm K_j$. Comparing entries, $\sigma(\lambda)\mathrm{diag}(1,-\zeta_8)=\pm\lambda\,\mathrm{diag}(1,\zeta_8)$, so $\sigma(\lambda)=\pm\lambda=-(\pm\lambda)$, and hence $\lambda=0$, a contradiction. The same argument with an arbitrary nonzero $\lambda$ excludes $T$ up to a global phase. The gate $\CCZ$ has integer entries and $\ket{\CCZ}$ is fixed by $\sigma$ up to sign, so the argument gives no obstruction for them.
\end{proof}
 
\begin{lemma}[Classically controlled kickback fails for $\CCZ$]\label{lem:kickback}
Let $U_{\rm prep}$ apply, conditioned on computational-basis qubits $a,b$, a product of qutrit Clifford gates and $C^{a}$, $C^{b}$, that is, of $\CC$ gates controlled by $a$ and $b$. No such $U_{\rm prep}$ satisfies $U_{\rm prep}^\dagger\,\CC_{t}\,U_{\rm prep}=\CCZ_{abt}\otimes\proj0$ on the ancilla-$\ket0$ subspace by phase kickback.
\end{lemma}
\begin{proof}
Kickback requires the ancilla to be in $\ket S$, the $-1$ eigenvector of $C$, exactly when $a=b=1$. In each classical branch $U_{\rm prep}$ applies a qutrit Clifford gate, because $C$ is a Clifford gate, so the ancilla is in a stabiliser state, which $\ket S$ is not. An exhaustive search over two and three conditional gates $C$ confirms this (\texttt{code/ccz\_search.py}).
\end{proof}
 
\begin{remark}[Phase polynomials]
The gate $\CCZ$ cannot be a phase polynomial with $T_{12}$ phases. Over $\Z_{12}$ the $\Z$-span of parity functions contains $x_1x_2x_3$ only with coefficients in $4\Z_{12}$, while $(-1)^{x_1x_2x_3}$ needs the coefficient $6$. Theorem~\ref{thm:mod3} strengthens this, since no circuit over Clifford+$T_{12}$, with or without Hadamard gates, implements $\CCZ$. The single-qubit $G_{12}$ correspondence of Ref.~\cite{Forest2015} therefore does not extend to several qubits, even with ancillas.
\end{remark}
 
\begin{remark}[Distillation of $T_3$ states]
Theorem~1 of Ref.~\cite{BaladaMarecek2026} makes no use of the form of the inputs, so it applies verbatim to noisy $T_3$ states. In the Bloch picture, the automorphism $\tau:\sqrt3\mapsto-\sqrt3$ (fixing $i$) maps $\ket{0}+\omega\ket1$ to $\ket0+\omega^2\ket1=X T_3\ket{+}$ up to phase, which is the analogue of $\sigma(\ket T)=Z\ket T$. Whether the complement symmetry of Theorem~2 of Ref.~\cite{BaladaMarecek2026} carries over depends on twirling $T_3$ states, and we have not checked it.
\end{remark}
 
\section{Mixed-integer compilation}\label{app:miqp}
 
Once the alphabet is finite, compiling becomes the problem solved for braids in Refs.~\cite{Burke2024,Rytir2026}, namely to find a word whose block on the computational subspace, here the qubit with the ancilla in $\ket0$, approximates a target without leakage. We use the mixed-integer formulation of Ref.~\cite{Rytir2026} with three changes, and solve it with Gurobi~13. First, McCormick constraints are imposed on $x_{t,i}Y_t$ in place of $x_{t,i}\rho_iY_t$, which needs $n$ times fewer variables. Second, only the $n_C$ computational columns are tracked. Third, the objective $J$ is convex and invariant under global phase.
 
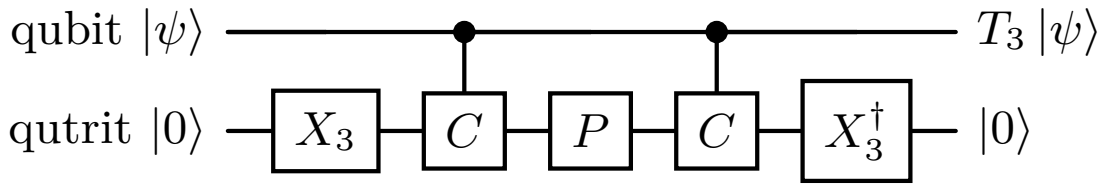
\begin{figure}[t]
\centering
\begin{quantikz}[row sep=0.25cm, column sep=0.3cm]
\lstick{qubit $\ket\psi$} & \qw & \ctrl{1} & \qw & \ctrl{1} & \qw & \rstick{$T_3\ket\psi$}\\
\lstick{qutrit $\ket0$} & \gate{X_3} & \gate{C} & \gate{P} & \gate{C} & \gate{X_3^\dagger} & \rstick{$\ket0$}
\end{quantikz}
\caption{Exact, deterministic and leakage-free $T_3=\mathrm{diag}(1,e^{2\pi i/3})$ from two $D(S_3)$ gates $\CC$ (Proposition~\ref{prop:t3}). Gurobi finds this circuit in under 4\,s and proves that no word of depth at most four in the alphabet below implements $T_3$; the optimal objective there is $0.268>0$.}
\label{fig:t3}
\end{figure}
 
\paragraph*{Formulation.}
The alphabet $\mathcal A=\{\rho_i\}_{i=1}^{m}$ consists of $H,S,S^\dagger$ on the qubit, $F_3,P,P^\dagger,X_3,X_3^\dagger$ on the qutrit, $\CC$ and $\ID$, so that $m=10$. The space is $\C^2\otimes\C^3$, with computational columns $\mathcal I=\{\ket{00},\ket{10}\}$. The variables are the binaries $x_{t,i}$, the real and imaginary parts of $Y_t\in\C^{6\times2}$ (the columns $\mathcal I$ of the partial product), and $W_{t,i}\in\C^{6\times2}$. With $Y_0=\ID_{:,\mathcal I}$, the constraints are
\begin{widetext}
\begin{align}
&\textstyle\sum_i x_{t,i}=1,\quad \sum_i W_{t,i}=Y_{t},\quad Y_{t+1}=\sum_i\rho_iW_{t,i},\\
&-x_{t,i}\le W_{t,i}\le x_{t,i},\quad Y_t-(1-x_{t,i})\le W_{t,i}\le Y_t+(1-x_{t,i})\quad\text{(entrywise, real and imaginary parts)}.
\end{align}
\end{widetext}
The McCormick envelope is exact for binary $x$ because $|Y|\le1$ entrywise. Compared with Ref.~\cite{Rytir2026}, which linearises $x_{t,i}[\rho_i]_{kp}[Y_{t}]_{p\ell}$, this uses $n$ times fewer auxiliary variables, and tracking only $\mathcal I$ saves a further factor $n/n_C$.
For a diagonal target $\mathrm{diag}(1,e^{ia})$, with $U=(Y_d)_{\mathcal I,:}$ and $L=(Y_d)_{\mathcal I^c,:}$, we minimise
\begin{equation}
J=|U_{01}|^2+|U_{10}|^2+|U_{11}-e^{ia}U_{00}|^2+\|L\|_F^2.\label{eq:J}
\end{equation}
This is a convex quadratic, invariant under $Y_d\mapsto e^{i\phi}Y_d$, and so provides the global-phase-invariant objective left open in Refs.~\cite{Burke2024,Rytir2026}. To break symmetry, identities are confined to a suffix and pairs $gg^{-1}$ are forbidden.
 
\begin{lemma}[Meaning of $J$]\label{lem:J}
For every feasible word, $J=2-2\,\mathrm{Re}(e^{-ia}\,\overline{U_{00}}\,U_{11})$. Hence $J=0$ if and only if $Y_d$ equals $e^{i\phi}\mathrm{diag}(1,e^{ia})$ on $\mathcal I$ with no leakage, and with $F=|\Tr(T_a^\dagger U)|/2$, $T_a=\mathrm{diag}(1,e^{ia})$,
\begin{equation}
J/4\le 1-F^2\le J/2 .
\end{equation}
If the word is leakage-free and diagonal with phase error $\delta$, then $J=4\sin^2(\delta/2)$ and $1-F=2\sin^2(\delta/4)$.
\end{lemma}
\begin{proof}
A product of unitaries maps the orthonormal columns of $Y_0$ to orthonormal columns, so $|U_{00}|^2+|U_{10}|^2+\|L_{:,0}\|^2=1$ and $|U_{01}|^2+|U_{11}|^2+\|L_{:,1}\|^2=1$. Substituting into Eq.~\eqref{eq:J} gives the closed form. If $J=0$, then $\mathrm{Re}(e^{-ia}\overline{U_{00}}U_{11})=1$ with $|U_{00}|,|U_{11}|\le1$, hence $|U_{00}|=|U_{11}|=1$ and $U_{11}=e^{ia}U_{00}$, and, by the column norms, $U_{01}=U_{10}=0$ and $L=0$. Next, $4F^2=|U_{00}+e^{-ia}U_{11}|^2=|U_{00}|^2+|U_{11}|^2+2-J$. Using $|U_{00}|^2+|U_{11}|^2\le2$ gives $1-F^2\ge J/4$, and using $|U_{00}|^2+|U_{11}|^2\ge2|U_{00}U_{11}|\ge2-J$ gives $1-F^2\le J/2$. The last claim follows directly.
\end{proof}
Minimising $J$ therefore maximises the trace fidelity up to a factor of two, even when the word leaks. For the depth-six $T$ gadget below, $\delta=\pi/12$, $J=0.0681$ and $1-F=8.56\times10^{-3}$.
 
\paragraph*{Results.}
For $T_3$, depth $4$ is solved to optimality with $J^\star=0.268$, the best Clifford value, and depth $5$ gives $J^\star=0$ with the word $X_3\,\CC\,P\,\CC\,X_3^\dagger$ in $3.8$\,s (Fig.~\ref{fig:t3}). We obtain the following.
 
\begin{proposition}[Computer-assisted]
Over $\mathcal A$, the least depth of an exact leakage-free $T_3$ is $5$, and every exact word contains at least two $\CC$ gates.
\end{proposition}
 
The second claim follows from an exhaustive analysis of circuits with one $\CC$. With $L_0,L_1$ local, the block equals $c_1\,\mathrm{diag}(\langle s_1|s_0\rangle,\langle s_1|C|s_0\rangle)\,c_0$ for stabiliser states $s_0,s_1$, and this is unitary only if it is Clifford.
For the gate $T$, which by Theorem~\ref{thm:galois} cannot be exact, the optimum at depth $6$ is $J^\star=0.0681$, an infidelity $1-|\Tr(T^\dagger U)|/2=8.56\times10^{-3}$, certified with zero gap. The optimal word is a gadget of $T_{12}$ type, at angular distance $\pi/12$ from $T$ (Table~\ref{tab:T}). For depths $8$ to $16$, each warm-started from the best shorter word padded with $\ID$ (option \texttt{-{}-warm} of \texttt{compile\_milp.py}), Gurobi found no improvement within $420$\,s, and its lower bound stayed at $0$. The incumbents are other leakage-free words of $T_{12}$ type with the same infidelity. From a cold start, depth $12$ had returned a worse incumbent ($J=0.586$), although the padded depth-six word is feasible there. With this alphabet the formulation is well suited to certifying short exact gadgets. Long approximations are better left to number-theoretic Clifford+$T_{12}$ synthesis~\cite{Forest2015}.
 
\begin{table*}[t]
\caption{Approximating $T$ (impossible exactly, by Theorem~\ref{thm:galois}) by MIQP over $\mathcal A$, solved by Gurobi~13 with $8$ threads and $420$\,s per depth, each depth warm-started from the best shorter word padded with $\ID$. Here $J$ is the objective, LB the certified lower bound, $\#\CC$ the number of $\CC$ gates in the word, and ``infid.''\ is $1-|\Tr(T^\dagger U)|/2$ for the computational block $U$. At depths $12$ and $14$ the third $\CC$ acts on a qutrit in $\ket0$ and is idle, so every incumbent in effect uses two, as indicated in parentheses. Trailing identities are omitted from the printed words.}
\label{tab:T}
\begin{ruledtabular}
\begin{tabular}{rrrcrrl}
depth & $J$ & LB & $\#\CC$ & leak. & infid. & word (time order)\\
\colrule
6 & 0.0681 & 0.0681 & 2 & 0 & $8.56\times10^{-3}$ & $X_3^\dagger\,\CC\,S^\dagger\,P^\dagger\,\CC\,X_3$\\
8 & 0.0681 & 0 & 2 & 0 & $8.56\times10^{-3}$ & $X_3^\dagger\,S^\dagger\,\CC\,P^\dagger\,\CC\,X_3\,P^\dagger\,P^\dagger$\\
10 & 0.0681 & 0 & 2 & 0 & $8.56\times10^{-3}$ & $X_3^\dagger\,\CC\,H\,P^\dagger\,H\,\CC\,X_3\,S^\dagger\,P$\\
12 & 0.0681 & 0 & 3 (2) & 0 & $8.56\times10^{-3}$ & $S^\dagger\,X_3^\dagger\,\CC\,P^\dagger\,\CC\,X_3^\dagger\,H\,P^\dagger\,P^\dagger\,X_3^\dagger\,\CC\,H$\\
14 & 0.0681 & 0 & 3 (2) & 0 & $8.56\times10^{-3}$ & $S^\dagger\,X_3^\dagger\,\CC\,P^\dagger\,\CC\,X_3\,P^\dagger\,\CC$\\
16 & 0.0681 & 0 & 2 & 0 & $8.56\times10^{-3}$ & $X_3^\dagger\,\CC\,S\,P^\dagger\,\CC\,X_3\,P^\dagger\,S^\dagger\,P\,S^\dagger$\\
\end{tabular}
\end{ruledtabular}
\end{table*}
 
\section{Arithmetic modulo $\mathfrak p$ and the catalytic $\CCZ$}\label{app:padic}
 
\paragraph*{Setting.} Let $p$ be an odd prime, $n=4p^a$ with $a\ge1$, $K=\Q(\zeta_n)$, and $\mathfrak p$ a prime of $\mathcal O=\Z[\zeta_n]$ above $p$. Let $\mathcal O_{\mathfrak p}$ be the localisation of $\mathcal O$ at $\mathfrak p$ and $\rho$ the reduction to the residue field $k=\mathcal O/\mathfrak p$. Since $\rho(\eta)=1$ for every root of unity $\eta$ of $p$-power order, $k=\F_p(\iota)$ with $\iota=\rho(i)$, which is $\F_p$ if $p\equiv1\pmod4$ and $\F_{p^2}$ if $p\equiv3\pmod4$. The polynomial $x^4-1$ is separable modulo $p$, so $\rho$ is injective on $\{\pm1,\pm i\}$, and $2$ is a unit. With $H'=\zeta_8H=\tfrac{1+i}{2}\left(\begin{smallmatrix}1&1\\1&-1\end{smallmatrix}\right)$, words in $H',S,\mathrm{CNOT}$ have entries in $\Z[\tfrac12,i]$, and words that also contain $T_n$ have entries in $\Z[\tfrac12,\zeta_n]\subset\mathcal O_{\mathfrak p}$. Both rings are closed under complex conjugation, which need not fix $\mathfrak p$.
 
For the $D(S_3)$ gate set, $n=12$ and $K=\Q(i,\sqrt3)$. Since $\Phi_{12}(x)=x^4-x^2+1\equiv(x^2+1)^2 \pmod 3$, there is a unique prime $\mathfrak p=(3,\zeta_{12}^2+1)$ above $3$, with $\mathfrak p^2=(3)$ and $k=\F_9=\F_3[\iota]$. Moreover, $\rho(\omega)=1$, and all generators have entries in $K$.
 
\begin{lemma}\label{lem:stabred}
Let $V'$ be an $N$-qubit Clifford word in $H',S,\mathrm{CNOT}$, and suppose $\rho(V')\ket{x}\ket{0^r}=c\,\rho(D_x)\ket x\ket{0^r}$ for all $x\in\{0,1\}^k$, where $D_x\in\{\pm1,\pm i\}$ and $c\in k^\times$. Then $V'\ket x\ket{0^r}=\mu_x\ket x\ket{0^r}$ with $\mu_x/\mu_0=D_x/D_0$.
\end{lemma}
\begin{proof}
Up to the global factor $\zeta_8^h$, with $h$ the number of letters $H'$, $V'$ is a Clifford unitary, so $V'\ket{x,0}$ is $\zeta_8^h$ times a stabiliser state. Its support has size $2^m$ for some $m$, and all its nonzero computational-basis amplitudes $\alpha$ have the same modulus, $\alpha\bar\alpha=2^{-m}$, a $\mathfrak p$-unit. As $\alpha,\bar\alpha\in\Z[\tfrac12,i]\subset\mathcal O_{\mathfrak p}$, $\rho(\alpha)\neq0$. The reduction $c\,\rho(D_x)\ket{x,0}$ has exactly one nonzero entry, so the support has size one, $m=0$, and $V'\ket{x,0}=\mu_x\ket{x,0}$. Then $V'\ket{+^k,0}=2^{-k/2}\sum_x\mu_x\ket{x,0}$ is $\zeta_8^h$ times a stabiliser state. The common factor cancels in ratios, so $\mu_x/\mu_0\in\{\pm1,\pm i\}$. Since $\rho$ is injective on $\{\pm1,\pm i\}$ and $\rho(\mu_x)/\rho(\mu_0)=\rho(D_x)/\rho(D_0)$, the claim follows.
\end{proof}
 
\begin{proof}[Proof of Theorem~\ref{thm:mod3}(i) and Corollary~\ref{cor:nogo} for qubits]
Write $\zeta_n=i^s\eta$ with $\eta$ a root of unity of order $p^a$. Comparing exponents, $s\,p^a\equiv1\pmod4$, so $i^s=i$ if $p^a\equiv1\pmod4$ and $i^s=-i$ if $p^a\equiv3\pmod4$. Since $\rho(\eta)=1$, $\rho(T_n)=\rho(S^s)$ with $s=\pm1$. Thus a word $U$ in $H',S,\mathrm{CNOT},T_n$ satisfies $\rho(U)=\rho(V')$, with $V'$ the Clifford word obtained by $T_n\mapsto S^s$. This is the gate set of Ref.~\cite{Amy2024cyclo}. A circuit that uses $H$ in place of $H'$, with $h$ Hadamard gates, equals $\zeta_8^{-h}U$ for such a word $U$. Suppose that a circuit $W=\zeta_8^{-h}U$ implements $D\in\{\CCZ,\CS,\Lambda(T_n)\}$ on $\ket x\ket{0^r}$ up to a global phase $\lambda$. Then $U\ket x\ket{0^r}=\alpha D_x\ket x\ket{0^r}$ with $\alpha=\zeta_8^h\lambda$. Comparing the $\ket0\ket{0^r}$ entries of $U$ and of $U^\dagger$, both of which have entries in $\mathcal O_{\mathfrak p}$, gives $\alpha\in\mathcal O_{\mathfrak p}$ and $\alpha^{-1}=\bar\alpha\in\mathcal O_{\mathfrak p}$. Thus $\alpha$ is a $\mathfrak p$-unit, and $\rho(U)\ket x\ket{0^r}=c\,\rho(D_x)\ket x\ket{0^r}$ with $c=\rho(\alpha)\neq0$. For $D=\Lambda(T_n)$ we have $\rho(\zeta_n)=\rho(i^s)$, so we may replace $D_x$ by the entries of $\Lambda(S^s)$. Lemma~\ref{lem:stabred} then gives a Clifford $V'$ acting as $\CCZ$ (resp.\ $\CS$, controlled-$S^s$), up to phase, on that subspace. It would then map the stabiliser state $\ket{+\cdots+}\ket{0^r}$ to a non-stabiliser state, a contradiction. A brute-force check over all $11{,}520$ two-qubit Clifford gates modulo phase confirms that $\rho(\CS)$ and $\rho(\Lambda(T_{12}))$ are not congruent to any Clifford gate for $p=3$ (\texttt{check\_mod3\_clifford.py}), and the analogous statements for $p=3,5,7,13$ (\texttt{check\_modp\_clifford.py}).
\end{proof}
 
\paragraph*{The single-qutrit lattice.} Let $\Lat_1$ be the $\mathcal O_{\mathfrak p}$-span of the single-qutrit stabiliser states. With $f=(1,1,1)/\sqrt3$, $\Lat_1=\mathcal O_{\mathfrak p}e_0\oplus\mathcal O_{\mathfrak p}e_1\oplus\mathcal O_{\mathfrak p}f$, because $(\omega^a-\omega^b)/\sqrt3\in\mathcal O_{\mathfrak p}$. It is invariant under $\Cl_3$ by construction. In $\bar{\Lat}_1=\Lat_1/\mathfrak p\Lat_1\cong\F_9^3$ we have $[e_0]+[e_1]+[e_2]=[\sqrt3f]=0$. Let $u=[e_1-e_2]=[\sqrt2\,S]$. Then $X_3u=[e_2-e_0]=u$, $Z_3u=Pu=u$ since $\omega\equiv1$, $F_3u=\iota u$, and $Cu=-u$. Moreover, $C$ acts trivially on $\bar{\Lat}_1/\langle u\rangle$, since $Ce_1-e_1=-(e_1-e_2)$, and $C$ applied to $(1,\omega^a,\omega^b)/\sqrt3$ changes it by $\tfrac{\omega^b-\omega^a}{\sqrt3}(e_1-e_2)$. An exact computation (\texttt{padic\_lattice.py}) confirms that $\dim_{\F_3}\bar{\Lat}_1=6$ and $\dim_{\F_3}\langle u\rangle=2$, with $[e_0]\notin\langle u\rangle$.
 
\begin{proof}[Proof of Theorem~\ref{thm:mod3}(ii) and Corollary~\ref{cor:nogo}]
Let $\Lat=\mathcal O_{\mathfrak p}^{2^n}\otimes\Lat_1^{\otimes m}$. Qubit gates lie in $\mathrm{GL}(\mathcal O_{\mathfrak p}^{2^n})$, local qutrit Clifford gates preserve $\Lat_1$, and $\CC_{i,q}$ maps $\ket x\otimes v$ to $\ket x\otimes C_q^{x_i}v$. Hence every gate preserves $\Lat$. Let $\bar{\Lat}=\Lat/\mathfrak p\Lat=\F_9^{2^n}\otimes\bar{\Lat}_1^{\otimes m}$ and $N=\sum_{j=1}^m\F_9^{2^n}\otimes\bar{\Lat}_1^{\otimes(j-1)}\otimes\langle u\rangle\otimes\bar{\Lat}_1^{\otimes(m-j)}$. The subspace $N$ is invariant, and on $Q=\bar{\Lat}/N=\F_9^{2^n}\otimes(\bar{\Lat}_1/\langle u\rangle)^{\otimes m}$ every $\CC$ acts as $\ID$. Hence the induced action of a word is $\Phi(U)=\rho(W_q)\otimes\rho(W_3)$, where $W_q$ and $W_3$ are the products of its qubit and qutrit letters. Write $\ket{0}$ for $\ket{0^m}=e_0^{\otimes m}$ and $[\bar e_0]\neq0$ for the class of $[e_0]^{\otimes m}$ in $(\bar{\Lat}_1/\langle u\rangle)^{\otimes m}$, which is nonzero because $[e_0]\notin\langle u\rangle$. Let $V=(\ID\otimes\bra{0})U(\ID\otimes\ket0)$. The bra $\bra0$ alone is not $\mathcal O_{\mathfrak p}$-valued on $\Lat_1$ ($\langle e_0|f\rangle=1/\sqrt3$), so we use the hypothesis first: $U(\ket x\otimes\ket0)=(V\ket x)\otimes e_0^{\otimes m}$ lies in $\Lat$, and its coordinates in the basis $\{\ket y\otimes b_1\otimes\cdots\otimes b_m\}$, $b_i\in\{e_0,e_1,f\}$, are the entries $V_{yx}$ (for $b=e_0^{\otimes m}$) and zeros. Coordinates of elements of $\Lat$ lie in $\mathcal O_{\mathfrak p}$, so $V$ is $\mathfrak p$-integral. Reducing $U\ket\psi\ket0=(V\ket\psi)\ket0$ in $Q$ gives $\rho(V)[\psi]\otimes[\bar e_0]=\rho(W_q)[\psi]\otimes\rho(W_3)[\bar e_0]$, so $\rho(W_3)[\bar e_0]=c[\bar e_0]$ and $\rho(V)=c\,\rho(W_q)$ with $c\in\F_9^\times$. This proves Theorem~\ref{thm:mod3}(ii).
 
Corollary~\ref{cor:nogo} does not follow from the statement of Theorem~\ref{thm:mod3}(ii) alone. With $r$ clean qubit ancillas, the qutrits are known to return to $\ket0$ only when those qubits start in $\ket{0^r}$, not for every state of all $n$ qubits. The argument above applies on that subspace. Let the $n=k+r$ qubits be $k$ data qubits and $r$ clean ancillas, and suppose that
\[
U\big(\ket x\ket{0^r}\otimes e_0^{\otimes m}\big)=\alpha D_x\ket x\ket{0^r}\otimes e_0^{\otimes m}
\]
for all $x\in\{0,1\}^k$, where $\mathrm{diag}(D_x)$ is $\CCZ$, $\CS$ or controlled-$T_{12}$ and $\alpha$ is a global phase, which includes the factor $\zeta_8^h$ from the use of $H'$. The right-hand side lies in $\Lat$ and has coordinate $\alpha D_x$ at $\ket x\ket{0^r}\otimes e_0^{\otimes m}$, so $\alpha\in\mathcal O_{\mathfrak p}$. Since $U$ is unitary, $U^\dagger$ maps the same vector to $(\alpha D_x)^{-1}$ times it, and $U^\dagger$ also preserves $\Lat$, so $\alpha^{-1}\in\mathcal O_{\mathfrak p}$ and $\alpha$ is a $\mathfrak p$-unit. For controlled-$T_{12}$ we replace $D_x$ by the corresponding entry of controlled-$S^\dagger$, which has the same reduction because $\rho(\zeta_{12})=\rho(-i)$. Now $D_x\in\{\pm1,\pm i\}$ in all three cases. Reducing in $Q$,
\[
\rho(W_q)\ket x\ket{0^r}\otimes\rho(W_3)[\bar e_0]=\rho(\alpha)\rho(D_x)\ket x\ket{0^r}\otimes[\bar e_0].
\]
The right-hand side is nonzero, so $\rho(W_3)[\bar e_0]=c_1[\bar e_0]$ for some $c_1\in\F_9^\times$, which does not depend on $x$, and $\rho(W_q)\ket x\ket{0^r}=c\,\rho(D_x)\ket x\ket{0^r}$ with $c=\rho(\alpha)/c_1$. Lemma~\ref{lem:stabred}, applied to the Clifford word $W_q$, gives $W_q\ket x\ket{0^r}=\mu_x\ket x\ket{0^r}$ with $\mu_x/\mu_0=D_x/D_0$. Then $W_q$ maps the stabiliser state $\ket{+\cdots+}\ket{0^r}$ to a multiple of $\mathrm{diag}(D_x)\ket{+\cdots+}\otimes\ket{0^r}$. For $\CCZ$, $\CS$ and controlled-$S^\dagger$ this is not a stabiliser state, which is a contradiction. Theorem~\ref{thm:uncoupled}(iii) gives the same conclusion by a different route, and its proof does not use Corollary~\ref{cor:nogo}.
 
As for $\ket S$, suppose that $U\ket{0^n}\otimes e_0^{\otimes m}$ has a qutrit factor $\ket S$, and write it as $(e_1-e_2)\otimes J$, with the factor $e_1-e_2=\sqrt2\ket S$ in that position. It lies in $\Lat$. In the basis $e_0,e_1,f$ of $\Lat_1$, $e_1-e_2$ has the coordinate $1$ at $e_0$ (the unit coordinate in the proof of Theorem~\ref{thm:uncoupled}), so $J$ lies in the lattice of the remaining systems. Hence the class of $U\ket{0^n}\otimes e_0^{\otimes m}$ lies in $N$. But $\Phi(U)$ is invertible on $Q$ and $[\ket{0^n}\otimes e_0^{\otimes m}]\notin N$, a contradiction.
\end{proof}
 
\begin{remark}
Measurements evade Theorem~\ref{thm:mod3}. The heralded preparation of $\ket S$ in Theorem~\ref{thm:cat} uses the non-invertible Kraus operator $\proj1\otimes\ID$, which can annihilate the class of the input in $Q$.
\end{remark}
 
\paragraph*{Two qutrits.} With CSUM, the smallest $\Cl_3^{(2)}$-invariant subspace containing $(C_j-\ID)\bar{\Lat}_2$, where $\Lat_2$ is the span of the $360$ two-qutrit stabiliser states, is the whole of $\bar{\Lat}_2$ ($\dim_{\F_3}=18$). Hence no quotient on which every $\CC$ is trivial survives. Correspondingly, the normal closure of $C\otimes\ID$ in $\mathrm{Sp}(4,3)$ has order $51{,}840=|\mathrm{Sp}(4,3)|$ (\texttt{two\_qutrit\_kickback.py}). The conjugacy class of $C_1$ in $\Cl_3^{(2)}$ has $810$ elements modulo phase, each an involution that can be controlled with one $\CC$. If $G$ is joined to $KGK$ whenever $K$ lies in the class, the class becomes a graph of diameter two (\texttt{class\_graph.py}). Any two of its elements are therefore conjugate by a product of at most two of them, which costs at most two $\CC$ gates when controlled.
 
\begin{figure*}[t]
\centering
\definecolor{qocA}{rgb}{0.00,0.45,0.70}
\definecolor{qocB}{rgb}{0.90,0.60,0.00}
\definecolor{qocC}{rgb}{0.00,0.62,0.45}
\definecolor{qocD}{rgb}{0.80,0.40,0.00}
\definecolor{qocE}{rgb}{0.80,0.60,0.70}
\definecolor{qocF}{rgb}{0.35,0.70,0.90}
\begin{tikzpicture}[ink/.style={line width=0.9pt, ndInk}, faint/.style={line width=0.4pt, ndInk!35}, dashedink/.style={line width=0.5pt, ndInk!55, dash pattern=on 2.5pt off 2pt}, vec/.style={->, >=stealth, line width=1.2pt}, note/.style={font=\footnotesize\itshape, text=ndInk!85, align=center}, pointer/.style={->, >=stealth, line width=0.4pt, ndInk!60, shorten >=2pt, shorten <=1pt}, dot/.style={circle, fill=ndInk, inner sep=0pt, minimum size=3.4pt}, wash/.style={fill=ndSky, fill opacity=0.55}, every node/.style={text=ndInk}]
\definecolor{ndInk}{rgb}{0.13,0.13,0.18}
\definecolor{ndPaper}{rgb}{0.99,0.96,0.88}
\definecolor{ndSky}{rgb}{0.84,0.91,0.98}
\definecolor{ndRose}{rgb}{0.98,0.86,0.84}
\definecolor{ndBlue}{rgb}{0.13,0.36,0.66}
\definecolor{ndRed}{rgb}{0.78,0.20,0.16}
\definecolor{ndGold}{rgb}{0.88,0.62,0.10}
\definecolor{ndGreen}{rgb}{0.18,0.52,0.30}
\draw[ink] (0.00,4.20) -- (10.40,4.20);
\draw[ink] (0.00,3.55) -- (10.40,3.55);
\draw[ink] (0.00,2.90) -- (10.40,2.90);
\draw[line width=0.6pt, ndGold!75!ndInk, double=white, double distance=1.6pt] (0.00,1.85) -- (10.40,1.85);
\draw[line width=0.6pt, ndGold!75!ndInk, double=white, double distance=1.6pt] (0.00,1.05) -- (10.40,1.05);
\node[anchor=east, font=\small] at (-0.08,4.20) {$a$};
\node[anchor=east, font=\small] at (-0.08,3.55) {$b$};
\node[anchor=east, font=\small] at (-0.08,2.90) {$t$};
\node[anchor=east, font=\small] at (-0.08,1.85) {$q_1{:}\ \ket{0}$};
\node[anchor=east, font=\small] at (-0.08,1.05) {$q_2{:}\ \ket{S}$};
\node[anchor=west, font=\small] at (10.48,1.85) {$\ket{0}$};
\node[anchor=west, font=\small, text=ndGold!60!ndInk] at (10.48,1.05) {$\ket{S}$};
\draw[ink] (0.95,3.55) -- (0.95,2.23);
\node[dot] at (0.95,3.55) {};
\draw[ink, rounded corners=2pt, fill=ndGold!25] (0.65,0.73) rectangle (1.25,2.23);
\node[font=\small] at (0.95,1.48) {$B$};
\draw[ink] (1.95,4.20) -- (1.95,2.23);
\node[dot] at (1.95,4.20) {};
\draw[ink, rounded corners=2pt, fill=ndSky] (1.65,0.73) rectangle (2.25,2.23);
\node[font=\small] at (1.95,1.48) {$A$};
\draw[ink] (2.95,3.55) -- (2.95,2.23);
\node[dot] at (2.95,3.55) {};
\draw[ink, rounded corners=2pt, fill=ndGold!25] (2.65,0.73) rectangle (3.25,2.23);
\node[font=\small] at (2.95,1.48) {$B$};
\draw[ink] (3.95,4.20) -- (3.95,2.23);
\node[dot] at (3.95,4.20) {};
\draw[ink, rounded corners=2pt, fill=ndSky] (3.65,0.73) rectangle (4.25,2.23);
\node[font=\small] at (3.95,1.48) {$A$};
\draw[ink] (6.15,4.20) -- (6.15,2.23);
\node[dot] at (6.15,4.20) {};
\draw[ink, rounded corners=2pt, fill=ndSky] (5.85,0.73) rectangle (6.45,2.23);
\node[font=\small] at (6.15,1.48) {$A$};
\draw[ink] (7.15,3.55) -- (7.15,2.23);
\node[dot] at (7.15,3.55) {};
\draw[ink, rounded corners=2pt, fill=ndGold!25] (6.85,0.73) rectangle (7.45,2.23);
\node[font=\small] at (7.15,1.48) {$B$};
\draw[ink] (8.15,4.20) -- (8.15,2.23);
\node[dot] at (8.15,4.20) {};
\draw[ink, rounded corners=2pt, fill=ndSky] (7.85,0.73) rectangle (8.45,2.23);
\node[font=\small] at (8.15,1.48) {$A$};
\draw[ink] (9.15,3.55) -- (9.15,2.23);
\node[dot] at (9.15,3.55) {};
\draw[ink, rounded corners=2pt, fill=ndGold!25] (8.85,0.73) rectangle (9.45,2.23);
\node[font=\small] at (9.15,1.48) {$B$};
\draw[ink] (5.05,2.90) -- (5.05,2.13);
\node[dot, fill=ndRed] at (5.05,2.90) {};
\draw[ink, rounded corners=2pt, fill=ndRose] (4.79,1.57) rectangle (5.31,2.13);
\node[font=\small] at (5.05,1.85) {$C$};
\draw[faint] (0.60,0.59) -- (0.60,0.45) -- (4.30,0.45) -- (4.30,0.59);
\node[font=\footnotesize, text=ndInk, anchor=north] at (2.45,0.41) {$L=\Lambda_{ab}([A,B])$};
\draw[faint] (4.70,0.59) -- (4.70,0.45) -- (5.40,0.45) -- (5.40,0.59);
\node[font=\footnotesize, text=ndRed, anchor=north] at (5.05,0.41) {kick-back};
\draw[faint] (5.80,0.59) -- (5.80,0.45) -- (9.50,0.45) -- (9.50,0.59);
\node[font=\footnotesize, text=ndInk, anchor=north] at (7.65,0.41) {$L^\dagger$};
\node[note, anchor=south west] (n1) at (-1.30,4.75) {each box is $g\,\CC\,g^\dagger$,\\ $g$ a two-qutrit Clifford:\\ one $\CC$ sweep};
\draw[pointer] (n1.east) to[bend left=20] (1.00,2.27);
\node[note, anchor=south, text=ndRed] (n2) at (5.05,4.75) {$\CC_{t,q_1}$ acts only if the\\ catalyst was moved into $q_1$};
\draw[pointer] (n2.south) -- (5.05,3.00);
\node[note, anchor=south east] (n3) at (11.30,4.75) {catalyst $\ket S$ returned:\\ exact $\CCZ$ with 9 $\CC$ gates};
\draw[pointer] (n3.south) to[bend left=12] (10.70,1.27);
\node[note, anchor=north east, text=ndGold!60!ndInk, font=\scriptsize\itshape] at (-0.08,0.75) {qutrits: double wires};
\draw[vec, faint] (8.80,0.05) -- node[below, font=\scriptsize\itshape, text=ndInk!70] {time} (10.20,0.05);
\node[anchor=east, font=\small, text=ndInk] at (-0.08,-1.00) {$ab\neq 11$};
\node[draw=ndInk, fill=ndSky, rounded corners=2pt, line width=0.7pt, inner sep=2.5pt, font=\small] (n100) at (0.75,-1.00) {$\ket{0}\ket{S}$};
\node[draw=ndInk, fill=ndSky, rounded corners=2pt, line width=0.7pt, inner sep=2.5pt, font=\small] (n101) at (3.75,-1.00) {$\ket{0}\ket{S}$};
\node[draw=ndInk, fill=ndSky, rounded corners=2pt, line width=0.7pt, inner sep=2.5pt, font=\small] (n102) at (6.95,-1.00) {$\ket{0}\ket{S}$};
\node[draw=ndInk, fill=ndSky, rounded corners=2pt, line width=0.7pt, inner sep=2.5pt, font=\small] (n103) at (10.05,-1.00) {$\ket{0}\ket{S}$};
\draw[vec, line width=0.8pt, ndInk] (n100) -- node[above=3pt, font=\scriptsize\itshape, text=ndInk!80] {$L$: identity} (n101);
\draw[vec, line width=0.8pt, ndInk] (n101) -- node[above=3pt, font=\scriptsize\itshape, text=ndInk!80] {$C\ket{0}=\ket{0}$} (n102);
\draw[vec, line width=0.8pt, ndInk] (n102) -- node[above=3pt, font=\scriptsize\itshape, text=ndInk!80] {$L^\dagger$: identity} (n103);
\node[anchor=east, font=\small, text=ndRed] at (-0.08,-2.05) {$ab=11$};
\node[draw=ndRed, fill=ndSky, rounded corners=2pt, line width=0.7pt, inner sep=2.5pt, font=\small] (n200) at (0.75,-2.05) {$\ket{0}\ket{S}$};
\node[draw=ndRed, fill=ndRose, rounded corners=2pt, line width=0.7pt, inner sep=2.5pt, font=\small] (n201) at (3.75,-2.05) {$-\ket{S}\ket{0}$};
\node[draw=ndRed, fill=ndRose, rounded corners=2pt, line width=0.7pt, inner sep=2.5pt, font=\small] (n202) at (6.95,-2.05) {$(-1)^{t+1}\ket{S}\ket{0}$};
\node[draw=ndRed, fill=ndSky, rounded corners=2pt, line width=0.7pt, inner sep=2.5pt, font=\small] (n203) at (10.05,-2.05) {$(-1)^{t}\ket{0}\ket{S}$};
\draw[vec, line width=0.8pt, ndRed] (n200) -- node[above=3pt, font=\scriptsize\itshape, text=ndInk!80] {$[A,B]$} (n201);
\draw[vec, line width=0.8pt, ndRed] (n201) -- node[above=3pt, font=\scriptsize\itshape, text=ndInk!80] {$C\ket{S}=-\ket{S}$} (n202);
\draw[vec, line width=0.8pt, ndRed] (n202) -- node[above=3pt, font=\scriptsize\itshape, text=ndInk!80] {$[A,B]^\dagger$} (n203);
\node[note, anchor=north] at (5.2,-2.7) {$U\ket{abt}\ket{0}\ket{S}=(-1)^{abt}\ket{abt}\ket{0}\ket{S}$ for all $a,b,t$ (checked); the odd sector of $C$ is spanned by $\ket S$ alone};
\end{tikzpicture}
\caption{The exact catalytic $\CCZ$ of Theorem~\ref{thm:cat}. Top: the circuit in time order (left to right), with qutrit wires doubled. Each box is one $\CC$ sweep conjugated by a two-qutrit Clifford gate, so the operator product $L=\Lambda_a(A)\Lambda_b(B)\Lambda_a(A)\Lambda_b(B)$ is drawn $B,A,B,A$, and $L^\dagger$ is drawn $A,B,A,B$. Bottom: the path of the catalyst in each branch. Generated by \texttt{code/fig\_catalytic\_ccz.py}, which checks that the product of the drawn boxes equals $U$.}
\label{fig:catfull}
\end{figure*}
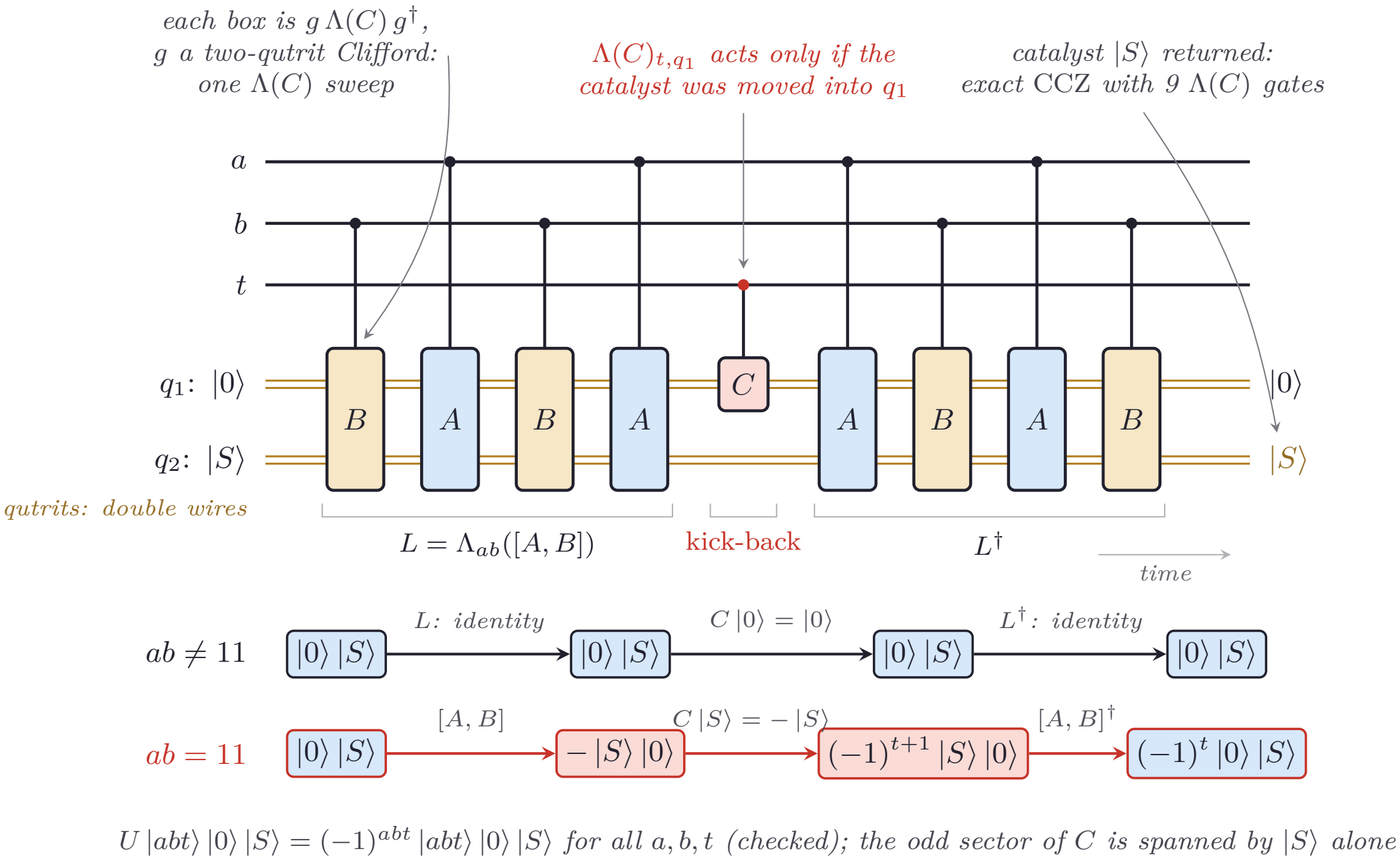
 
\begin{proof}[Proof of Theorem~\ref{thm:cat}]
Figure~\ref{fig:catfull} shows the circuit in full. For involutions $A=g_AC_1g_A^\dagger$ and $B=g_BC_1g_B^\dagger$ we have $\Lambda_a(A)=g_A\CC_{a,q_1}g_A^\dagger$. Then $L=\Lambda_a(A)\Lambda_b(B)\Lambda_a(A)\Lambda_b(B)=\sum_{a,b}\proj{ab}\otimes A^aB^bA^aB^b$ equals $\proj{11}\otimes[A,B]+(\ID-\proj{11})\otimes\ID$, using $A^2=B^2=\ID$. With $\mathrm{CSUM}\ket j\ket k=\ket j\ket{j+k}$ ($q_1$ controls $q_2$) and $F_3\ket j=\sum_k\omega^{jk}\ket k/\sqrt3$, so that $C=F_3^2$ maps $\ket j\mapsto\ket{-j}$, $A=\mathrm{CSUM}\,C_1\,\mathrm{CSUM}^\dagger$ maps $\ket j\ket k\mapsto\ket j\ket{k-j}\mapsto\ket{-j}\ket{k-j}\mapsto\ket{-j}\ket{k-2j}=\ket{-j}\ket{k+j}$. For $B$, note that $C_1$ has the eigenvalue $-1$ exactly on $\ket S\otimes\C^3$, and $g_B$ maps this space onto the antisymmetric subspace of $\C^3\otimes\C^3$ (checked in exact arithmetic), so $B=\mathrm{SWAP}$. Hence, applying $B$ first, $\ket0\ket S\mapsto\ket S\ket0=\tfrac1{\sqrt2}(\ket{10}-\ket{20})\overset{A}{\mapsto}\tfrac1{\sqrt2}(\ket{21}-\ket{12})\overset{B}{\mapsto}\tfrac1{\sqrt2}(\ket{12}-\ket{21})\overset{A}{\mapsto}\tfrac1{\sqrt2}(\ket{20}-\ket{10})=-\ket S\ket0$, that is, $[A,B]\ket0\ket S=ABAB\ket0\ket S=-\ket S\ket0$. If CSUM is taken with the opposite orientation, or $F_3^\dagger$ is used in $g_B$, then $A$ and $B$ change and the identity must be checked again; the script \texttt{catalytic\_ccz\_exact.py} uses the conventions stated here. If $ab\neq11$, the qutrits stay in $\ket0\ket S$ and $\CC_{t,q_1}$ acts trivially, because $C\ket0=\ket0$. If $ab=11$, they are in $-\ket S\ket0$, $\CC_{t,q_1}$ gives $(-1)^t$, and $L^\dagger$ restores $\ket0\ket S$. All eight branches are checked symbolically over $\Q(\zeta_{12})$ (\texttt{catalytic\_ccz\_exact.py}). For the heralded preparation, $(H\otimes\ID)\CC(H\otimes\ID)\ket0\ket1=\tfrac1{\sqrt2}(\ket0\ket{+'}+\ket1\ket S)$, where $\ket{+'}=(\ket1+\ket2)/\sqrt2$.
\end{proof}
 
\paragraph*{Searches for a unitary preparation of $\ket S$.} The following searches found no exact unitary preparation, as Theorem~\ref{thm:mod3} predicts for one qutrit:
\begin{itemize}
\item one qutrit, plain breadth-first search over $9\times10^5$ states, best odd-sector weight $0.983$.
\item one qutrit, meet-in-the-middle to combined depth $35$.
\item one qutrit with the parity gadgets $V_\lambda=P_++\lambda P_-$, best overlap $0.99985$.
\item two qutrits with the parity gadgets, to depth $8+$.
\item two qutrits, all circuits with two controlled involutions and arbitrary Clifford gates in between: none.
\end{itemize}
Theorem~\ref{thm:noclean} explains these results, since it excludes a unitary preparation with clean ancillas for any number of qutrits. A unitary preparation of $\ket S\otimes\ket\phi$, with $\ket\phi$ not a stabiliser state, does exist (Corollary~\ref{cor:cleanccz}), and it is enough for CCZ. Controlled-$S$ is equivalent to $\CCZ$ up to Clifford gates.
 
\section{Proofs for Sec.~\ref{sec:classes}}\label{app:classes}
 
We keep the setting of Sec.~\ref{app:padic}, with $\mathfrak p$ the prime of $\Z[\zeta_{12}]$ above $3$, $v_{\mathfrak p}$ its valuation, normalised by $v_{\mathfrak p}(\sqrt3)=1$, and $H'$ in place of $H$, which changes a circuit only by a global factor $\zeta_8^h$. As $\mathfrak p$ is the only prime above $3$, complex conjugation fixes it, and $v_{\mathfrak p}(\bar a)=v_{\mathfrak p}(a)$. In particular, a scalar $\alpha\in\Q(\zeta_{12})$ with $|\alpha|^2$ a power of $2$ is a $\mathfrak p$-unit.
 
\paragraph*{Stabiliser amplitudes.} We use two standard facts. An $m$-qutrit stabiliser state equals, up to a root of unity, $3^{-r/2}\sum_{x\in A}\omega^{q(x)}\ket x$, where $A\subseteq\F_3^m$ is an affine subspace of dimension $r$ and $q$ is a polynomial of degree at most two~\cite{HostensDehaeneDeMoor2005,Gross2006hudson}. An $N$-qubit stabiliser state is, up to a scalar, $\sum_{x\in A}i^{\ell(x)}(-1)^{q(x)}\ket x$, with $A\subseteq\F_2^N$ affine, $\ell$ linear and $q$ quadratic~\cite{DehaeneDeMoor2003}. Hence a qubit stabiliser vector with full support has amplitudes of equal modulus, whose ratios lie in $\{\pm1,\pm i\}$. The projection of a stabiliser vector onto a computational basis state of some of its qubits is zero or a multiple of a stabiliser vector, and so is its image under a Pauli projector.
 
\begin{lemma}\label{lem:slice}
Let $A$ be a product of the gates $H',S,\mathrm{CNOT}$ and of Pauli projectors $(\ID\pm Q)/2$ on $k+r$ qubits, and let $D_x\in\{\pm1,\pm i\}$ for $x\in\{0,1\}^k$. If $\rho(A)\ket x\ket{0^r}=\rho(D_x)\ket x\otimes j$ for all $x$, with $j\neq0$ independent of $x$, then $\sum_xD_x\ket x$ is a multiple of a stabiliser state. In particular, $\mathrm{diag}(D_x)$ is none of $\CCZ$, $\CS$ and $\Lambda(S^{\pm1})$.
\end{lemma}
\begin{proof}
Each $A\ket x\ket{0^r}$ is zero or $\zeta_8^h$ times a multiple of a stabiliser state. Its entries lie in $\Z[\tfrac12,i]$, and its nonzero entries all have squared modulus $2^{-e}$ for some integer $e$, so they are $\mathfrak p$-units. As its reduction is nonzero, $A\ket x\ket{0^r}\neq0$, and its support is exactly $\{x\}\times\operatorname{supp}j$. Fix $y\in\operatorname{supp}j$ and put $a_x=\bra x\bra yA\ket x\ket{0^r}$, which is nonzero. The vector $A\ket{+^k}\ket{0^r}=2^{-k/2}\sum_xA\ket x\ket{0^r}$ is a multiple of a stabiliser state, up to $\zeta_8^h$, and so is its projection $2^{-k/2}\sum_xa_x\ket x$ onto $\bra y$. The projection has full support, so $a_x/a_0\in\{\pm1,\pm i\}$. Reducing, $\rho(a_x)/\rho(a_0)=\rho(D_x)/\rho(D_0)$, and since $\rho$ is injective on $\{\pm1,\pm i\}$, $a_x/a_0=D_x/D_0$. Hence $\sum_xD_x\ket x$ is proportional to $\sum_xa_x\ket x$. For the three gates named, $\sum_xD_x\ket x$ is proportional to $\mathrm{diag}(D_x)\ket{+\cdots+}$, which is not a stabiliser state.
\end{proof}
Lemma~\ref{lem:stabred} is the case $j=\ket{0^r}$ without projectors.
 
\begin{proof}[Proof of Theorem~\ref{thm:det}]
Let $\ket{+'}=(\ket1+\ket2)/\sqrt2$. The $+1$ eigenspace of $C$ is spanned by $\ket0$ and $\ket{+'}$, and $F_3\ket0=(\ket0+\sqrt2\ket{+'})/\sqrt3$, $F_3\ket{+'}=(\sqrt2\ket0-\ket{+'})/\sqrt3$ and $F_3\ket S=i\ket S$. A direct computation gives $\mathrm{CSUM}F_1\mathrm{CSUM}F_1\ket{00}=\tfrac13\sum_{j,k}\omega^{jk+2j^2}\ket{jk}$, so that $\ket s=\tfrac1{\sqrt3}\sum_j\omega^{-j^2}\ket j\otimes F_3\ket j$. Its component in $\ket S\otimes\C^3$ is $\tfrac{\omega^2}{\sqrt3}\ket S\otimes F_3\ket S=\tfrac{i\omega^2}{\sqrt3}\ket S\ket S$, of squared norm $\tfrac13$, and the rest is
\[
\begin{aligned}
\Pi_+(C_1)\ket s=\tfrac13\big(&\ket{00}+\sqrt2\ket{0{+'}}\\
&+\sqrt2\,\omega^2\ket{{+'}0}-\omega^2\ket{{+'}{+'}}\big).
\end{aligned}
\]
Its antisymmetric part is $\tfrac{1-\omega^2}{3\sqrt2}(\ket{0{+'}}-\ket{{+'}0})$, and its symmetric part is
\[
\ket u=\tfrac13\Big(\ket{00}-\tfrac{\omega}{\sqrt2}\big(\ket{0{+'}}+\ket{{+'}0}\big)-\omega^2\ket{{+'}{+'}}\Big),
\]
using $1+\omega^2=-\omega$. Since $|1-\omega^2|^2=3$, each has squared norm $\tfrac13$. Next, $g\ket j\ket k=\ket{2j+k}\ket{j+k}$, and $gC_1g^\dagger$ maps $\ket a\ket b$ to $\ket b\ket a$, so $gC_1g^\dagger=\mathrm{SWAP}$ and the antisymmetric subspace is $g(\ket S\otimes\C^3)$. Finally, $\Pi_+(hC_1h^\dagger)\ket u=0$, so that $\ket u$ lies in $h(\ket S\otimes\C^3)$. We have verified this last identity, and every statement above, in exact arithmetic over $\Q(\zeta_{12})$ (\texttt{deterministic\_strange.py}).
\end{proof}
 
\begin{proof}[Proof of Corollary~\ref{cor:cleanccz}]
Applied to $\ket+_a\ket+_b\ket s$, the gates $\Lambda_b(\mathrm{SWAP})\Lambda_a(C_1)$ give $\sum_{\alpha,\beta=\pm}\ket\alpha_a\ket\beta_b\otimes\ket{\psi_{\alpha\beta}}$, where $\ket{\psi_{\alpha\beta}}=\Pi_\beta(\mathrm{SWAP})\Pi_\alpha(C_1)\ket s$ and $\ket\pm$ are the eigenstates of $X$. By Theorem~\ref{thm:det}, $\ket{\psi_{-+}}\propto\ket S\ket S$, $\ket{\psi_{+-}}$ lies in the $-1$ eigenspace of SWAP and $\ket{\psi_{++}}$ in that of $G_3=hC_1h^\dagger$, while $\ket{\psi_{--}}=0$ because $\ket S\ket S$ is symmetric. After $H_aH_b$ the labels $+$ and $-$ become $0$ and $1$. The gates $\Lambda_b(K_2)\Lambda_b(K_1)$ act on the branches with $b=1$, and map $\ket{\psi_{+-}}$ into the $-1$ eigenspace of $K_2K_1\,\mathrm{SWAP}\,K_1K_2=G_3$. The gates controlled on $a=0$ then map both branches with $a=0$ from the $-1$ eigenspace of $G_3$ into that of $K_4K_3G_3K_3K_4=C_1$, which is $\ket S\otimes\C^3$. Every branch is now of the form $\ket S\otimes\ket{\phi_{\alpha\beta}}$, so $V\ket{0000}=\ket S\otimes\ket J$ with $\ket J=\sum_{\alpha\beta}\ket{\alpha\beta}\ket{\phi_{\alpha\beta}}$. One may take $K_i=k_iC_1k_i^\dagger$ with
\[
\begin{aligned}
k_1&=\mathrm{CSUM}, & k_2&=P_2P_1^2F_1\,\mathrm{CSUM},\\
k_3&=P_2\,\mathrm{CSUM}, & k_4&=\mathrm{CSUM}_{21}F_1\,\mathrm{CSUM}\,X_1P_1 ,
\end{aligned}
\]
so that $K_1$ is the involution $A$ of Theorem~\ref{thm:cat}; each $\Lambda(K_i)=k_i\,\CC\,k_i^\dagger$ costs one $\CC$, and so do $\Lambda_a(C_1)$ and $\Lambda_b(\mathrm{SWAP})=g\,\CC\,g^\dagger$. The catalytic circuit $U$ acts on three data qubits, a clean qutrit and the catalyst, as $\CCZ\otimes\ID$ on the data and $\ket0\ket S$, and it does not touch $\ket J$. Hence $V^\dagger UV\ket{xyz}\ket{0\cdots0}=(-1)^{xyz}\ket{xyz}\ket{0\cdots0}$. All eight branches are checked in exact arithmetic (\texttt{deterministic\_strange.py}). For $\CS$, compute the conjunction of the two controls into a clean qubit with a Toffoli gate $H\,\CCZ\,H$, apply $S$ to it and uncompute; for controlled-$T_{12}$, apply $T_{12}$ by Corollary~\ref{cor:g12} instead, using the clean qutrit of $U$, which is in $\ket0$ between the two uses of $U$. Since $U$ returns the catalyst, both Toffoli gates fit between one $V$ and one $V^\dagger$. For $\CS$ the circuit is $V^\dagger\,\tilde U\,S_c\,\tilde U\,V$, where $c$ is the further clean qubit and $\tilde U=H_cUH_c$ is the Toffoli gate made from $U$ with $c$ as its target. This takes $6+9+9+6=30$ gates $\CC$ for $\CS$ and $32$ for controlled-$T_{12}$. The count of $21$ holds for $\CCZ$ alone.
\end{proof}
 
\begin{proof}[Proof of Theorem~\ref{thm:noclean}]
Let $\Lat\subset\Q(\zeta_{12})^D$ be an $\mathcal O_{\mathfrak p}$-lattice of full rank. If $\Lat$ is spanned by vectors $w_i$, the minimum defining $\lambda$ may be taken over the $w_i$, since $v_{\mathfrak p}(\sum_ic_ib_i)\ge\min_iv_{\mathfrak p}(b_i)$ for $c_i\in\mathcal O_{\mathfrak p}$. If a unitary $U$ satisfies $U\Lat=\Lat$, then $\lambda(Uv)=\min_wv_{\mathfrak p}(\langle v|U^\dagger w\rangle)=\lambda(v)$. Qubit gates have entries in $\Z[\tfrac12,i]$, as do their inverses, so they preserve $\mathcal O_{\mathfrak p}^{2^n}$. Qutrit Clifford gates, CSUM included, permute the stabiliser states up to roots of unity, and $\CC_{t,q}(\ket x\otimes\ket w)=\ket x\otimes C_q^{x_t}\ket w$, where $C_q\ket w$ is again a stabiliser state. Hence every gate, and every inverse of a gate, preserves $\Lat=\mathcal O_{\mathfrak p}^{2^n}\otimes\Lat_m$.
 
The lattice is spanned by the vectors $\ket y\otimes\ket w$ with $\ket w$ a stabiliser state. Against these, $\langle0^n0^m|y,w\rangle$ is zero or an amplitude of $\ket w$, of valuation at least $-m$, and it equals $3^{-m/2}$ for $y=0^n$ and $\ket w=\ket+^{\otimes m}$; so $\lambda(\ket{0^n0^m})=-m$. Next, $\bra{0^n}(\bra1-\bra2)\bra{0^{m-1}}\,\ket y\ket w$ vanishes unless $y=0^n$, and is then $w(1,0,\dots,0)-w(2,0,\dots,0)$. If both points lie in the support $A$ of $\ket w$, this equals $3^{-r/2}\gamma(\omega^a-\omega^b)$ for a root of unity $\gamma$, and its valuation is at least $1-r\ge1-m$, since $v_{\mathfrak p}(1-\omega)=1$. If exactly one of them lies in $A$, then $A\neq\F_3^m$, so $r\le m-1$ and the valuation is $-r\ge1-m$. Hence $\lambda(\ket{0^n}(\ket1-\ket2)\ket{0^{m-1}})\ge1-m$. An exact enumeration of the $12$, $360$ and $30{,}240$ stabiliser states for $m=1,2,3$ gives equality (\texttt{deterministic\_strange.py}).
 
Suppose now that a circuit $W$ maps $\ket{0^n}\ket{0^m}$ to $\ket{0^n}\ket S\ket\phi$ with $\ket\phi$ a stabiliser state, and let $c$ be a Clifford gate on the last $m-1$ qutrits with $c\ket\phi=\gamma\ket{0^{m-1}}$. Written with $H'$, the circuit $cW$ maps $\ket{0^n0^m}$ to $\alpha\ket{0^n}(\ket1-\ket2)\ket{0^{m-1}}$ with $|\alpha|^2=\tfrac12$, so $\alpha$ is a $\mathfrak p$-unit, and $-m=\lambda(\ket{0^n0^m})=\lambda(cW\ket{0^n0^m})\ge1-m$, a contradiction. For the second claim, let $V$ be the circuit of Corollary~\ref{cor:cleanccz}, so that $V\ket{0\cdots0}=\ket S\otimes\ket J$. If $W$ maps $\ket S\ket{0\cdots0}$ to $\ket S\ket S\ket{0\cdots0}$, acting on the first qutrit of $V$ and on fresh systems, then $V^\dagger WV$ maps $\ket{0\cdots0}$ to $\ket{0\cdots0}\otimes\ket S\ket{0\cdots0}$, which we have just excluded.
\end{proof}
 
\begin{proof}[Proof of Theorem~\ref{thm:uncoupled}]
Let $\Lat=\mathcal O_{\mathfrak p}^{2^n}\otimes\Lat_1^{\otimes m}$ and $\bar\Lat=\Lat/\mathfrak p\Lat$, as in the proof of Theorem~\ref{thm:mod3}(ii). For $k\ge0$ let $N_k\subseteq\bar\Lat$ be spanned by the tensors $\ket y\otimes b_1\otimes\cdots\otimes b_m$ with at least $k$ of the $b_i$ in $\langle u\rangle$, so that $N_1=N$.
 
\emph{Invariance.} A qubit gate acts on the first factor. A single-qutrit Clifford gate preserves $\langle u\rangle$, and hence every $N_k$. Since $Cu=-u$ and $Cb-b\in\langle u\rangle$ for every $b\in\bar\Lat_1$, a gate $\CC_{t,i}$ maps a tensor with $b_i\in\langle u\rangle$ to $\pm$ itself, and a tensor with $b_i\notin\langle u\rangle$ to itself plus a tensor with one more factor in $\langle u\rangle$. So every gate and its inverse preserve every $N_k$. The quotient $N_k/N_{k+1}$ is the direct sum, over the sets $I$ of $k$ qutrits, of the spaces $\F_9^{2^n}\otimes\bigotimes_{i\in I}\langle u\rangle\otimes\bigotimes_{i\notin I}(\bar\Lat_1/\langle u\rangle)$. Each summand is preserved, and on the summand $I$ the gate $\CC_{t,i}$ acts as $\rho(Z_t)$ if $i\in I$ and as $\ID$ otherwise. A word $W$ therefore acts on that summand as $\rho(A_I)\otimes B_I$, where $A_I$ is the qubit Clifford word obtained from $W$ by replacing each $\CC_{t,i}$ with $i\in I$ by $Z_t$ and deleting the others.
 
\emph{A unit coordinate.} In the basis $e_0,e_1,f$ of $\Lat_1$, $e_1-e_2=e_0+2e_1-\sqrt3f$, whose $e_0$-coordinate is $1$. Hence, if $(e_1-e_2)\otimes J\in\Lat$, then $J$ lies in the corresponding lattice of the remaining systems, and the class of $(e_1-e_2)\otimes J$ lies in $N_1$.
 
\emph{Valuation.} Let $\lambda$ be the dual valuation for this $\Lat$. Then $\lambda(\ket{0^n}\otimes e_0^{\otimes m})\le-m$, by pairing with $\ket{0^n}\otimes f^{\otimes m}$. If $v\in\Lat$ has its class in $N_1$, then $\lambda(v)\ge1-m$, because $\langle e_1-e_2|\Lat_1\rangle\subseteq\mathcal O_{\mathfrak p}$ (its values on $e_0,e_1,f$ are $0,1,0$), $\langle\Lat_1|\Lat_1\rangle\subseteq\mathfrak p^{-1}$, and $\lambda(\sqrt3\,v')\ge1-m$ for every $v'\in\Lat$.
 
(i) The input $2^{-k/2}(e_1-e_2)^{\otimes k}\otimes e_0^{\otimes(m-k)}$, with the qubits in $\ket0$, lies in $\Lat$, and its class lies in $N_k$ but not in $N_{k+1}$, because $[e_0]\notin\langle u\rangle$. A circuit maps it into $\Lat$. If the output were $\ket S^{\otimes(k+1)}\otimes\ket J$, the unit coordinate, applied $k+1$ times, would place its class in $N_{k+1}$. Since the circuit and its inverse preserve $N_{k+1}$, this is impossible. The positions of the copies play no role.
 
(ii) Let $K_b$ be the Kraus operators of the branches, feedforward included. Each is a product of gates and qubit projectors $(\ID\pm Q)/2$, which preserve $\Lat$, and $\sum_bK_b^\dagger K_b=\ID$. If every branch left the output qutrit in $\ket S$, each $K_b\ket{\rm in}$, with $\ket{\rm in}=\ket{0^n}\otimes e_0^{\otimes m}$, would equal $(e_1-e_2)\otimes J_b\in\Lat$ and have its class in $N_1$. Then, for every $w\in\Lat$, $v_{\mathfrak p}(\langle{\rm in}|w\rangle)=v_{\mathfrak p}(\sum_b\langle K_b{\rm in}|K_bw\rangle)\ge\min_b\lambda(K_b\ket{\rm in})\ge1-m$, contradicting $\lambda(\ket{\rm in})\le-m$.
 
(iii) Let $D=\mathrm{diag}(D_x)$ be the target on $k$ data qubits. For $D=\Lambda(T_{12})$ replace $D_x$ by the corresponding entry of $\Lambda(S^\dagger)$, which has the same reduction since $\rho(\zeta_{12})=\rho(-i)$. Consider first a unitary circuit $W$ with $W(\ket x\ket{0^r}\otimes\ket\chi)=D_x\ket x\otimes\ket J$ for all $x$, where the qutrit state $\ket\chi$ has $c$ copies of $\ket S$, at the positions $I$, and $\ket0$ elsewhere, and $\ket J$ does not depend on $x$. Scaled as in (i), the input lies in $\Lat$, its class lies in $N_c$, and its component in the summand $I$ of $N_c/N_{c+1}$ is nonzero. The output lies in $\Lat$, so $\ket J$ lies in the lattice of the non-data systems, and by invariance the class of the output lies in $N_c$, with a nonzero component in the summand $I$. Comparing these components, $\rho(A_I)\ket x\ket{0^r}\otimes\beta=\rho(D_x)\ket x\otimes[J]_I$, where $\beta\neq0$ is the image of the class of $\ket\chi$ and does not depend on $x$. Hence $[J]_I=j\otimes\beta$ for some $j\neq0$, and $\rho(A_I)\ket x\ket{0^r}=\rho(D_x)\ket x\otimes j$ for all $x$, which Lemma~\ref{lem:slice} excludes.
 
For a protocol with qubit measurements, let $K_b$ be as in (ii). Since the protocol implements a unitary on the data, $K_b\ket x\ket{0}=D_x\ket x\otimes\ket{J_b}$ with $\ket{J_b}$ independent of $x$, possibly zero. The argument of (ii), applied to $\ket{\rm in}=\ket{0}\ket{0}$, gives a branch $b$ for which the class of $K_b\ket0\ket0$ lies outside $N_1$. Then the class of $\ket{J_b}$ lies outside $N_1$, and so does that of $K_b\ket x\ket0$ for every $x$. On $Q=\bar\Lat/N_1$ every $\CC$ acts trivially, so $K_b$ acts as $\rho(A_b)\otimes B_b$, with $A_b$ the product of the qubit gates and projectors of the branch. As before, $\rho(A_b)\ket x\ket{0^r}=\rho(D_x)\ket x\otimes j$ with $j\neq0$, which Lemma~\ref{lem:slice} excludes.
\end{proof}
 
\begin{proof}[Proof of Proposition~\ref{prop:rus}]
By Theorem~\ref{thm:cat}, the measurement leaves $\ket S$ with probability $\tfrac12$ and $\ket{+'}$ otherwise. Since $Z_3\ket{+'}=-\tfrac12\ket{+'}+\tfrac{i\sqrt3}{2}\ket S$, each later measurement succeeds with probability $\tfrac34$ and otherwise leaves $\ket{+'}$ again. Hence the probability of failure after $k$ measurements is $\tfrac12\cdot4^{1-k}=2\cdot4^{-k}$, and the expected number of $\CC$ gates is $1+\tfrac12\cdot\tfrac43=\tfrac53$. A qutrit stabiliser state is either a basis state, whose overlap with $\ket S$ has squared modulus $0$ or $\tfrac12$, or of the form $\sum_k\omega^{q(k)}\ket k/\sqrt3$, whose overlap is $(\omega^{q(1)}-\omega^{q(2)})/\sqrt6$, again of squared modulus $0$ or $\tfrac12$.
\end{proof}
 
\section{Resource estimates in detail}\label{app:res}
 
The estimates of Sec.~\ref{sec:intro} rest on the following model.
 
\begin{model}[Resource count]\label{prop:res}
Assume that a $\CCZ$ gadget keeps $\mathcal P$ patches of distance $d_g$ active for $\mathcal T(d_g)$ rounds, so that its error is $\varepsilon(d_g)\approx \mathcal A\,\mathcal V(d_g)\,\kappa^{-(d_g+1)/2}$ with $\mathcal V=\mathcal P\,\mathcal T(d_g)$ patch-rounds, where $\mathcal A=0.1$ and $\kappa$ is the suppression of errors for each increase of two in the distance. Count qubits as in Ref.~\cite{Cain2026}, $N_{\rm sc}(d)=d^2+(d^2-1)/2$, run $n_g=\lceil \mathcal T_{\rm busy}/\tau_{\rm Toff}\rceil$ gadgets in parallel, where a gadget is busy for $\mathcal T_{\rm busy}$ rounds per $\CCZ$, and stage the output in one bb18 block of $N_{\rm buf}=367$ qubits, as the factory of Ref.~\cite{Cain2026} does. Then
\begin{equation}
N=N_{\rm Cain}-2{,}565+N_{\rm buf}+n_g\,N_{\rm gad}(d_g^\star),\label{eq:res}
\end{equation}
where $N_{\rm Cain}$ is the total of Ref.~\cite{Cain2026} for the design (Table~\ref{tab:designs}), $11{,}033$ for RSA-2048, and $d_g^\star$ is the least odd $d_g$ with $\varepsilon(d_g)\le10^{-10}$, the output error of the factory (Table~\ref{tab:res}). For $D_4$, $\mathcal P=3$, $\mathcal T=\mathcal T_{\rm busy}=d_g$ and $N_{\rm gad}=3N_{\rm sc}$. For the catalytic $D(S_3)$ gadget (Theorem~\ref{thm:cat}) in the best case, $\mathcal P=5$ (three qubit and two qutrit patches), $\mathcal T=9d_g+26$ and $N_{\rm gad}=5N_{\rm sc}$. Re-preparing the catalyst takes two sweeps on average by the heralded preparation, and exactly two by Theorem~\ref{thm:det}, so that $\mathcal T_{\rm busy}=\mathcal T+2d_g$, and it adds $2d_g$ patch-rounds, $\mathcal V=5\mathcal T+2d_g$. The best case assumes transversal CSUM and $F_3$ by moving atoms, one atom per qutrit, and qubit patches that move onto the qutrit patch during a sweep.
\end{model}
 
\paragraph*{Designs.} All baseline numbers are taken from Ref.~\cite{Cain2026}. Its architecture has four zones: a memory block that stores the logical data, a processor block on which the circuit runs by Pauli-product measurements, an operation zone of surgery ancillas that couples the two, and the factory. The memory is one of two quasi-cyclic lifted-product codes of check weight $10$, $\mathrm{lp}^{3,7}_{20}=[[4350,1224,\le20]]$ or $\mathrm{lp}^{3,7}_{24}=[[5278,1480,\le24]]$, written $\mathrm{lp}_{20}$ and $\mathrm{lp}_{24}$ below. The processor is either the bivariate-bicycle code bb18 $=[[248,10,\le18]]$, in the \emph{space-efficient} designs, or the lifted-product code $\mathrm{lp}^{3,5}_{20}=[[1122,148,\le20]]$, in the \emph{balanced} designs. Counting data qubits and one basis of stabiliser ancillas, $N=n+\lfloor(n-k)/2\rfloor$, as Ref.~\cite{Cain2026} does, gives $5{,}913$ and $7{,}177$ qubits for the two memories and $367$ and $1{,}609$ for the two processors. The size of the operation zone is set by the largest surgery ancilla system and depends on both codes. Table~\ref{tab:designs} lists the four designs. The factory is the same $2{,}565$ qubits in each, $19$--$26\%$ of the total. Section~\ref{sec:intro} uses the space-efficient design with $\mathrm{lp}_{24}$, which Ref.~\cite{Cain2026} uses for RSA-2048, $11{,}033$ qubits in all.
 
\paragraph*{Workloads.} The memory must hold every logical qubit of the circuit. For ECC-256, Ref.~\cite{Babbush2026} gives two compilations of Shor's algorithm: (1) with at most $1{,}200$ logical qubits and $9.0\times10^7$ Toffoli gates, which fits $\mathrm{lp}_{20}$, and (2) with at most $1{,}450$ logical qubits and $7.0\times10^7$ Toffoli gates, which needs $\mathrm{lp}_{24}$. The RSA-2048 circuit of Ref.~\cite{Gidney2025} has $1{,}399$ logical qubits and $6.5\times10^9$ Toffoli gates, so it needs $\mathrm{lp}_{24}$, since $\mathrm{lp}_{20}$ holds $1{,}224$ logical qubits, and only $1{,}372$ even with the balanced processor. Reference~\cite{Cain2026} runs ECC-256 (1) on $\mathrm{lp}_{20}$, its headline figure of $9{,}739$ qubits, and RSA-2048 on $\mathrm{lp}_{24}$, with $11{,}033$ qubits. The larger memory also suppresses errors more strongly. ECC-256 runs at a physical error rate $p\approx0.093\%$ on $\mathrm{lp}_{24}$, against $p\approx0.070\%$ on $\mathrm{lp}_{20}$, and RSA-2048, with $70\times$ more Toffoli gates, needs a somewhat lower $p$~\cite[Fig.~3a]{Cain2026}. The workload enters our estimate in two ways only, through $\tau_{\rm Toff}$, which fixes the number $n_g$ of gadgets, and through the error budget below.
 
\paragraph*{Time per Toffoli.} Reference~\cite{Cain2026} gives $\tau_{\rm Toff}$ in units of the surgery cycle $\tau_s=2d_p/3\approx13.3$ stabiliser cycles, $d_p=20$ (Ext.~Data Table~V there). The bb18 processor holds ten logical qubits, so adders and lookups are cut into many units, with traffic to and from the memory. This gives $\tau_{\rm Toff}\approx43\tau_s\approx573$ cycles for RSA-2048 and $72\tau_s\approx960$ for ECC-256, whose lookups have $256$-bit words. The $\mathrm{lp}^{3,5}_{20}$ processor holds whole adders, and then $\tau_{\rm Toff}\approx10\tau_s\approx133$ and $19\tau_s\approx253$. At $1$\,ms per cycle these give the runtimes of Ref.~\cite{Cain2026}, namely $4.3\times10^4$ (space-efficient) and $1.0\times10^4$ days (balanced) for RSA-2048, and $1.0\times10^3$ and $2.6\times10^2$ days for ECC-256 (1); compilation (2) on $\mathrm{lp}_{24}$ would take $7.8\times10^2$ and $2.0\times10^2$ days. Replacing the factory changes none of these runtimes, provided that its $n_g$ gadgets keep pace with $\tau_{\rm Toff}$.
 
\begin{table*}[t]
\caption{The four designs of Ref.~\cite{Cain2026}: physical qubits per zone (Ext.~Data Table~IV there), the floor without any factory, a factory matched to the rate of consumption (five bb18 blocks, one cultivation patch), the workloads that fit the memory, and the time per Toffoli in stabiliser cycles (Ext.~Data Table~V there, $\tau_s\approx13.3$). RSA-2048 does not fit in $\mathrm{lp}^{3,7}_{20}$.}
\label{tab:designs}
\begin{ruledtabular}
\begin{tabular}{lrrrr}
processor & \multicolumn{2}{c}{bb18 (space-efficient)} & \multicolumn{2}{c}{$\mathrm{lp}^{3,5}_{20}$ (balanced)}\\
memory & $\mathrm{lp}^{3,7}_{20}$ & $\mathrm{lp}^{3,7}_{24}$ & $\mathrm{lp}^{3,7}_{20}$ & $\mathrm{lp}^{3,7}_{24}$\\
\colrule
memory zone & 5{,}913 & 7{,}177 & 5{,}913 & 7{,}177\\
processor zone & 367 & 367 & 1{,}609 & 1{,}609\\
operation zone & 894 & 924 & 1{,}874 & 1{,}904\\
factory & 2{,}565 & 2{,}565 & 2{,}565 & 2{,}565\\
total $N_{\rm Cain}$ & 9{,}739 & 11{,}033 & 11{,}961 & 13{,}255\\
without factory & 7{,}174 & 8{,}468 & 9{,}396 & 10{,}690\\
matched factory & 9{,}082 & 10{,}376 & 11{,}304 & 12{,}598\\
\colrule
workloads & ECC-256 (1) & RSA-2048, ECC-256 (2) & ECC-256 (1) & RSA-2048, ECC-256 (2)\\
$\tau_{\rm Toff}$, RSA-2048 & -- & 573 & -- & 133\\
$\tau_{\rm Toff}$, ECC-256 & 960 & 960 & 253 & 253\\
\end{tabular}
\end{ruledtabular}
\end{table*}
 
\paragraph*{Factory.} The factory has $5N_f+k_fN_s=5\cdot367+10\cdot73=2{,}565$ qubits and produces $k_f=10$ $\ket{\CCZ}$ states every $\approx120$ cycles at error $\approx10^{-10}$, from cultivated $\ket T$ states at $p_T\approx10^{-6}$ ($d_s=7$) and $8T\to\CCZ$ distillation with error $28(2p_T)^2$. One $\ket{\CCZ}$ every $12$ cycles is at least $11\times$ faster than any design consumes them.
 
\paragraph*{Throughput-matched conventional factory.} The $8T\to\CCZ$ circuit across blocks needs five factory blocks, namely a $T$ block, three output blocks and a check block. With one cultivation patch in place of ten, each of the $8\times10$ $\ket T$ states is cultivated and teleported in turn. This takes at most $8\cdot10\,(5+2\cdot5)=1{,}200$ cycles per ten $\ket{\CCZ}$, that is, $120$ cycles per $\ket{\CCZ}$, which is still below every $\tau_{\rm Toff}$ in Table~\ref{tab:designs}. Such a factory has $5\cdot367+73=1{,}908$ qubits, $657$ fewer than in Ref.~\cite{Cain2026}, and any claimed saving ought to be measured against it as well.
 
\paragraph*{Error budget.} We require $\varepsilon\le10^{-10}$ per $\ket{\CCZ}$, the output error of the factory we replace, so that the comparison is like for like in every design. Over a whole run this gives $N_{\rm Toff}\,\varepsilon\approx0.009$ expected faulty $\ket{\CCZ}$ states for ECC-256 (1) and $0.007$ for (2), and as many as $0.65$ for RSA-2048. The success probability in Fig.~3a of Ref.~\cite{Cain2026} counts memory errors only. A budget matched to the workload, $N_{\rm Toff}\,\varepsilon\le0.1$, allows $\varepsilon\approx1.1\times10^{-9}$ and $1.4\times10^{-9}$ for the two ECC-256 compilations and requires $\varepsilon\approx1.5\times10^{-11}$ for RSA-2048. The factory would reach the latter at the same footprint if $p_T\lesssim3.7\times10^{-7}$. For the $D_4$ gadget, the matched budget lowers $d_g^\star$ by one odd step for ECC-256 at every $\kappa$ of Table~\ref{tab:magic}, saving $144$--$360$ qubits ($288$ and $252$ at $\kappa=20$ and $30$). For RSA-2048 it leaves $d_g^\star$ unchanged at $\kappa\ge20$ and requires $d_g^\star=23$ at $\kappa=10$. For the best-case $D(S_3)$ gadget, it lowers $d_g^\star$ for ECC-256 by one odd step at $\kappa\le30$ (two steps for compilation (2) at $\kappa=10$) and raises it for RSA-2048 by one odd step at $\kappa\ge50$ (\texttt{resource\_estimate.py}).
 
\begin{table*}[t]
\caption{Qubits that replace the $2{,}565$-qubit factory, $N_{\rm mag}=N_{\rm buf}+n_g\,N_{\rm gad}(d_g^\star)$, including the $367$-qubit output buffer, for $\varepsilon\le10^{-10}$. The total of a design is $N_{\rm Cain}-2{,}565+N_{\rm mag}$ (Table~\ref{tab:designs}), for example $8{,}468+N_{\rm mag}$ for RSA-2048 in the $11{,}033$-qubit design. The $D_4$ gadget needs $n_g=1$ in every design. For $D(S_3)$, $N_{\rm mag}$ depends on $\tau_{\rm Toff}$ through $n_g$, which is given in parentheses when $n_g>1$. The columns are $\tau_{\rm Toff}\approx960$ (ECC-256, space-efficient), $573$ (RSA-2048, space-efficient), $253$ (ECC-256, balanced) and $133$ cycles (RSA-2048, balanced).}
\label{tab:magic}
\begin{ruledtabular}
\begin{tabular}{rrrrrrrrrrrrr}
 & \multicolumn{2}{c}{$D_4$} & \multicolumn{5}{c}{$D(S_3)$, best case} & \multicolumn{5}{c}{$D(S_3)$, conservative}\\
 & & & & \multicolumn{4}{c}{$\tau_{\rm Toff}$} & & \multicolumn{4}{c}{$\tau_{\rm Toff}$}\\
$\kappa$ & $d_g^\star$ & $N_{\rm mag}$ & $d_g^\star$ & 960 & 573 & 253 & 133 & $d_g^\star$ & 960 & 573 & 253 & 133\\
\colrule
10 & 21 & 2{,}350 & 25 & 5{,}052 & 5{,}052 & 9{,}737\,(2) & 14{,}422\,(3) & 25 & 17{,}233\,(2) & 17{,}233\,(2) & 42{,}532\,(5) & 76{,}264\,(9)\\
20 & 17 & 1{,}666 & 19 & 3{,}072 & 3{,}072 & 3{,}072 & 5{,}777\,(2) & 19 & 5{,}236 & 10{,}105\,(2) & 19{,}843\,(4) & 34{,}450\,(7)\\
30 & 15 & 1{,}378 & 17 & 2{,}532 & 2{,}532 & 2{,}532 & 4{,}697\,(2) & 17 & 4{,}264 & 8{,}161\,(2) & 12{,}058\,(3) & 23{,}749\,(6)\\
50 & 13 & 1{,}126 & 13 & 1{,}632 & 1{,}632 & 1{,}632 & 2{,}897\,(2) & 15 & 3{,}400 & 6{,}433\,(2) & 9{,}466\,(3) & 15{,}532\,(5)\\
100 & 11 & 910 & 11 & 1{,}272 & 1{,}272 & 1{,}272 & 2{,}177\,(2) & 13 & 2{,}644 & 2{,}644 & 7{,}198\,(3) & 11{,}752\,(5)\\
300 & 9 & 730 & 9 & 972 & 972 & 972 & 972 & 9 & 1{,}456 & 1{,}456 & 2{,}545\,(2) & 3{,}634\,(3)\\
\end{tabular}
\end{ruledtabular}
\end{table*}
 
\begin{figure*}[t]
\centering
\definecolor{qocA}{rgb}{0.00,0.45,0.70}
\definecolor{qocB}{rgb}{0.90,0.60,0.00}
\definecolor{qocC}{rgb}{0.00,0.62,0.45}
\definecolor{qocD}{rgb}{0.80,0.40,0.00}
\definecolor{qocE}{rgb}{0.80,0.60,0.70}
\definecolor{qocF}{rgb}{0.35,0.70,0.90}
\begin{tikzpicture}[ink/.style={line width=0.9pt, ndInk}, faint/.style={line width=0.4pt, ndInk!35}, dashedink/.style={line width=0.5pt, ndInk!55, dash pattern=on 2.5pt off 2pt}, vec/.style={->, >=stealth, line width=1.2pt}, note/.style={font=\footnotesize\itshape, text=ndInk!85, align=center}, pointer/.style={->, >=stealth, line width=0.4pt, ndInk!60, shorten >=2pt, shorten <=1pt}, dot/.style={circle, fill=ndInk, inner sep=0pt, minimum size=3.4pt}, wash/.style={fill=ndSky, fill opacity=0.55}, every node/.style={text=ndInk}]
\definecolor{ndInk}{rgb}{0.13,0.13,0.18}
\definecolor{ndPaper}{rgb}{0.99,0.96,0.88}
\definecolor{ndSky}{rgb}{0.84,0.91,0.98}
\definecolor{ndRose}{rgb}{0.98,0.86,0.84}
\definecolor{ndBlue}{rgb}{0.13,0.36,0.66}
\definecolor{ndRed}{rgb}{0.78,0.20,0.16}
\definecolor{ndGold}{rgb}{0.88,0.62,0.10}
\definecolor{ndGreen}{rgb}{0.18,0.52,0.30}
\filldraw[ndBlue!10, fill opacity=0.55, draw=ndBlue, line width=0.8pt] (1.293,0.588) -- (6.671,-0.103) -- (6.671,6.369) -- (1.293,7.060) -- cycle;
\filldraw[ndGold!45, fill opacity=0.55, draw=none] (1.293,3.051) -- (6.671,2.359) -- (6.671,3.907) -- (1.293,4.598) -- cycle;
\node[font=\small, text=ndBlue] at (6.901,6.128) {$b$};
\filldraw[ndGreen!10, fill opacity=0.55, draw=ndGreen, line width=0.8pt] (0.647,0.294) -- (6.024,-0.397) -- (6.024,6.074) -- (0.647,6.766) -- cycle;
\filldraw[ndGold!45, fill opacity=0.55, draw=none] (0.647,2.756) -- (6.024,2.065) -- (6.024,3.612) -- (0.647,4.304) -- cycle;
\node[font=\small, text=ndGreen] at (6.254,5.834) {$g$};
\filldraw[ndRed!10, fill opacity=0.55, draw=ndRed, line width=0.8pt] (0.000,0.000) -- (5.377,-0.692) -- (5.377,5.780) -- (0.000,6.472) -- cycle;
\filldraw[ndGold!45, fill opacity=0.55, draw=none] (0.000,2.462) -- (5.377,1.770) -- (5.377,3.318) -- (0.000,4.010) -- cycle;
\node[font=\small, text=ndRed] at (5.608,5.540) {$r$};
\filldraw[ndGold!30, fill opacity=0.35, draw=ndGold!80!ndInk, line width=1.0pt] (0.000,2.462) -- (5.377,1.770) -- (6.671,2.359) -- (1.293,3.051) -- cycle;
\filldraw[ndGold!30, fill opacity=0.35, draw=ndGold!80!ndInk, line width=1.0pt] (0.000,4.010) -- (5.377,3.318) -- (6.671,3.907) -- (1.293,4.598) -- cycle;
\draw[ndGold!80!ndInk, line width=0.6pt] (5.377,1.770) -- (5.377,3.318);
\draw[ndGold!80!ndInk, line width=0.6pt] (6.671,2.359) -- (6.671,3.907);
\draw[ndGold!80!ndInk, line width=0.6pt] (0.000,2.462) -- (0.000,4.010);
\draw[ndRed, line width=1.6pt] (0.320,1.084) -- (5.057,0.475);
\node[anchor=east, font=\small, text=ndRed] at (-0.120,1.126) {$\bar X_r$};
\draw[ndRed, line width=1.6pt] (0.320,5.235) -- (5.057,4.625);
\draw[ndBlue, line width=1.1pt, dash pattern=on 3pt off 2pt] (1.613,5.823) -- (6.350,5.214);
\draw[ndGreen, line width=1.1pt, dash pattern=on 3pt off 2pt] (0.967,5.529) -- (5.704,4.920);
\draw[ndInk!50, line width=0.5pt, densely dotted] (1.536,5.078) -- (2.830,5.667);
\draw[ndInk!50, line width=0.5pt, densely dotted] (3.841,4.782) -- (5.134,5.370);
\node[anchor=east, font=\small] at (-0.120,5.276) {$\bar X_r\,\overline{\mathrm{CZ}}_{gb}$};
\draw[faint, ->, >=stealth] (-2.240,0.288) -- (-2.240,7.182) node[left, text=ndInk, font=\small] {time};
\draw[faint, ->, >=stealth] (-0.238,-0.460) -- (5.139,-1.152) node[below, text=ndInk, font=\small] {space};
\node[note, anchor=west, text=ndInk!85] (na) at (7.58,5.83) {a logical $\bar X_r$ that crosses the slab\\ is dressed by $\overline{\mathrm{CZ}}_{gb}$:\\ $\overline{\CCZ}\,\bar X_r\,\overline{\CCZ}=\bar X_r\overline{\mathrm{CZ}}_{gb}$};
\draw[pointer] (na.west) to[bend left=10] (4.993,4.704);
\node[note, anchor=west, text=ndGold!55!ndInk] (nb) at (7.58,3.34) {for $O(d)$ rounds the stack is gauged\\ into $D^{\omega}(\Z_2^3)\cong D(D_4)$, $\omega=(-1)^{a_1b_2c_3}$:\\ 22 anyons, 14 of dimension 2};
\draw[pointer] (nb.west) to[bend left=10] (5.453,2.654);
\node[note, anchor=west, text=ndInk!85] (nc) at (7.58,1.71) {domain walls to the\\ three surface codes};
\draw[pointer] (nc.west) to[bend right=12] (5.189,1.834);
\node[note, anchor=west, text=ndInk!85] (nd) at (7.58,-0.04) {three surface codes $r,g,b$\\ in one footprint; cost per $\CCZ$:\\ 3 patches $\times$ $d$ rounds};
\draw[pointer] (nd.west) to[bend right=8] (4.993,-0.150);
\end{tikzpicture}
\caption{Spacetime schematic of the native $\CCZ$ gadget of the $D_4$ route~\cite{Davydova2025}. Three surface codes in one footprint are gauged for $O(d)$ rounds into $D^\omega(\Z_2^3)\cong D(D_4)$, and a logical $\bar X_r$ crossing the slab is dressed by $\overline{\mathrm{CZ}}_{gb}$. One spatial direction is shown. Generated by \texttt{code/fig\_d4\_gadget.py}, which checks the dressing identity, the type-III cocycle condition, and that both doubles have the same 22 anyons.}
\label{fig:d4}
\end{figure*}
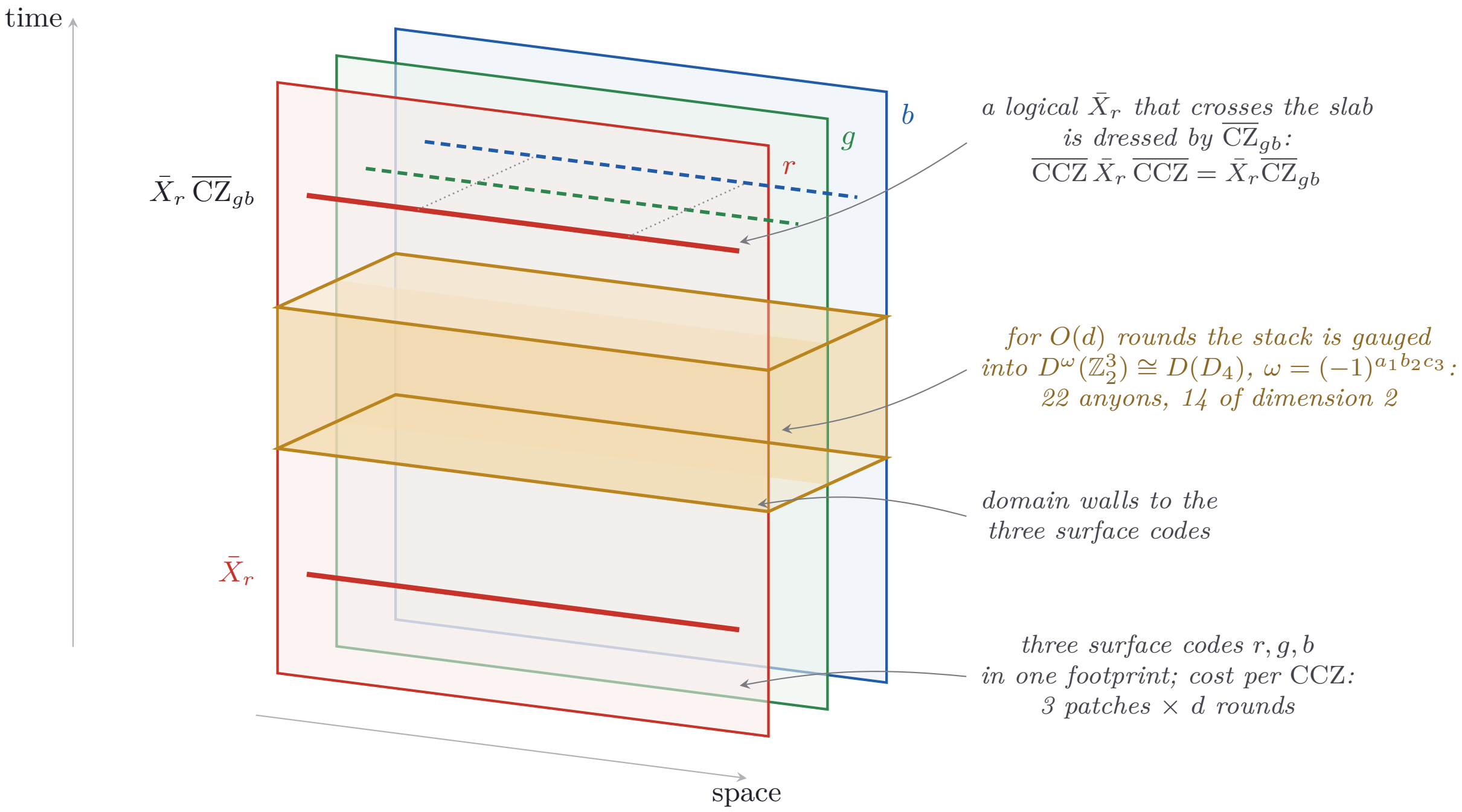
 
\begin{figure*}[t]
\centering
\input{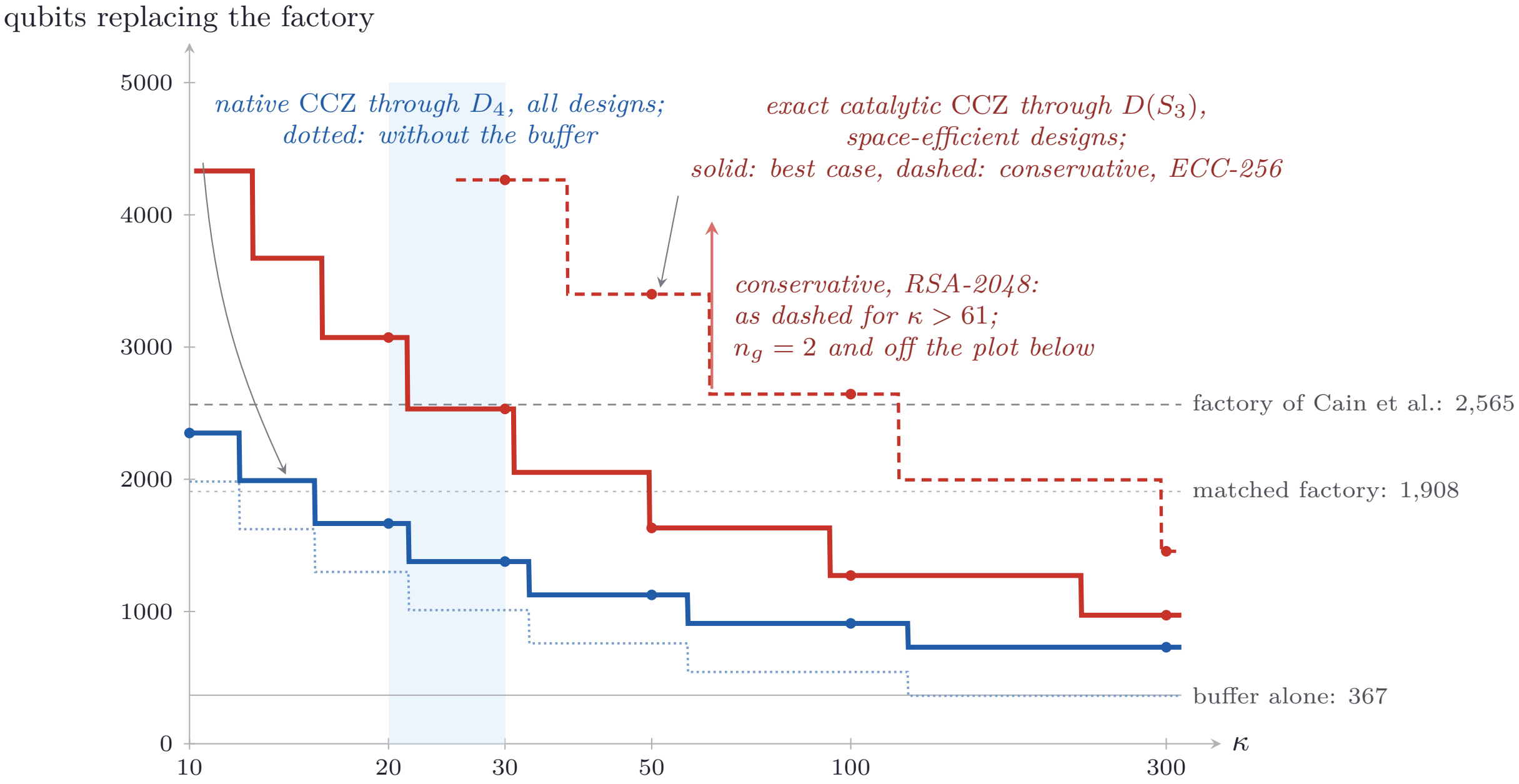}
\caption{Qubits that replace the factory of Ref.~\cite{Cain2026}, $N_{\rm mag}=N_{\rm buf}+n_g\,N_{\rm gad}$, as a function of the unknown suppression factor $\kappa$ (Model~\ref{prop:res}). The total of a design is $N_{\rm Cain}-2{,}565+N_{\rm mag}$ (Table~\ref{tab:designs}), for example $8{,}468+N_{\rm mag}$ for RSA-2048 in the $11{,}033$-qubit design. The $D_4$ curves, with the $367$-qubit output buffer (solid) and without it (dotted), hold for every design and workload. The $D(S_3)$ curves are for the space-efficient designs, where the best case is the same for ECC-256 and RSA-2048. The conservative case is drawn for ECC-256 ($\tau_{\rm Toff}\approx960$) and leaves the plot below $\kappa\approx25$ ($5{,}236$ at $\kappa=20$). For RSA-2048 ($\tau_{\rm Toff}\approx573$) it coincides with this curve above $\kappa\approx61$ and needs two gadgets below ($6{,}433$ at $\kappa=50$, a total of $14{,}901$). The shaded band, $\kappa\approx20$--$30$, corresponds to a surface code with heralded erasures. The steps are the odd code distances, and the dots are the entries of Table~\ref{tab:magic}. Generated by \texttt{code/fig\_ccz\_resources.py} from \texttt{code/resource\_estimate.py}.}
\label{fig:res}
\end{figure*}
 
\paragraph*{Gadget model.} In the $D_4$ route of Ref.~\cite{Davydova2025} (Fig.~\ref{fig:d4}), three qubit surface codes, stacked in one footprint, are coupled through a non-Abelian domain wall that implements logical $\CCZ$, and the output $\ket{\CCZ}$ is consumed by the same Pauli-product-measurement surgery used for factory blocks in Ref.~\cite{Cain2026}. We model its error as $3d_g\mathcal A\kappa^{-(d_g+1)/2}$, for three patches over $\sim d_g$ rounds, with $\mathcal A=0.1$. Since $d_g^\star\le21<\tau_{\rm Toff}$ in every design, one gadget suffices, and the qubits that replace the factory, $N_{\rm mag}=N_{\rm buf}+3N_{\rm sc}(d_g^\star)$, depend neither on the design nor on the workload. Table~\ref{tab:magic} and Fig.~\ref{fig:res} give the results over a range of $\kappa$. Changing $\mathcal A$ by a factor of three in either direction moves $d_g^\star$ by at most one odd step, for both gadgets and at every $\kappa$ of Table~\ref{tab:magic}. Two further routes use the same phase. Reference~\cite{CliffordHierarchyCodes2025} prepares $\ket T$ in $O(d)$ rounds, and Ref.~\cite{WarmanSchaferNameki2026} gives a transversal CCZ in codes built from copies of $D(D_4)$ and $D(\Z_2)$. We have costed neither. The first supplies $\ket T$ states and would need a further Clifford stage to make $\ket\CCZ$. The cost of the second depends on switching into and out of the code and on decoding, which have yet to be analysed at the circuit level.
 
\paragraph*{Output buffer.} In Ref.~\cite{Cain2026} the five factory blocks are bb18 codes $[[248,10,\le18]]$ of $367$ qubits each, namely a $T$ block, a check block, and three output blocks over which the ten $\ket{\CCZ}$ states are distributed. A Toffoli consumes one $\ket{\CCZ}$ by three Pauli-product measurements between the processor and an output block. Removing the factory removes these output blocks as well. Equation~\eqref{eq:res} therefore keeps one bb18 block as an output buffer, $N_{\rm buf}=367$; the $\ket{\CCZ}$ of the gadget is teleported into it and consumed as in Ref.~\cite{Cain2026}. One block suffices, since it holds ten logical qubits, that is, three $\ket{\CCZ}$ states, and the three qubits of one $\ket{\CCZ}$ are consumed by sequential measurements. Teleporting the next state into the buffer takes a few surgery cycles and overlaps with the current Toffoli. Reference~\cite{Cain2026} already couples surface-code patches to bb18 blocks by surgery, in order to teleport cultivated $\ket T$ states. If the processor measures the patches of the gadget in the same way, then $N_{\rm buf}=0$, every total in Tables~\ref{tab:res} and~\ref{tab:totals} falls by $367$, and so does every entry of Table~\ref{tab:magic}. The ancillas of the operation zone are already counted in Ref.~\cite{Cain2026}. The same holds for the balanced designs, whose processor is coupled to factory blocks in the same way.
 
\paragraph*{All four designs.} Table~\ref{tab:totals} applies Eq.~\eqref{eq:res} to the four designs at $\kappa=20$ and $30$. In every design the $D_4$ gadget and its buffer take $1.4$--$1.7\times10^3$ qubits in place of $2{,}565$. In the space-efficient designs, ECC-256 then needs $8.6$--$8.8\times10^3$ qubits and RSA-2048 $9.8$--$10.1\times10^3$, which is $9$--$12\%$ and $8$--$11\%$ fewer than in Ref.~\cite{Cain2026}, and $3$--$6\%$ and $2$--$5\%$ fewer than with a throughput-matched factory. The balanced designs save the same number of qubits. Without the buffer, the totals fall to $8.2$--$8.5\times10^3$ for ECC-256 and $9.5$--$9.8\times10^3$ for RSA-2048. An error budget matched to the workload lowers $d_g^\star$ by one odd step for ECC-256, to $8.3$--$8.6\times10^3$ qubits, and leaves the RSA-2048 totals unchanged for $\kappa\ge20$. The exact catalytic $\CCZ$ costs more at every $\kappa$ and in every design. At $\kappa=20$--$30$ it needs $9.7$--$10.2\times10^3$ qubits for ECC-256 and $11.0$--$11.5\times10^3$ for RSA-2048 in the space-efficient designs. In the balanced RSA-2048 design a Toffoli takes $133$ cycles, less than one catalytic $\CCZ$, so two gadgets are needed. To reach $\approx7.5\times10^3$ one needs ECC-256, direct consumption and $\kappa\approx300$. The rest of the architecture alone takes $7{,}174$ qubits for ECC-256 and $8{,}468$ for RSA-2048.
 
\begin{table*}[t]
\caption{Total qubits in the four designs of Ref.~\cite{Cain2026} (memory $\mathrm{lp}_{20}$ or $\mathrm{lp}_{24}$, short for $\mathrm{lp}^{3,7}_{20}$ and $\mathrm{lp}^{3,7}_{24}$; processor bb18 or $\mathrm{lp}^{3,5}_{20}$) when the $2{,}565$-qubit factory is replaced by one non-Abelian $\CCZ$ gadget and a $367$-qubit bb18 output buffer (Model~\ref{prop:res}), at $\kappa=20$ and $30$. ``Ref.'' is Ref.~\cite{Cain2026}, and ``matched'' is a conventional factory scaled to the rate of consumption (five bb18 blocks, one cultivation patch). The $D_4$ gadget and buffer take $1{,}666$ ($\kappa=20$) and $1{,}378$ ($\kappa=30$) qubits in every design; without the buffer, subtract $367$. ECC-256 compilation (2) of Ref.~\cite{Babbush2026} on $\mathrm{lp}_{24}$ has the RSA-2048 totals, except $13{,}762$ and $13{,}222$ for $D(S_3)$ in the balanced design. The space-efficient RSA-2048 row is that of Table~\ref{tab:res}, and Table~\ref{tab:magic} gives all values of $\kappa$.}
\label{tab:totals}
\begin{ruledtabular}
\begin{tabular}{lrrrrrr}
 & & & \multicolumn{2}{c}{$D_4$} & \multicolumn{2}{c}{$D(S_3)$, best}\\
design & Ref. & matched & $\kappa=20$ & $30$ & $20$ & $30$\\
\colrule
\multicolumn{7}{l}{ECC-256, $1{,}200$ logical qubits, $9.0\times10^7$ Toffoli gates}\\
$\mathrm{lp}_{20}$, bb18 & 9{,}739 & 9{,}082 & 8{,}840 & 8{,}552 & 10{,}246 & 9{,}706\\
$\mathrm{lp}_{20}$, $\mathrm{lp}^{3,5}_{20}$ & 11{,}961 & 11{,}304 & 11{,}062 & 10{,}774 & 12{,}468 & 11{,}928\\
\multicolumn{7}{l}{RSA-2048, $1{,}399$ logical qubits, $6.5\times10^9$ Toffoli gates}\\
$\mathrm{lp}_{24}$, bb18 & 11{,}033 & 10{,}376 & 10{,}134 & 9{,}846 & 11{,}540 & 11{,}000\\
$\mathrm{lp}_{24}$, $\mathrm{lp}^{3,5}_{20}$ & 13{,}255 & 12{,}598 & 12{,}356 & 12{,}068 & 16{,}467 & 15{,}387\\
\end{tabular}
\end{ruledtabular}
\end{table*}
 
\paragraph*{Interpretation.} A value $\kappa\approx10$ describes a surface code at a physical error rate of $10^{-3}$. Reference~\cite{Cain2026} observes that a realistic error model, in which half or more of the errors are heralded atom loss, could in effect halve the error rate, which would double $\kappa$ to about $20$. The $D(S_3)$ gadget keeps five patches alive through nine sweeps, about $18$ times the patch-rounds of the $D_4$ gadget, and this raises $d_g^\star$ by up to two odd steps. Reaching $\approx8.8\times10^3$ qubits requires both direct consumption and $\kappa\approx300$. That might come from intrinsic heralding of fusion outcomes~\cite{FU_Jing2026}, combined with the postselection that the $\approx50\times$ margin in throughput allows, but we have not shown this. As long as one gadget keeps up with demand, the absolute savings do not depend on the size of the memory, since the factory is the same in both versions of the design. The percentages do.
 
\paragraph*{Caveats.} The value of $\kappa$ for the non-Abelian stage is unknown, and the proven thresholds~\cite{Davydova2025,FU_LyonsBrown2026} are existence results with small bounds. Our model also ignores the latency of just-in-time decoding, and the cost of interfacing surface codes with the bb18 processor beyond the buffer and what Ref.~\cite{Cain2026} already budgets for. It charges every active patch at the non-Abelian rate $\kappa$ for the whole gadget, which overestimates the error of patches that idle as ordinary surface codes. Finally, the factory baseline is held at $p_T\approx10^{-6}$. Cultivation directly on the surface code~\cite{Vaknin2025} and with non-local connectivity~\cite{ChenRP2025}, both suited to neutral atoms, push cultivated $\ket T$ states towards $10^{-9}$, and the advantage from erasures that would make $\kappa$ large would improve them too. If $\ket T$ states reached $\approx10^{-10}$, the order-one branch of Corollary~\ref{cor:factory} would shrink the factory to cultivation patches, and the comparison would have to be made again against that baseline.
 
\paragraph*{The $D(S_3)$ route for Shor's algorithm.} By Theorem~\ref{thm:galois}, $\CC$ cannot give $T$ exactly, and by Theorem~\ref{thm:mod3} one qutrit code cannot give $\CCZ$ exactly. Theorem~\ref{thm:cat} gives an exact $\CCZ$ with two qutrit codes, one of which holds the strange-state catalyst.
 
\emph{Operation count.} The gate $\Lambda_a(A)=\mathrm{CSUM}\,\CC_{a,q_1}\mathrm{CSUM}^\dagger$ has two gates of CSUM type, and $\Lambda_b(B)=g\,\CC_{b,q_1}g^\dagger$, with $g=\mathrm{CSUM}^2F_2F_1\mathrm{CSUM}$, has four, and two Fourier layers. Hence $U=L^\dagger\CC_{t,q_1}L$ has $9$ $\CC$ sweeps, $24$ gates of CSUM type and $8$ Fourier layers. Three reductions give the counts we use. (i) At each of the six junctions between consecutive boxes inside $L$ and inside $L^\dagger$, the adjacent powers of CSUM merge into one ($24-6=18$). (ii) $\mathrm{CSUM}^2=\mathrm{CSUM}^\dagger$ counts as one operation. (iii) $F_1$ and $F_2$ act on different patches and run in parallel, one layer each time. We take one sweep to be $d_g$ rounds, following the column-by-column protocol of Ref.~\cite{Sajith2026}, and we count three qubit patches $a,b,t$ holding the output $\ket{\CCZ}$ and the two qutrit patches $q_1,q_2$.
 
\emph{Catalyst.} We prepare $\ket S$ afresh, just in time, by the heralded gadget of Theorem~\ref{thm:cat}, using one of the idle qubit patches. Each attempt is one sweep and succeeds with probability $\tfrac12$, so a gadget is busy for $\mathcal T_{\rm busy}=\mathcal T+2d_g$ rounds per $\CCZ$ on average, and $n_g=\lceil \mathcal T_{\rm busy}/\tau_{\rm Toff}\rceil$. The buffer, which holds three $\ket{\CCZ}$ states, absorbs the fluctuations. Only the successful attempt matters for errors; it adds $2d_g$ patch-rounds, $\mathcal V=\mathcal P\,\mathcal T+2d_g$, and changes no $d_g^\star$. In the space-efficient designs a best-case gadget idles for $\tau_{\rm Toff}-\mathcal T\ge320$ rounds between Toffoli gates, which leaves room for many attempts. In the balanced designs the window is short, and for RSA-2048, $\tau_{\rm Toff}\approx133$ is less than one catalytic $\CCZ$, so two gadgets run in parallel. If the catalyst is stored instead, $q_2$ is charged for the idle window, $\mathcal V=\mathcal P\,\mathcal T+(n_g\tau_{\rm Toff}-\mathcal T)$ with $n_g=\lceil \mathcal T/\tau_{\rm Toff}\rceil$, which raises $d_g^\star$ by two at $\kappa=50$ and $100$ in the best case for RSA-2048 on bb18 (\texttt{resource\_estimate.py}). We consider two scenarios:
\begin{itemize}
\item \emph{Best case} (Tables~\ref{tab:res}, \ref{tab:totals} and~\ref{tab:magic}). CSUM and $F$ are transversal, one round each, by atom rearrangement~\cite{Cain2026}. A qutrit costs one atom. The sweeping qubit patch moves physically onto the qutrit patch, so no extra overlay is needed. Hence $\mathcal P=5$, $\mathcal T=9d_g+18+8=9d_g+26$ and $N_{\rm gad}=5N_{\rm sc}$.
\item \emph{Conservative}. CSUM is done by lattice surgery ($4d_g/3$ rounds) and $F$ with a patch rotation ($d_g$ rounds). A qutrit costs two atoms. A fixed qubit overlay on $q_1$ and a qutrit surgery strip of $N_{\rm sc}/2$ are added. Hence $\mathcal P=6$ (the strip is not charged), $\mathcal T=9d_g+18\cdot\tfrac43d_g+8d_g=41d_g$ and $N_{\rm gad}=(3+1)N_{\rm sc}+2\times(2+\tfrac12)N_{\rm sc}=9N_{\rm sc}$, for four qubit patches and two atoms for each site of the two qutrit patches and the strip. Then $\mathcal T_{\rm busy}=43d_g$ exceeds $\tau_{\rm Toff}$, and several gadgets, up to nine, run in parallel (Table~\ref{tab:magic}). A single gadget suffices only in the space-efficient designs, for ECC-256 when $\kappa\gtrsim14$ and for RSA-2048 when $\kappa\gtrsim61$.
\end{itemize}
 
The comparison with $D_4$ turns on the patch-rounds per $\CCZ$, $5(9d_g+26)+2d_g$ against $3d_g$. Better catalytic circuits would narrow the gap, and we have no lower bound on their $\CC$-count. A protocol that prepares the \emph{state} $\ket{\CCZ}$ with postselection, in place of implementing the unitary, might also help. A neutral-atom qutrit with gate errors comparable to those of qubits remains an assumption.
 
\section{Discussion}\label{sec:discussion}
 
The logical gates available through a non-Abelian phase are constrained by arithmetic as well as by topology and locality, and such a constraint can be constructive. The obstruction that forbids an exact CCZ singles out the state $\ket S$. Once two qutrits are coupled, supplying that state restores the gate, and the state is returned. Coupling also makes the state available with certainty, from two measurements, and a unitary circuit can prepare it beside a junk state, although not alone. The Galois argument does not depend on $S_3$. Whenever the gates, stabiliser inputs and Pauli projectors of a protocol have entries in a number field, an automorphism of the field that fixes all of them up to sign fixes, up to sign, every gate and state that the protocol produces exactly. The congruence argument rests on the same idea, a reduction under which every generator becomes Clifford, but it also needs an invariant lattice, which we have constructed only for the gate sets above. The dual valuation of Sec.~\ref{sec:classes} is a second invariant of the same lattices, and it applies to coupled qutrits, where the quotient argument does not. We do not know whether other non-Abelian phases have obstructions that identify reusable resources in the same way.
 
Three questions decide whether the factory can be replaced. The first is the value of $\kappa$ for the $D_4$ and $D(S_3)$ stages at the circuit level. The second is how few $\CC$ gates suffice for an exact CCZ. With coupled qutrits the catalyst needs no measurement, and once it is present a CCZ costs nine $\CC$ gates; we do not know whether fewer suffice. Nor do we know whether CCZ is exact with uncoupled qutrits and postselection, the one open entry of Table~\ref{tab:classes}, or with uncoupled qutrits and qutrit measurements, which Theorem~\ref{thm:uncoupled} does not cover. The third is how well gauging performs when applied directly to high-rate codes~\cite{FU_Christos2026,ZhuKobayashiHsin2026}.
 
\appendix
 
\section{Code}\label{app:code}
The alphabet is defined in \texttt{code/gates.py}. Theorem~\ref{thm:dense} is supported by \texttt{universality.py} and \texttt{exact\_infinite\_order.py}, and circuits with two $\CC$ gates are enumerated by \texttt{few\_cc\_search.py}. Proposition~\ref{prop:t3} is verified in exact arithmetic by \texttt{exact\_T3.py} and \texttt{check\_T3\_simple.py}, Lemma~\ref{lem:kickback} by \texttt{ccz\_search.py}, and the $V$-state proposition by \texttt{v\_gate\_identity.py}. The MIQP is set up by \texttt{compile\_milp.py} and solved with Gurobi (option \texttt{-{}-warm} for warm starts), and Tables~\ref{tab:res}, \ref{tab:designs}, \ref{tab:totals} and~\ref{tab:magic} are produced by \texttt{resource\_estimate.py}, for both memories, both processors and both workloads. In \texttt{code/ccz/}, \texttt{building\_blocks.py} checks the $\mathrm{CS}$ identity, $\Lambda(X_3)$ and the doubly controlled gadgets; \texttt{check\_mod3\_clifford.py}, \texttt{check\_modp\_clifford.py} and \texttt{padic\_lattice.py} support Theorem~\ref{thm:mod3}; \texttt{two\_qutrit\_kickback.py} computes the normal closure in $\mathrm{Sp}(4,3)$; and \texttt{catalytic\_ccz.py} and \texttt{catalytic\_ccz\_exact.py} verify Theorem~\ref{thm:cat}, including $A\ket j\ket k=\ket{-j}\ket{j+k}$ and $B=\mathrm{SWAP}$. The script \texttt{deterministic\_strange.py} verifies Theorem~\ref{thm:det}, Corollary~\ref{cor:cleanccz}, the valuations in Theorem~\ref{thm:noclean} and the identities behind Proposition~\ref{prop:rus} in exact arithmetic over $\Q(\zeta_{12})$, with no third-party packages, and \texttt{class\_graph.py} computes the diameter of the conjugacy class of $C_1$. The remaining scripts are the searches of Sec.~\ref{app:padic}. Figures~\ref{fig:ds3}, \ref{fig:catfull}, \ref{fig:d4} and~\ref{fig:res} are generated by \texttt{code/fig\_*.py} with the helpers \texttt{needham} and \texttt{tikzexport}, and each script asserts the facts it draws.
 
\section*{AI declaration}
 
This paper was produced with the aid of Anthropic's Claude Opus 5.5. Google's Gemini Neon and Claude Opus 5.6 were used for proofing. The authors accept full responsibility for this work. 
 
\bibliography{refs}
 
\end{document}